\documentclass[aps,pre,reprint,amsmath,amssymb,nofootinbib,superscriptaddress]{revtex4-2}
\usepackage{graphicx}
\usepackage[hidelinks]{hyperref}
\newcommand{\tr}{\operatorname{tr}}
\newcommand{\dd}{\mathrm{d}}
\newcommand{\A}{\mathcal{A}}
\newcommand{\qs}{W_{\rm qs}}
\newcommand{\loss}{W_{\rm loss}}
\newcommand{\citeDOI}[2]{\href{https://doi.org/#1}{#2}}
\newcommand{\av}[1]{\overline{#1}}
\newcommand{\pow}{\mathcal P}

\newcommand{\dv}{\operatorname{div}}
\begin{document}
\title{When does a Brownian gyrator have a minimum cycle period for positive work?}
\author{Pengfei Zhao}
\email[Corresponding author: ]{zhaopengfei.xxsy@sinopec.com}
\affiliation{Sinopec (Beijing) Research Institute of New Energy Technology Co., Ltd., Beijing 100083, China}
\affiliation{State Key Laboratory of Deep Geothermal Resources, Beijing 100083, China}
\author{Guanyun Xu}
\affiliation{College of Mechanical Engineering, Zhejiang University of Technology, Hangzhou, China}
\begin{abstract}
We study the minimum period for work extraction from a Brownian
gyrator at constant positional entropy. Each cycle begins and ends
with the same Gaussian distribution in the same harmonic well.
We take a temperature ratio of two and set the drag coefficient,
the cold reservoir's thermal energy and the initial covariance
determinant to unity. For quadratic traps we prove that positive
mean work is possible precisely for periods greater than $8\pi$.
Under the same bounds on stiffness and mean squared force, smooth
deformations of the well allow positive work at arbitrarily short
periods. For each period we construct a traveling density
perturbation that draws work from the stationary probability
current. For two fixed deformations we locate the change of sign
of the work and estimate the number of particle trajectories
needed to resolve it. A force bounded everywhere precludes a
return to a Gaussian distribution. For compatible stationary
initial densities we derive the short-period power laws. When
the force gradient is also bounded, the optimal mean power is of
fourth order in the period if a stationary current flows, whereas
positive work requires a nonzero minimum period if the current
vanishes.
\end{abstract}
\maketitle

\section{Introduction}

A Brownian particle confined to a plane can circulate in a fixed
potential even when its position distribution is stationary. In a
Brownian gyrator the circulation is sustained by two reservoirs at
different temperatures acting along perpendicular directions
\cite{filliger,argun,chiang,das}. One can extract work by coupling a
load to the stationary current \cite{load,lin} or by varying the
confining potential \cite{harvest,geometry}. In the latter case,
the mean work depends on the distribution of the particle at the
time of each change. For instance, a reduction in stiffness along
one axis releases more energy when the cloud is broad along that
axis. If the cloud narrows before the stiffness is restored, the
energy required to restore it is correspondingly smaller.

We consider this second mode of operation. Let $\mathsf T$ be the
diagonal matrix of thermal energies $\theta_i=k_BT_i$, with
$\theta_1>\theta_2>0$. The prescribed potential $U(t,x)$ has period
$P$ and exerts a force $f=-\nabla U$. In the overdamped limit the
particle position $X_t$, its density $\rho$ and the probability
current $J$ obey
\[
\begin{aligned}
 \gamma\,\dd X_t&= f(t,X_t)\,\dd t+\sqrt{2\gamma\mathsf T}\,\dd B_t,\\
 \partial_t\rho&=-\dv J,\qquad \gamma J=\rho f-\mathsf T\nabla\rho .
\end{aligned}
\]
Here $\gamma$ is the drag coefficient and $B$ is a standard planar
Brownian motion independent of the initial position. In the periodic
state we write the mean power delivered to the apparatus and the
positional entropy of the particle as
\[
 \mathcal P=\frac{W}{P}=-\overline{\int f\cdot J\,\dd x},\qquad
 S=-k_B\int\rho\log\rho\,\dd x .
\]
An overbar denotes an average over one cycle. We use fixed units for
the density in the logarithm. Integration by parts gives
$\mathcal P=-\overline{\int\rho\partial_t U\,\dd x}$ when this
expression is absolutely integrable. The spatial boundary term
vanishes for the harmonic and deformed Gaussian cycles considered
below, since the density has Gaussian tails and the force grows at
most linearly. Section S1 of the supplement treats the case of bounded
forces. The expression in terms of the rate of change of the potential
makes clear why a fixed trap delivers no work to the apparatus. Heat
can nevertheless flow between the reservoirs, even at constant
positional entropy \cite{entropy}.

Suppose that the density traverses a prescribed nonconstant path
with a fixed time schedule in $t/P$. The work lost to finite-speed driving
then increases as $1/P$ over the admissible range of periods
\cite{geometry}. To find the shortest period at which the gyrator
can deliver work, one must allow the path itself to vary with the
period. The possible paths depend on the form of the confining
potential.

For a quadratic potential an initially Gaussian distribution remains
Gaussian. Its evolution is therefore described by the motion of the
covariance ellipse. At constant entropy, Movilla Miangolarra and
co-workers \cite{harvest,geometry,book} expressed the problem in
terms of the ratio of a weighted area to the square of the
thermodynamic length. They conjectured that the limiting value of
this ratio for a family of infinitesimal cycles was an upper bound
for all cycles. Their analytical bound was twice the conjectured
value. Ventura Siches and co-workers \cite{refined,thesis} subsequently
allowed the entropy to vary while prescribing its initial value.
In Secs.~II--IV and the Appendix we give the harmonic analysis of
our earlier preprint \cite{critical}. The proof of the conjecture
covers excursions arbitrarily far from the initial ellipse. We also
compare the critical periods obtained by imposing a lower bound on
the entropy throughout the cycle and by prescribing its initial
value alone.

A change in the stiffness of a harmonic trap acts on the whole
particle cloud. An anharmonic trap allows us to move a small part
of the cloud in a region where a stationary current flows. Das and
co-workers \cite{das} studied such currents in time-independent
anharmonic traps. A useful example of how a current can be exploited
in a short cycle is provided by a torque-driven particle on a ring
\cite{zhong}. A periodic array of density peaks recovers its original
profile after traveling just one peak spacing. The wavelength of a
traveling pattern also enters related problems in active media
\cite{woo,beyen}. For the gyrator we must produce the local motion
with a single conservative force and restore the initial distribution
while keeping the entropy constant.

In Sec.~V we compare the two classes of potentials at the same
initial distribution and under the same bounds on stiffness and mean
squared force. We then examine finite deformations by following
individual particle trajectories. A bound on the mean squared force
allows large forces in the tails of the distribution. Replacing it
by a bound at every point changes which distributions can return to
their initial form. In Sec.~VI we determine how the current in an
admissible stationary state affects the optimal power at short periods.

\section{Work extraction from a Brownian gyrator}

In a centered harmonic trap the covariance of the particle position determines its periodic distribution. Write $\boldsymbol z=(z_1,z_2)^{\mathsf T}$ for the position and $\boldsymbol z^{\mathsf T}K(t)\boldsymbol z/2$ for the potential. The two coordinates are coupled to independent reservoirs at temperatures $T_1>T_2>0$, with a common drag coefficient $\gamma>0$. In Secs.~II--IV we put $\Theta=\operatorname{diag}(T_1,T_2)=\mathsf T/k_B$. The overdamped Langevin equation and the corresponding equation for the covariance are
\begin{align}
 \gamma\,\dd\boldsymbol{z}
 &=-K\boldsymbol{z}\,\dd t
 +\sqrt{2\gamma k_B\Theta}\,\dd\boldsymbol{B}_t, \nonumber\\
 \gamma\dot\Sigma&=2k_B\Theta-K\Sigma-\Sigma K .
 \label{dynamics}
\end{align}

Here $k_B$ is Boltzmann's constant, $\boldsymbol B_t$ is standard two-dimensional Brownian motion and $K(t)$ is the symmetric stiffness matrix. In the periodic state the position has a centered Gaussian distribution with covariance $\Sigma(t)=\mathbb E[\boldsymbol z\boldsymbol z^{\mathsf T}]$. We take $K$ and $\Sigma$ to be continuously differentiable and positive definite, with period $P$. The least eigenvalue of $K$ is then bounded away from zero over a period, so that transients decay exponentially.

For each prescribed variation of the stiffness, periodicity fixes the initial covariance in Eq.~\eqref{dynamics}. In comparing protocols in Secs.~II--IV we allow the initial covariance ellipse to vary in both axis ratio and orientation unless the initial state is specified. The stiffness is finite for each protocol, though in general we impose no common upper bound.

We count work delivered to the apparatus as positive. At fixed particle distribution an increment $\dd K$ of the stiffness $K$ changes the mean potential energy by $\tr(\Sigma\,\dd K)/2$. The mean work delivered in a cycle is therefore
\begin{equation}
 W=-\tfrac12\oint\tr(\Sigma\,\dd K)
   =\tfrac12\oint\tr(K\,\dd\Sigma).
 \label{work}
\end{equation}

The heat supplied by reservoir $i$ is the expectation of the Stratonovich integral of $(K\boldsymbol z)_i$ against $\dd z_i$~\cite{argun}. From Eq.~\eqref{dynamics} the mean heat current $j_i$ and the heat $Q_i$ supplied per cycle are
\begin{equation}
 Q_i=\int_0^P j_i\,\dd t,\quad
 j_i=\frac{k_BT_i K_{ii}-(K\Sigma K)_{ii}}{\gamma}.
 \label{heat}
\end{equation}

The mean internal energy returns to its initial value after a period, so that $W=Q_1+Q_2$. In a gyrator the heat transfers $Q_1$ and $Q_2$ can nearly cancel. The resulting loss of thermal efficiency is discussed in Sec.~IV.

It is useful to describe the size, shape and orientation of the covariance ellipse separately. We write
\begin{equation}
 \begin{gathered}
 \Sigma=\begin{pmatrix} C+x&y\\y&C-x\end{pmatrix},\quad
 D=\sqrt{C^2-x^2-y^2},\\
 (u,v,h)=(x,y,D)/C,\quad u^2+v^2+h^2=1.
 \end{gathered}
 \label{chart}
\end{equation}

Here $2C=\mathbb E[|\boldsymbol z|^2]$ is the mean squared distance from the trap center. The variable $x$ is half the difference of the coordinate variances and $y$ is the covariance of the two coordinates. Both $C$ and $D$ have dimensions of length squared. The dimensionless coordinates $u,v,h$ lie on the upper unit hemisphere.

The product of the standard deviations along the principal axes is $D=\sqrt{\det\Sigma}$. The ellipse $\boldsymbol z^{\mathsf T}\Sigma^{-1}\boldsymbol z\leq1$ thus has area $\pi D$, and the change in positional entropy is $S_2-S_1=k_B\log(D_2/D_1)$~\cite{harvest,refined}. Unless otherwise stated, entropy refers to the position distribution. Heat flow between the reservoirs can produce entropy even for a stationary distribution~\cite{entropy}.

We distinguish three constraints on the area of this ellipse. Let $d>0$ denote the value of $D$ at the prescribed entropy. Constant entropy requires $D(t)=d$ throughout the cycle. A lower bound on entropy requires only $D(t)\geq d$ at all times. Prescribing the initial entropy alone fixes $D(0)=d$ and allows the ellipse to contract below its initial area before returning to its original state.

Let $q=k_B(T_1-T_2)$ and $E_+=k_B(T_1+T_2)$. With the normalization of Ref.~\cite{refined}, the path determines the dimensionless quasistatic work integral $F$ and the thermodynamic length $L$, whereas $\A$ also depends on the speed of traversal:
\begin{align}
 F&=-\oint u\,\frac{\dd h}{h}, \qquad L=\oint\dd\ell,
 &\A&=P\int_0^P\dot\ell^2\,\dd t, \label{flux}\\
 \dd\ell^2&=\frac{\dd x^2+\dd y^2+\dd D^2}{C}\nonumber\\
 &=\frac{\dd C^2}{C}+C(\dd u^2+\dd v^2+\dd h^2).
 \label{metric}
\end{align}

The two terms in the second line of Eq.~\eqref{metric} measure changes in the mean squared distance and motion on the hemisphere, respectively. The work per cycle separates into a path integral and a loss due to driving at finite speed:
\begin{equation}
 W=\underbrace{qF/2}_{\qs}
   -\underbrace{\gamma\A/(2P)}_{\loss},\qquad \A\ge L^2 .
 \label{decomp}
\end{equation}

The first term is the quasistatic work along the given path. To derive Eq.~\eqref{decomp}, write the diagonal entries of $K$ as $A+B$ and $A-B$ and the off-diagonal entry as $G$. In components Eq.~\eqref{dynamics} becomes
\begin{align}
 2(AC+Bx+Gy)&=E_+-\gamma\dot C,\nonumber\\
 2(Ax+BC)&=q-\gamma\dot x,\nonumber\\
 2(Ay+GC)&=-\gamma\dot y .
 \label{control}
\end{align}

Eliminating $B$ and $G$ with the aid of $C\dot C-x\dot x-y\dot y=D\dot D$, we obtain
\begin{equation}
 \tr(K\dot\Sigma)=E_+\dot D/D+q\dot u-qu\dot h/h-\gamma\dot\ell^2 .
\end{equation}

The first two terms integrate to zero by periodicity. Substitution in Eq.~\eqref{work} gives Eq.~\eqref{decomp}. By the Cauchy--Schwarz inequality, $\A\geq L^2$, with equality precisely at constant thermodynamic speed $\dot\ell$. For a given path and period $P$, this choice of timing minimizes the loss.

Suppose $F>0$ and prescribe the covariance as a function of the phase $t/P$. Then $F$ and $\A$ are independent of $P$, and the work in Eq.~\eqref{decomp} vanishes at
\begin{equation}
 P_0=\frac{\gamma\A}{qF}.
 \label{pcrit}
\end{equation}

The zero-work period $P_0$ refers to a single path with prescribed timing. For a class of cycles we define the critical period as the infimum of the periods at which some admissible cycle delivers positive work. In taking this infimum we must ensure that a confining trap can generate the prescribed covariance.

For this purpose put $N=2k_B\Theta-\gamma\dot\Sigma$. The equation $K\Sigma+\Sigma K=N$ for the stiffness has the solution
\begin{equation}
 K=\int_0^\infty e^{-\zeta\Sigma}N e^{-\zeta\Sigma}\,\dd\zeta .
 \label{sylvester}
\end{equation}

In an eigenbasis of $\Sigma$, the $ij$ entry of $K$ is the corresponding entry of $N$ divided by the sum of the eigenvalues indexed by $i$ and $j$. This proves uniqueness. By Eq.~\eqref{sylvester}, $N>0$ suffices for $K>0$. We use this criterion to construct smooth periodic traps below.

\section{Critical periods under entropy constraints}

Equation~\eqref{pcrit} suggests bounding the quasistatic work at a given thermodynamic length. For constant entropy and for entropy bounded below, respectively, we obtain the following inequalities for any $d>0$:
\begin{align}
 D=d:\quad &L^2/d\ge 8\pi |F|+3\sqrt{2}\,F^2, \label{fixed}\\
 D\ge d:\quad &L^2/d\ge 4\pi |F|. \label{floor}
\end{align}

Both linear terms follow from the same planar isoperimetric inequality and suffice to determine the critical periods. The quadratic term in Eq.~\eqref{fixed} controls the work available just above threshold. We derive its sharp coefficient in Appendix~\ref{quad}.

Let $(U,H)$ describe a continuously differentiable closed curve in the half-plane $H>0$. For any $\beta>0$ we have the weighted isoperimetric inequality
\begin{equation}
 4\pi\left|\oint U H^{-\beta}\,\dd H\right|
 \le\left(\oint H^{-\beta/2}|\dd(H+iU)|\right)^2 .
 \label{plane}
\end{equation}

For a simple closed curve Huber's isoperimetric inequality~\cite{huber} applied to the metric $H^{-\beta}(\dd U^2+\dd H^2)$ gives Eq.~\eqref{plane}. Since the projection of a cycle may cross itself or retrace an arc, we give a direct proof using signed area.

For $\lambda>0$ consider the plane curve $Z=(2/\lambda)\exp[-\lambda(H+iU)/2]$. Its signed area is
\begin{equation}
 -\lambda^{-1}\oint e^{-\lambda H}\,\dd U
 =-\oint U e^{-\lambda H}\,\dd H
\end{equation}
and its length is $\oint e^{-\lambda H/2}|\dd(H+iU)|$. Parametrize a nonconstant curve by arclength and subtract the mean of each coordinate. The periodic Wirtinger inequality for the coordinates, followed by Cauchy--Schwarz in the area integral, bounds the absolute value of the signed area by $1/(4\pi)$ times the squared length. For a constant curve both sides vanish.

With weight $\lambda^{\beta-1}/\Gamma(\beta)$, integrate the resulting inequality over $\lambda$ from zero to infinity. The triangle inequality for the area integral gives the left-hand side of Eq.~\eqref{plane}. In the double integral for the squared length, a pair of points at heights $H_1$ and $H_2$ contributes the factor
\begin{equation}
 [2/(H_1+H_2)]^\beta\le(H_1H_2)^{-\beta/2}.
\end{equation}

The bound in Eq.~(16) separates the two integrations and gives the right-hand side of Eq.~\eqref{plane}. The positive minimum of $H$ on the curve ensures absolute convergence after the integration by parts in Eq.~(15).

Under a lower bound on entropy, $D=Ch\geq d$ implies $C\geq d/h$. Dropping two nonnegative terms in Eq.~\eqref{metric} gives $\dd\ell^2/d\geq(\dd u^2+\dd h^2)/h$. With $U=u$, $H=h$ and $\beta=1$, Eq.~\eqref{plane} now yields Eq.~\eqref{floor}.

At constant entropy the constraint $Ch=d$ allows a sharper estimate. Put $X=x/d$, $Y=y/d$ and $R=1+X^2+Y^2$. Equations~\eqref{flux} and \eqref{metric} become
\begin{equation}
 F=\oint R^{-1/2}\,\dd X,\quad
 \dd\ell^2/d=R^{-1/2}(\dd X^2+\dd Y^2).
 \label{flat}
\end{equation}

For a positively oriented simple curve, Green's theorem expresses $F$ as a weighted area in the $(X,Y)$ plane with density $Y/R^{3/2}$. Under the substitution $(X,Y)=\sinh\rho\,(\cos\theta,\sin\theta)$, the density in $(\rho,\theta)$ becomes $\tanh^2\rho\sin\theta$. Thus in the notation of Ref.~\cite{harvest}, $\ell_c^2=d$, $\ell=L/\sqrt d$, $A_f=F$ and $\mu=\gamma d/(qP)$.

The common factor $R^{-1/2}$ in Eq.~\eqref{flat} is the reciprocal distance from the origin if we place the plane at unit height. To express $F$ as a signed area of the form in Eq.~\eqref{plane}, we invert this plane in the unit sphere, setting $(U,V,H)=(X,Y,1)/R$. Differentiation and integration by parts give
\begin{align}
 \dd U^2+\dd V^2+\dd H^2&=R^{-2}(\dd X^2+\dd Y^2),\nonumber\\
 2F&=-\oint U H^{-3/2}\,\dd H .
\end{align}

The projection onto the $(U,H)$ plane thus preserves the integral for the quasistatic work. Its length in the metric $H^{-3/2}(\dd U^2+\dd H^2)$ is at most $L/\sqrt d$, since projection discards one squared differential. Equation~\eqref{plane} with $\beta=3/2$ yields $L^2/d\geq8\pi|F|$.

The change of metric also reverses the sign of the Gaussian curvature. The metric in Eq.~\eqref{flat} has positive curvature, whereas on the $(U,H)$ plane the metric with area element $H^{-3/2}\dd U\,\dd H$ has curvature $-3/(4\sqrt H)$. Throughout the strip $0<H\leq1$ this is bounded above by $-3/4$.

If the projection is simple, Green's theorem gives the enclosed metric area $A_g=2|F|$. Its interior is simply connected and its closure lies a positive distance from $H=0$. The Bol--Fiala isoperimetric inequality~\cite{bol,fiala,osserman}, in Bol's form for a surface with curvature bounded above, gives
\[
 L^2/d\ge4\pi A_g+\tfrac34 A_g^2=8\pi|F|+3F^2 .
\]

To treat self-intersections, consider first a closed polygon in general position. Splitting the polygon at its crossings gives oriented simple loops. Their lengths add, and the sum of their unsigned areas bounds the absolute value of the total signed area. Since $f(A)=\sqrt{4\pi A+3A^2/4}$ is increasing and subadditive for $A\geq0$, summing the length bounds for the loops gives the same bound for the polygon. Now approximate the projection uniformly by such polygons, with the integral of the absolute difference of the velocities tending to zero. The curves lie in a compact subset of the half-plane, so both length and signed area converge. Using the maximum height of each polygon in its curvature bound gives the stated inequality in the limit, including for repeated traversals.

Negative curvature has also yielded quadratic corrections in other thermodynamic bounds~\cite{frim,geometry,book}. Here projection preserves the work at the cost of omitting $\dd V^2$ from the squared length element. The inverted curve lies on the sphere $U^2+V^2=H(1-H)$, which constrains its tangent. Using this constraint raises the coefficient of $F^2$ from $3$ to $3\sqrt2$ (Appendix~\ref{quad}).

By Eqs.~\eqref{decomp}, \eqref{fixed} and \eqref{floor}, positive work requires $P>8\pi\gamma d/q$ at constant entropy and $P>4\pi\gamma d/q$ under a lower bound on entropy. To show that a confining trap can approach each threshold from above, we construct two families of cycles. Initially we take $s=2\pi t/P$ and use primes for derivatives with respect to $s$.

At constant entropy we take a circle in the $(X,Y)$ plane with center $(0,1)$ and radius $e$:
\begin{equation}
 X=e\cos s,\qquad Y=1+e\sin s .
 \label{smallfixed}
\end{equation}

Each point of the circle specifies the shape and orientation of the covariance ellipse. From Eqs.~\eqref{smallfixed} and \eqref{flat}, $F=-e\int_0^{2\pi}\sin s\,R^{-1/2}\dd s$ and $\A/d=2\pi e^2\int_0^{2\pi}R^{-1/2}\dd s$. Expanding $R^{-1/2}=(2+2e\sin s+e^2)^{-1/2}$ in powers of $e$, uniformly in $s$, gives
\begin{align}
 F&=\frac{\pi e^2}{2\sqrt2}
 \left[1-\frac{9e^2}{32}+O(e^4)\right],\nonumber\\
 \A/d&=\frac{4\pi^2e^2}{\sqrt2}
 \left[1-\frac{e^2}{16}+O(e^4)\right].
 \label{expand}
\end{align}

As the circle shrinks, $\A/(dF)$ tends to $8\pi$. Since $L^2\leq\A$, Eq.~\eqref{fixed} now implies
\[\sup_{D=d,\,L>0}\frac{d|F|}{L^2}=\frac{1}{8\pi}.\]

This proves the conjecture of Movilla Miangolarra \textit{et al.}~\cite{harvest}.

In the second family we hold the mean squared distance $2C$ fixed and allow the entropy to vary. Let $0<a<1$, $\alpha=\sqrt{1-a^2}$ and $\eta=\sqrt{1-a^4}$. We choose a circle on the unit sphere for which the entropy reaches its prescribed minimum at the start of the cycle:
\begin{align}
 u&=-a^2\sin s,\quad v=\alpha\eta+a^3\cos s,\nonumber\\
 h&=a\eta-a^2\alpha\cos s,\quad
 C=\frac{d}{a(\eta-a\alpha)} .
 \label{smallfloor}
\end{align}

On this circle $D\geq D(0)=d$ and $u'^2+v'^2+h'^2=a^4$. The thermodynamic speed is therefore constant, and integration gives
\begin{align}
 \A=L^2&=4\pi^2Ca^4,\nonumber\\
 F&=a^3\int_0^{2\pi}
 \frac{\sin^2 s\,\dd s}{\sqrt{1+a^2}-a\cos s}\nonumber\\
 &=\frac{2\pi a^3}{\sqrt{1+a^2}+1}.
 \label{floorflux}
\end{align}

For the last equality in Eq.~\eqref{floorflux} we use the integral of $1/(b-a\cos s)$ over one period, which for $b>a$ is $2\pi/\sqrt{b^2-a^2}$. As $a\to0$, $Ca/d\to1$ and hence $\A/(dF)\to4\pi$.

Both families can be realized in confining traps. At fixed period, $\|\dot\Sigma\|$ is of order $de/P$ in Eq.~\eqref{smallfixed} and at most $2\pi Ca^2/P$ in Eq.~\eqref{smallfloor}. Both bounds tend uniformly to zero as the circles shrink. Thus for sufficiently small circles $2k_B\Theta-\gamma\dot\Sigma$ remains positive definite throughout the cycle, and Eq.~\eqref{sylvester} gives a positive-definite stiffness matrix $K(t)$.

For any period above the corresponding threshold we can make the circle small enough that the zero-work period $P_0$ also lies below the prescribed period $P$. The necessary conditions are thus sufficient. The critical periods at constant entropy and under a lower bound on entropy are, respectively,
\[P_{\rm f}=\frac{8\pi\gamma d}{q},\qquad P_{\rm m}=\frac{4\pi\gamma d}{q}.\]

At either threshold every admissible cycle under the corresponding constraint yields nonpositive work. The second threshold is unchanged if the entropy must attain its prescribed minimum at the start of the cycle.

\begin{figure*}[t]
 \includegraphics[width=\textwidth]{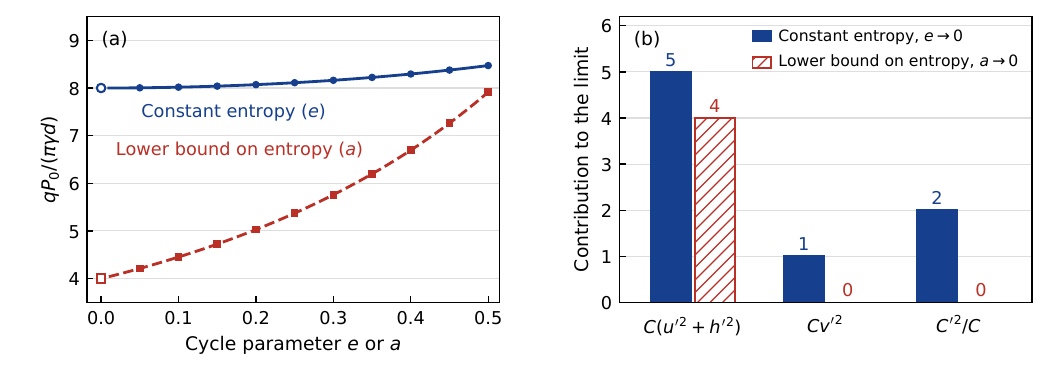}
 \caption{Zero-work period $P_0$ in units of $\pi\gamma d/q$ for the two circles traversed at constant angular speed. (a) Constant entropy [Eq.~\eqref{smallfixed}, solid line] and entropy bounded below [Eq.~\eqref{smallfloor}, dashed line]. Open symbols give the limits as $e$ or $a$ tends to zero. (b) Contributions to the critical periods from the terms in Eq.~\eqref{metric} involving changes in $(u,h)$, $v$ and $C$.}
\label{fig1}
\end{figure*}

The factor of two in Fig.~\ref{fig1}(a) has a local geometric interpretation. For a small loop, $|F|/L^2$ is governed by two factors: the absolute weighted area per unit metric area and the ratio of metric area to squared length. In the limit of a shrinking loop a circle in the local metric maximizes the latter ratio, giving $1/(4\pi)$.

At constant entropy the metric area element in Eq.~\eqref{flat} is $dR^{-1/2}\dd X\,\dd Y$. Dividing the absolute density $|Y|/R^{3/2}$ by the metric area density and multiplying by $d$ gives $|Y|/R=h|v|\leq1/2$. The center of the circle in Eq.~\eqref{smallfixed} realizes this maximum.

At constant $C$ the area element on the sphere is $C\,\dd\Omega$, with $\dd\Omega$ the element of solid angle. Projection onto the $(u,h)$ plane multiplies solid angle by $|v|$, and the absolute weighted-area density in that plane is $1/h$. The normalized density is thus $d|v|/(Ch)\leq1$ for $D\geq d$. The circles in Eq.~\eqref{smallfloor} approach this upper bound since $|v|\to1$ and $D/d\to1$.

The choice of constant mean squared distance also arises in the small-cycle calculation of Ventura Siches \textit{et al.}~\cite{refined}. In their coordinates $C=D\cosh r$ and $z=2\log(D/d)$ up to an additive constant in $z$. For perturbations about a state of radial coordinate $r_0$, integration of their Eq.~(15) with periodic boundary conditions gives $\dot z_1=-2\tanh r_0\,\dot r_1$. Thus the first-order variation of $C$ is constant along the cycle. The circles in Eq.~\eqref{smallfloor} keep $C$ constant at finite amplitude as well.

We can also trace the difference between the two periods to the separate terms in the length element. At constant entropy $C=d/h$, so that any change in $h$ entails a change in the mean squared distance. As $e\to0$,
\begin{equation}
 \frac{(u',v',h',C'/d)}{e}
 \to\frac{(-2\sin s,\cos s,-\cos s,2\cos s)}{2\sqrt2}.
\end{equation}

Substitution in Eq.~\eqref{metric} gives the contributions $5$, $1$ and $2$ in Fig.~\ref{fig1}(b), in units of $\pi\gamma d/q$. For the second family, $C$ is constant and $(u',v',h')/a^2\to(-\cos s,0,\sin s)$. The corresponding contributions are $4$, $0$ and $0$. Thus the shorter period reflects both the constancy of the mean squared distance and the change in the path on the sphere.

At fixed period the ratio $\loss/\qs=P_0/P$ for the second family tends to half that for the first. The gain is relative: both the work and the loss vanish as the circles shrink.

How much work can a cycle of constant entropy deliver just above threshold? The answer depends on the quadratic term in Eq.~\eqref{fixed}. Put $\xi=P/P_{\rm f}-1>0$. Combining Eqs.~\eqref{decomp} and \eqref{fixed} and maximizing the resulting quadratic over $|F|$, we find
\begin{align}
 2W&\le\frac{q(P-P_{\rm f})}{P}|F|-\frac{3\sqrt2\gamma d}{P}F^2,
 \nonumber\\
 W&\le\frac{q^2(P-P_{\rm f})^2}{24\sqrt2\,\gamma dP}.
 \label{onset}
\end{align}

The power bound $q^2/(8\gamma d)$ of Ref.~\cite{harvest} is independent of period. By contrast, the bound on mean power from Eq.~\eqref{onset} vanishes as $(1-P_{\rm f}/P)^2$ on approaching threshold.

To test the sharpness of Eq.~\eqref{onset}, return to the circle in Eq.~\eqref{smallfixed}. At constant angular speed the choice $e^2=16\xi/7$ in Eq.~\eqref{expand} gives $W/q=(\sqrt2\pi/7)\xi^2+O(\xi^3)$. The thermodynamic length per unit angle varies along the circle. We can reduce the loss by spending more time on arcs where this length is greater. Accordingly, take
\[
 t(s)=\frac{P}{2\pi}\left[s+\frac e4(\cos s-1)\right].
\]

Here $s$ is the angular coordinate on the circle. For $0<e\leq1/2$, $t(s)$ is strictly increasing. Its derivative is proportional to $1-(e/4)\sin s$, the normalized thermodynamic length per unit angle through first order in $e$. This change of timing leaves the quasistatic work unaltered and gives
\begin{align*}
 \A/d&=2\pi e^2\int_0^{2\pi}
 \frac{R^{-1/2}}{1-(e/4)\sin s}\,\dd s\\
 &=\frac{4\pi^2e^2}{\sqrt2}
 \left[1-\frac{3e^2}{32}+O(e^4)\right].
\end{align*}

The expansion is uniform in $s$ and the odd powers of $e$ integrate to zero. With the expansion of $F$ in Eq.~\eqref{expand} this gives $(\A/d-8\pi F)/F^2\to3\sqrt2$ as $e\to0$. Since $L^2\leq\A$, any larger coefficient of $F^2$ in Eq.~\eqref{fixed} at fixed linear coefficient $8\pi$ would fail for sufficiently small circles. Hence $3\sqrt2$ is sharp.

With this timing choose $e^2=8\xi/3$. The rate of change of the covariance is still uniformly of order $de/P$, so that the stiffness remains positive definite for small $\xi$. Equation~\eqref{decomp} gives $W/q=\pi\xi^2/(3\sqrt2)+O(\xi^3)$. The bound in Eq.~\eqref{onset}, divided by $q$, is $\pi\xi^2/[3\sqrt2(1+\xi)]$. The leading terms agree, fixing the asymptotic form of the supremum $W_*(P)$ of the mean work per cycle at constant entropy:
\begin{equation}
 \frac{W_*(P)}q=\sup_{D=d}\frac{W}{q}=
 \frac{\pi}{3\sqrt2}\xi^2+O(\xi^3),\qquad \xi\downarrow0 .
 \label{circleorder}
\end{equation}

In taking the supremum we allow the initial axis ratio and orientation to vary between protocols. The stiffness is finite for each protocol, with no common upper bound. The leading coefficient is $7/6$ times that for a circle traversed at constant angular speed with its radius optimized to leading order. The relative gain persists in the limit, although the required modulation of the angular speed tends to zero.

By Eq.~\eqref{circleorder}, halving the excess period $P-P_{\rm f}$ near threshold reduces the supremum of the work per cycle to about a quarter. The period itself changes little, so the supremum of the mean power falls by nearly the same factor.

\section{Effects of initial entropy and trap stiffness on work extraction}

Equation~\eqref{floor} constrains the entropy throughout the cycle. In an experiment it may be simpler to prescribe the entropy at preparation and let it vary freely thereafter. The distinction matters as soon as the covariance ellipse contracts below its initial area. We begin with a cycle in which the contraction is moderate.

We measure length in units of $\sqrt{D(0)}$, temperature in $T_2$, energy in $k_BT_2$ and time in $\gamma D(0)/(k_BT_2)$. Thus $k_B=\gamma=T_2=D(0)=1$. Writing $\tau=T_1/T_2>1$, we have $q=\tau-1$ and $E_+=\tau+1$. We again use the phase $s=2\pi t/P$.

For $F>0$ the extension proposed after Eq.~(20) of Ref.~\cite{refined} would give the following bound on the ratio of net work to quasistatic work:
\[
 \frac{W}{\qs}\le 1-\frac{4\pi}{(\tau-1)P}.
\]

This bound follows from Eq.~\eqref{floor} if the initial entropy is the minimum over the cycle. To see why this qualification matters, take $\tau=2$ and $P=12$. The proposed upper bound is $1-4\pi/12<0$. Consider the cycle
\begin{align}
 C&=\sqrt{505}/12,\qquad x=\sqrt5\sin s/12,\nonumber\\
 y&=(20-\cos s)/12,\qquad D=(5+\cos s)/6 .
 \label{finite}
\end{align}

At $s=\pi$ the ellipse has contracted to two thirds of its initial area. It then expands back to its initial state. The path in $(x,y,D)$ space is a circle traversed at constant thermodynamic speed. Integration gives
\begin{align}
 F&=\frac{2\pi(5-2\sqrt6)}{\sqrt{101}},&
 \A=L^2&=\frac{4\pi^2 C}{101},\nonumber\\
 P_0&=\frac{\pi\sqrt5(5+2\sqrt6)}{6}
 \simeq11.590 .
 \label{finitework}
\end{align}

Here $F$ is the integral of $\sin^2s/(5+\cos s)$ over a period divided by $\sqrt{101}$. Since $P>P_0$, the work is positive. To check confinement, note that the spectral norm of $\dot\Sigma$ is less than $0.098$ and the least eigenvalue of $\Sigma$ is at least $C-7/4$. Hence $N$ is positive definite. Equation~\eqref{sylvester} gives $\|K\|\leq\|N\|/[2(C-7/4)]$, whence $0<K<17I$.

A trap of finite stiffness can therefore deliver positive work below the dimensionless period $4\pi$. The small-cycle result of Ref.~\cite{refined} does not extend to arbitrary finite cycles with only the initial entropy prescribed.

\begin{table}[b]
\caption{Energy balance for three paths with $D(0)=1$ and $\tau=2$. The first two use $e=0.1$ in Eq.~\eqref{smallfixed} and $a=0.08$ in Eq.~\eqref{smallfloor}, respectively. The last is the path in Eq.~\eqref{finite}. The three work columns are scaled by $10^3$.}
\label{cases}
\small\begin{ruledtabular}
\begin{tabular}{lrrrrr}
Entropy constraint & $P$ & $10^3\qs$ & $10^3\loss$ & $10^3 W$ & $Q_1$\\
\hline
Constant &12& 5.5380&11.6241&$-6.0862$&6.3653\\
      &26& 5.5380&5.3650&0.1730&13.7885\\
Lower bound &12& 0.8030&0.9152&$-0.1122$&103.8627\\
      &15& 0.8030&0.7322&0.0708&129.8282\\
Initial value only &12&31.5790&30.4994&1.0796&20.9206\\
\end{tabular}
\end{ruledtabular}
\end{table}

Table~\ref{cases} compares the three paths. With the fraction of a period spent on each arc held fixed, the quasistatic work is unchanged and the loss varies inversely with $P$. The respective zero-work periods are $25.188$, $13.677$ and $11.590$. Only the last path yields positive work at $P=12$.

The paths have the same initial entropy but differ in initial ellipse shape and peak stiffness. For the last path, $Q_1=20.92064$ and $Q_2=-20.91956$. The net output is $3.42\%$ of the quasistatic work and only $0.00516\%$ of the heat drawn from the hot reservoir. Nearly all this heat passes to the cold reservoir.

Is there any positive lower bound on the period when the entropy may fall below its initial value? For each period $P>0$ we construct a family of simple cycles with a common initial covariance. The choice of this covariance depends on $P$.

Fu \textit{et al.}~\cite{fu} showed that an engine in alternating contact with hot and cold reservoirs can produce unbounded power by concentrating the distribution at one end of an isotherm. In the gyrator both reservoirs act at all times. Here we use the quadratic trap to compress the distribution along one direction.

Put $\omega=2\pi/P$, $m=1/(1+\omega)$ and $C=2(1+\omega)$. For $0<\delta\leq1$ take
\begin{align}
 x&=m\sin s,\quad y=\sqrt{C^2-x^2-D^2},\nonumber\\
 D&=\frac{\cos s+\sqrt{\cos^2s+\delta^2}}{1+\sqrt{1+\delta^2}} .
 \label{escape}
\end{align}

For every $\delta$ we have $0<D\leq1$ and $y\geq1+\omega$. The initial values are $x(0)=0$, $y(0)=\sqrt{C^2-1}$ and $D(0)=1$. Decreasing $\delta$ thus increases the compression without changing the initial state. Since $D$ increases strictly with $\cos s$, the pair $(x,D)$ determines the phase uniquely on $[0,2\pi)$. Each cycle traces a simple closed path once.

Differentiation gives $|x'|\leq m$ and $|D'|\leq1$. Since $|xx'|\leq1/2$ and $y\geq1/m$, we also have $|y'|=|xx'+DD'|/y\leq3m/2$. Hence
\begin{equation}
 \|\dot\Sigma\|=\omega\sqrt{x'^2+y'^2}
 \le\omega m\sqrt{13}/2<2 .
\end{equation}

For every $\tau>1$ the matrix $N$ in Eq.~\eqref{sylvester} is therefore positive definite, and each path is realized by a smooth periodic positive-definite stiffness matrix. The bound on $\|\dot\Sigma\|$ is uniform in $\delta$ even as the minimum area of the ellipse tends to zero.

Substituting $D'/D=-\sin s/\sqrt{\cos^2s+\delta^2}$ in Eq.~\eqref{decomp} gives
\begin{align}
 2W={}&\frac{(\tau-1)m}{C}\int_0^{2\pi}
 \frac{\sin^2s}{\sqrt{\cos^2s+\delta^2}}\,\dd s \nonumber\\
 &-\frac{\omega}{C}\int_0^{2\pi}
 (x'^2+y'^2+D'^2)\,\dd s .
 \label{unbound}
\end{align}

The two terms in Eq.~\eqref{unbound} respond differently to compression. For the loss we need only the sum of the squares of the derivatives of $x,y,D$ with respect to phase. This sum is bounded by 6. The quasistatic work involves the fractional rate $D'/D$. When the ellipse is narrow, even a small absolute change in $D$ can give a large fractional change.

Let $g(s)$ denote the first integrand in Eq.~\eqref{unbound}. Since $0\leq|\sin s|-\sin^2s\leq\cos^2s$, we have $0\leq|D'/D|-g(s)\leq1$. In the first half of the cycle $D$ decreases from unity to $D_{\min}=[\delta/(1+\sqrt{1+\delta^2})]^2$; in the second it increases back to unity. Thus
\begin{equation}
 \int_0^{2\pi} g\,\dd s=-2\log D_{\min}+O(1)
 =4\log(1/\delta)+O(1),
\end{equation}

so that Eqs.~\eqref{unbound} and (31) give
\begin{equation}
 W=\frac{2(\tau-1)m}{C}\log(1/\delta)+O(1).
 \label{diverge}
\end{equation}

At fixed $P>0$ and $\tau>1$ the coefficient of the logarithm is positive. Decreasing $\delta$ therefore makes both the work per cycle and the mean power arbitrarily large, with the initial covariance held fixed.

The initial distribution in Eq.~\eqref{escape} becomes increasingly anisotropic as the period is shortened. If the same initial state is prescribed for all periods, the time needed to recover that state after compression limits how fast the engine can operate. Patr\'on \textit{et al.}~\cite{patron} studied the minimum time to connect two prescribed steady states. Here the distribution must return to its initial form and the cycle must deliver positive net work.

In dimensional variables let $\lambda(t)$ be the smaller eigenvalue of the covariance and $\lambda_0=\lambda(0)$. To bound its rate of recovery, consider $f(t)=\gamma\lambda(t)-2k_BT_1t$. Suppose $f$ attains its minimum at $t<P$ and let $n$ be a unit eigenvector for $\lambda(t)$. The differentiable function $f_n(s)=\gamma n^{\mathsf T}\Sigma(s)n-2k_BT_1s$ satisfies $f_n\geq f$, with equality at $t$. Thus $f_n'(t)\geq0$, using the right derivative at the initial time. Yet Eq.~\eqref{dynamics} gives
\begin{equation}
 f_n'(t)\le -2\lambda(t)n^{\mathsf T}K(t)n<0 .
\end{equation}

The minimum must occur at $P$. The argument applies also at a double eigenvalue, since it involves no derivative of an eigenvector. By periodicity, $D(t)\geq\lambda(t)\geq\lambda_0-2k_BT_1P/\gamma$. Applying Eq.~\eqref{floor} with the minimum $D_{\min}$ of this cycle and solving for $P$ gives
\begin{equation}
 W>0\quad\Longrightarrow\quad
 P>\frac{4\pi\gamma\lambda_0}{q+8\pi k_BT_1}.
 \label{base}
\end{equation}

The initial variance along the minor axis thus sets a positive time scale for work extraction. At fixed initial entropy that variance can be arbitrarily small. Fixing the full initial covariance removes this freedom.

\begin{figure*}[t]
 \includegraphics[width=\textwidth]{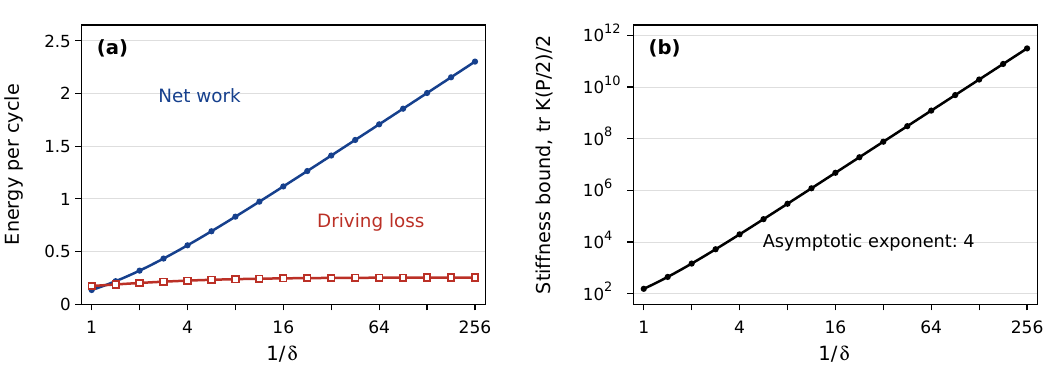}
 \caption{Cycles of Eq.~\eqref{escape} at $P=12$ and $\tau=2$ with a common initial covariance. (a) Net work and loss per cycle in units of $k_BT_2$. (b) Lower bound $\tr K(P/2)/2$ on the peak stiffness in units of $k_BT_2/D(0)$. The calculations use $\delta=2^{-j/8}$, $j=0,\ldots,64$. Symbols mark every fourth value. Both horizontal axes and the vertical axis in (b) are logarithmic.}
\label{fig2}
\end{figure*}

Consider again the cycles of Eq.~\eqref{escape} at fixed period. Figure~\ref{fig2}(a) shows the logarithmic growth of the work in Eq.~\eqref{diverge} alongside the bounded loss. Thus $W/\qs$ tends to unity. The thermal efficiency, however, depends on how much heat crosses from one reservoir to the other as the ellipse narrows.

In dimensional variables put $M=k_B\Theta-K\Sigma$. Expanding the trace and using Eqs.~\eqref{dynamics} and \eqref{heat} gives the entropy balance
\begin{align}
 \frac1\gamma\tr(\Theta^{-1}M\Sigma^{-1}M^{\mathsf T})
 &=k_B\frac{\dot D}{D}-\sum_i\frac{j_i}{T_i}.
 \label{entprod}
\end{align}

Heat can flow even if the covariance is held fixed. To isolate this contribution let $K_{\rm st}$ denote the stiffness that would keep the instantaneous covariance stationary, so that $K_{\rm st}\Sigma+\Sigma K_{\rm st}=2k_B\Theta$. The matrix $R_{\rm st}=k_B\Theta-K_{\rm st}\Sigma$ is then antisymmetric, with $(R_{\rm st})_{12}=-qy/(2C)$.

Here we use $J=K_{\rm st}-K$ for the stiffness difference, so that $M=R_{\rm st}+J\Sigma$. In the unweighted trace the cross terms vanish since $R_{\rm st}$ is antisymmetric and $J$ symmetric. Using $J\Sigma+\Sigma J=\gamma\dot\Sigma$, we obtain
\begin{align}
 \tr(M\Sigma^{-1}M^{\mathsf T})
 &=\frac{q^2 y^2}{2CD^2}+\tr(J\Sigma J),\nonumber\\
 \tr(J\Sigma J)&=\frac{\gamma}{2}\tr(J\dot\Sigma)
 =\frac{\gamma^2}{2}\dot\ell^2 .
\end{align}

The first term in Eq.~(36) persists for a stationary covariance whose principal axes are inclined to the temperature axes. Its time integral divided by the drag defines the energy scale
\begin{equation}
 H_{\rm th}=\frac{q^2}{2\gamma}\int_0^P\frac{y^2}{CD^2}\,\dd t .
\end{equation}

Since $\Theta^{-1}\geq I/T_1$, integrating Eq.~\eqref{entprod} over a period and using $Q_1+Q_2=W$ gives
\begin{align}
 -Q_1/T_1-Q_2/T_2&\ge(\loss+H_{\rm th})/T_1,\nonumber\\
 (T_1-T_2)Q_1&\ge T_1W+T_2(\loss+H_{\rm th}).
 \label{thermal}
\end{align}

For the cycles of Eq.~\eqref{escape}, $\cos s\leq-1/2$ for one third of a period. Rationalizing the numerator of $D$ gives $D\leq\delta^2/2$ throughout this interval, where also $y\geq C/2$. In dimensionless units Eq.~(37) thus gives $H_{\rm th}\geq(\tau-1)^2CP/(6\delta^4)$. Combining this estimate with Eqs.~\eqref{diverge} and \eqref{thermal} yields, at fixed $P$ and $\tau>1$,
\begin{equation}
 W/Q_1=O\bigl(\delta^4\log(1/\delta)\bigr)\longrightarrow0 .
\end{equation}

As $\delta\to0$ the heat drawn from the hot reservoir grows much faster than the work, even though the loss remains bounded. Thus the fraction $W/\qs$ of quasistatic work delivered tends to unity while the thermal efficiency $W/Q_1$ tends to zero.

\begin{table}[t]
\caption{Heat drawn from the hot reservoir and work delivered per cycle in Eq.~\eqref{escape} at $P=12$ and $\tau=2$, in units of $k_BT_2$. The last two columns give the fraction of quasistatic work delivered and the thermal efficiency, respectively.}
\label{thermalcases}
\small\begin{ruledtabular}
\begin{tabular}{rrrrr}
$1/\delta$ & $Q_1$ & $W$ & $W/\qs$ & $W/Q_1$\\
\hline
1   &$3.1170\times10^2$&0.13446&0.43842&$4.3139\times10^{-4}$\\
4   &$3.0384\times10^4$&0.55862&0.71424&$1.8385\times10^{-5}$\\
16  &$7.1472\times10^6$&1.11753&0.82018&$1.5636\times10^{-7}$\\
256 &$4.6570\times10^{11}$&2.30252&0.90112&$4.9442\times10^{-12}$\\
\end{tabular}
\end{ruledtabular}
\end{table}

Table~\ref{thermalcases} and Fig.~\ref{fig2}(a) illustrate the disparity. As $\delta$ decreases from 1 to $1/256$, the work rises from $0.13446$ to $2.30252$ and the loss from $0.17224$ to $0.25267$. Over the same range the heat drawn from the hot reservoir increases by a factor of about $1.49\times10^9$. Almost all the additional heat passes to the cold reservoir.

Strong compression also requires a stiff trap. In dimensional variables, at a minimum of $D$ we have $\tr(\Sigma^{-1}\dot\Sigma)=0$. Multiplying Eq.~\eqref{dynamics} by $\Sigma^{-1}$ and taking the trace gives
\begin{equation}
 \tr K=k_B\tr(\Theta\Sigma^{-1})
 =\frac{E_+C-qx}{D_{\min}^2}.
 \label{trK}
\end{equation}

For the path in Eq.~\eqref{escape} the minimum occurs at $s=\pi$, where $x=0$ and $D_{\min}=[\delta/(1+\sqrt{1+\delta^2})]^2$. For $\tau=2$ the larger stiffness eigenvalue at this phase is at least $3C/(2D_{\min}^2)\sim24C\delta^{-4}$ in dimensionless units. Over the range in Fig.~\ref{fig2}(b) this lower bound rises from $155.27$ to $3.14\times10^{11}$. At $\delta=1/256$ the largest sampled eigenvalue is $6.29\times10^{11}$.

The large stiffness confines the particle along the narrowing minor axis. For a particle of finite mass the relaxation time in this direction may become so short that inertia matters and the overdamped approximation breaks down.

The cycles of Eq.~\eqref{smallfloor} also require increasing stiffness as they approach the critical period under a lower bound on entropy. When $D=d$ we have $x=0$, so that in dimensional variables Eq.~\eqref{trK} gives $\tr K=E_+C/d^2$. Since $C\sim d/a$, the required stiffness diverges even as the rate of change of the covariance tends to zero.

The growing anisotropy also enhances heat transfer. For fixed $P>4\pi\gamma d/q$, Eq.~\eqref{smallfloor} gives $D/d\to1$ and $v\to1$ uniformly as $a\to0$. Hence $H_{\rm th}\sim q^2P/(2\gamma da)$. Since $W=O(a^3)$ by Eq.~\eqref{floorflux}, Eq.~\eqref{thermal} gives $W/Q_1=O(a^4)$.

These examples suggest imposing a common upper bound on the stiffness, $K(t)\leq\kappa I$. At the minimum of $D$ the arithmetic--geometric mean inequality for the eigenvalues of $\Sigma^{-1/2}\Theta\Sigma^{-1/2}$ gives
\begin{equation}
 2\kappa\ge k_B\tr(\Theta\Sigma^{-1})
 \ge 2k_B\sqrt{T_1T_2}/D_{\min}
\end{equation}

The stiffness bound thus imposes a lower bound on entropy throughout the cycle. From Eqs.~\eqref{floor} and (41) we obtain
\begin{equation}
 W>0\quad\Longrightarrow\quad
 P>\frac{4\pi\gamma\sqrt{T_1T_2}}{\kappa(T_1-T_2)} .
 \label{cap}
\end{equation}

A stiffness bound also limits the work per cycle. Summing Eq.~\eqref{heat} over the reservoirs and using $\tr(K\Sigma K)\geq0$ gives $W\leq P\kappa E_+/\gamma$. Equation~\eqref{cap} is a necessary condition for positive work. Finding the shortest attainable period at prescribed maximum stiffness remains a constrained optimization problem.

Argun \textit{et al.}~\cite{argun} measured circulation and heat transfer in an optical trap of fixed stiffness. To study the period dependence one would need a trap with a periodically adjustable stiffness matrix. In the periodic state, position measurements at a given phase over successive cycles determine the covariance $\Sigma(t)$ and hence $D(t)$ at that phase.

With an independent calibration of the stiffness, the first integral in Eq.~\eqref{work} gives the work directly. This is useful when the heat transfers nearly cancel, as in Table~\ref{cases}. Near $P_0$ the measurement must be precise enough to resolve the sign of the work.

To measure the zero-work period $P_0$ of a given protocol, one must reproduce the same covariance as a function of $t/P$ at each period. Changing only the frequency of a prescribed stiffness waveform generally changes the covariance path. Measurements on several paths could test the dependence of $P_0$ on geometry and timing. The bound for all paths follows from the isoperimetric inequalities.

\section{Deformation of the trap at a fixed initial state}\label{same}
\subsection{Common constraints on the trap}

The initial covariance ellipse could vary from one protocol to
another in the preceding comparison. To isolate the effect of the
shape of the trap, we now prescribe the full initial distribution.
We take $\theta_1/\theta_2=2$ and choose units in which
$\gamma=\theta_2=d=1$, so $\mathsf T=\operatorname{diag}(2,1)$.
The starting density $p$ is the centered Gaussian with covariance
$\Sigma_*$, and $U_*=x^{\mathsf T}K_*x/2$, where
\begin{equation}
 \Sigma_*=\begin{pmatrix}\sqrt2&1\\1&\sqrt2\end{pmatrix},
 \quad K_*=\frac14\begin{pmatrix}7\sqrt2&-6\\-6&5\sqrt2\end{pmatrix}.
\end{equation}
The relation $K_*\Sigma_*+\Sigma_*K_*=2\mathsf T$ ensures that the
density is stationary in the initial trap. Writing $l=\log p$, we
obtain the velocity of the stationary probability current,
\begin{align}
 u&=-K_*x-\mathsf T\nabla l,\qquad \dv(pu)=0,\nonumber\\
 u&=(\sqrt2 x_1/4-x_2/2,\; x_1/2-\sqrt2 x_2/4).
\end{align}
From here on we use $x$ for position and $u$ for velocity. In
Sec.~II the same letters denoted scalar coordinates of the ellipse.

In both classes the potential and density are smooth, periodic and
even under $x\mapsto-x$. They start and end at $U_*$ and $p$,
respectively. The positional entropy is constant throughout. At each
time we require
\begin{equation}
 \tfrac12 I_2\prec\nabla^2 U(t,x)\prec 4 I_2\quad(\text{all }x),
 \qquad \int\rho|\nabla U|^2\,\dd x<9 .
 \label{caps}
\end{equation}
Here $I_2$ is the identity matrix. The second condition limits the
root mean square force to values below 3. In the stationary trap the
principal stiffnesses are $(6\sqrt2\pm\sqrt{38})/4$ and the mean
squared force is $\tr(K_*\mathsf T)=19\sqrt2/4$. Both inequalities
are therefore strict at the outset. Strict convexity and inversion
symmetry keep the unique minimum at the origin throughout the cycle.

Under these conditions a quadratic trap can deliver positive mean
work if and only if $P>8\pi$. A smooth deformation of the well can
deliver positive mean work for every $P>0$. For each prescribed
period both the change in force and its first spatial derivative
can be made uniformly as small as desired. The construction uses
the freedom to reduce the spatial scale of the deformation and to
increase the driving frequency without limit.

\subsection{The harmonic threshold at fixed endpoints}
For a quadratic trap the solution of the linear stochastic equation
is the sum of a linear image of the initial Gaussian and an independent
stochastic integral with deterministic integrand. The law remains
Gaussian, so constant entropy implies $D=1$. Equations~\eqref{decomp}
and \eqref{fixed} then give $2W=F-\A/P$ with $\A\ge8\pi |F|$.
To see whether fixing both endpoints raises the critical period,
we construct a family of small circles through the prescribed state.

In the coordinates of Eq.~\eqref{flat} take
\begin{align}
 X&=e(\cos a-1),\qquad Y=1+e\sin a,\nonumber\\
 \frac{\dd a}{\dd s}&=v_m(s)=
 \frac{1-\cos^{2m}(s/2)}{1-4^{-m}\binom{2m}{m}},
 \qquad s=2\pi t/P .
\end{align}
Here $a(0)=0$ and $m$ is a positive integer. The angular speed has
unit mean and vanishes at the endpoints. By dominated convergence
$\overline{v_m^2}\to1$. The shift by $-e$ fixes the initial
covariance. Expanding $F=\oint\dd X/\sqrt{1+X^2+Y^2}$ and the
metric at fixed $m$ gives
\begin{align}
 F&=\frac{\pi e^2}{2\sqrt2}+O(e^3),\nonumber\\
 \A&=\frac{4\pi^2 e^2}{\sqrt2}\overline{v_m^2}+O_m(e^3).
\end{align}
For $P>8\pi$ first choose $m$ with $8\pi\overline{v_m^2}<P$, then
choose $e>0$ small. Equation~\eqref{sylvester} gives $K_*$ at both
ends and $K\to K_*$ uniformly as $e\to0$. Thus both inequalities
in Eq.~\eqref{caps} hold by continuity, and $W>0$. The critical
period is thus unchanged when we prescribe the endpoints. The
optimization of the work in Eq.~\eqref{circleorder} was carried
out over the larger class of cycles with variable initial ellipse.

\subsection{A local motion at constant entropy}
We next let a density perturbation travel through a small region
where the stationary current has a positive component in the direction
of propagation. To preserve inversion
symmetry we introduce its image on the opposite side of the
origin. Write $\langle b\rangle=\int pb\,\dd x$ and set
\[
 A=-p^{-1}\dv(p\nabla),\quad L_2=-p^{-1}\partial_2(p\partial_2),
 \quad D_u=u\cdot\nabla .
\]
The first two operators are symmetric in the weighted inner product
and the last is antisymmetric. In the rectangle
$E=(0,1/4)\times(-5/4,-1)$ we have $u_1>1/2$ and $0<u_2<u_1$.
For a nonzero smooth real function $b_0$ with compact support in $E$
we set $\chi=(\partial_2 b_0)/(pAl)$ there and extend it by zero.
The denominator has a definite sign since
\[
 Al=2\sqrt2-3|x|^2+4\sqrt2 x_1x_2<0\quad(x\in E).
\]
Integrating first over $x_2$ gives
$\int_E p\chi e^{ikx_1}Al\,\dd x=0$ for every wave number $k$.
Fix $\beta=1/10$ and use $k=2\pi/(\beta P)$ and
$\phi=s-\sin s$. Define
\begin{align}
 \xi_0(x,\phi)&=k^{-2}\chi(x)\cos(kx_1-\phi),\nonumber\\
 \xi(x,\phi)&=\xi_0(x,\phi)+\xi_0(-x,\phi),\nonumber\\
 z(\phi)&=A\xi(\phi),\qquad w=z(\phi)-z(0).
\end{align}
The two relations $\langle z\rangle=\langle zl\rangle=0$ express
conservation of mass and cancellation of the first variation of
the entropy. We correct the remaining entropy change near the
origin. Since $Al(0)>0$, we can choose a smooth even bump $\zeta$
supported there, disjoint from both moving patches, and scale it so
that $b=A\zeta$ satisfies $\langle bl\rangle=1$. The relative
density change $h$ is then determined by the scalar equation
\begin{align}
 \rho&=p(1+h),\qquad h=\epsilon w+\eta b,\nonumber\\
 0&=\eta+\langle(1+h)\log(1+h)-h\rangle .
 \label{entfix}
\end{align}
The derivative of the right-hand side with respect to $\eta$ is one at
$(\epsilon,\eta)=(0,0)$. The implicit function theorem, uniformly
on the phase circle for each fixed $P$, gives a smooth solution
$\eta=O_P(\epsilon^2)$ with the same bound on its phase derivative.
Thus $\rho$ is positive for small amplitudes, normalized and of
exactly constant entropy. At the endpoints $h=h_t=0$.

The density first returns to its initial value after one full
turn of the phase. Indeed, if two phases give the same density for
$\epsilon\ne0$, the difference between the corresponding functions
$\xi_0$ lies in the kernel of $A$ on the first patch. Testing against
the difference shows that its gradient vanishes. Compact support
then implies that the difference itself vanishes. Equality of the
cosines on an open set where $\chi\ne0$ identifies the phases modulo
$2\pi$. At any intermediate phase the density agrees with $p$
outside a compact set but differs from it inside, which rules out a
Gaussian law.

\subsection{The potential that generates the prescribed motion}
The perturbation of the density has compact support, whereas the
force needed to produce it may extend over the whole plane. We
therefore solve for the potential and estimate its derivatives
also in the exterior region. With $U=U_*-2\log(1+h)+\psi$, the
continuity equation takes the form
\begin{align}
 A_h\psi&=-p^{-1}\dv[p(1+h)\nabla\psi]=R,\nonumber\\
 R&=-h_t-D_u h+L_2 h .
 \label{weighted}
\end{align}
This follows by substituting
$J=p[(1+h)u+(2I_2-\mathsf T)\nabla h-(1+h)\nabla\psi]$.
The source is smooth, has compact support and has zero $p$-mean.

We first determine the gradient in the closure of the smooth
compactly supported gradients in $L^2(p)$. To see that the source
defines a bounded functional on this space, integrate the terms in
$A\xi_t$, $A\zeta$ and $L_2 h$ by parts, and use $\dv(pu)=0$
for the advection term. Its norm is $O_P(\epsilon)$. Since
$1+h\ge1/2$, the form
$\langle(1+h)\nabla\psi\cdot\nabla v\rangle$ is coercive, giving
a unique gradient of norm $O_P(\epsilon)$. Differentiating in
time gives the same estimate for each fixed order of differentiation.

The gradient is curl free and Eq.~\eqref{weighted} expresses its
divergence in terms of the gradient itself, smooth coefficients
and the source. On each compact set the density $p$ is bounded
away from zero. Local elliptic regularity~\cite{interior} thus
gives a smooth representative with local $O_P(\epsilon)$ bounds
on its first spatial derivatives. We integrate from the origin,
choosing $\psi(t,0)=0$. Uniqueness then implies even symmetry.

Outside a sufficiently large square the equation reduces to
$A\psi=0$. Here $A=-\Delta+(Mx)\cdot\nabla$, with
$M=\Sigma_*^{-1}$, is the negative of the generator of the
Gaussian diffusion~\cite{ou}. To extend the bound $|\psi|\le H$
from the square to the plane, test the exterior equation with the positive part
of $\psi-H$, truncated in value and cut off at large radius.
The cutoff error tends to zero by finite gradient energy and
finite Gaussian mass. Thus the positive part has zero gradient
and vanishes. Apply the same argument to $-\psi$.

To estimate the derivatives we use the two eigendirections
$w=(1,\pm1)$, with $Mw=\lambda w$,
$\lambda>0$. Suppose $Af+bf=0$ outside the square, $b\ge0$,
and $|f|\le H$ everywhere. Take $N\ge2H$ also bounding
$|\partial_w f|$ on the square enlarged by two units.
For $\delta>0$ consider the maximum of
\[
 f(x+rw)-f(x)-Nr-\delta|x|^2,\qquad 0\le r\le1 .
\]
A positive maximum would occur at $0<r<1$, with both points
outside the square and $\partial_w f(x+rw)=N$. At such a
maximum the action of $A$ in the variable $x$ must be
nonnegative. The exterior equation, however, gives
\[
 -b[f(x+rw)-f(x)]-\lambda rN-\delta A(|x|^2)<0 ,
\]
since $A(|x|^2)=2x^{\mathsf T}Mx-4>0$ sufficiently far out.
Let $\delta$ decrease to zero, divide by $r$ and use both signs
of $f$. This bounds $|\partial_w f|$ by $N$. Apply the argument
first to $\psi$, then to each $\partial_w\psi$, which solves
the exterior equation with $b=\lambda$. Both eigenvectors
together give
\begin{align*}
 \|\nabla U-K_*x\|_\infty+\|\nabla^2 U-K_*\|_\infty&=O_P(\epsilon),\\
 \int\rho|\nabla U|^2\,\dd x&=19\sqrt2/4+O_P(\epsilon).
\end{align*}
The second estimate uses the finite second moment of $p$. Both
hold uniformly in phase, proving Eq.~\eqref{caps} for sufficiently
small amplitude. At the endpoints $R=h=0$, so $\psi=0$ there.
The exterior bound applied to $\partial_t\psi$ also bounds
the time derivative needed in the work integral.

It remains to identify the density of the particle driven by
this potential. The drift is globally Lipschitz and grows at most
linearly. Multiply the prescribed density by
a smooth cutoff equal to one in a ball of radius $R$ and zero
outside radius $2R$. Replace the potential beyond this support
by a smooth bounded truncation. The first and second cutoff
derivatives are $O(1/R)$ and $O(1/R^2)$. Thus the error in the
forward equation has spatial integral in absolute value at most
\[
 \frac{C}{R}\int
 (\rho+\rho|\nabla U|+|\nabla\rho|)\,\dd x .
\]
Gaussian decay bounds the integral uniformly in time. Testing
against the backward evolution of a bounded smooth observable
bounds the accumulated error by the supremum norm of the
observable times $O_P(1/R)$. Each continuous path is bounded over
one period. For each realization of the noise the truncated and
original paths driven by that noise therefore agree for all
sufficiently large $R$. In the limit the particle has density
$\rho$ at every time. The lower bound on stiffness also ensures
that the distance between two particles driven by the same noise
decays at least as fast as $e^{-t/2}$.

\subsection{Sign of the extracted work}
On integrating by parts in time, the static potential and the
logarithmic term each give a difference of equal endpoint values.
This leaves $\mathcal P=\overline{\langle\psi h_t\rangle}$.
Using Eq.~\eqref{weighted} to first order together with
$h_t=\epsilon A\xi_t+O_P(\epsilon^2)$ gives
\begin{align}
 Q&=\lim_{\epsilon\downarrow0}\mathcal P/\epsilon^2\nonumber\\
 &=\overline{\langle\xi_t[-A\xi_t+(L_2-D_u)A(\xi-\xi(0))]\rangle}.
 \label{qpair}
\end{align}
The term containing $\xi(0)$ averages to zero. We first evaluate
the remaining terms at constant angular speed, $\phi=s$.
With $\chi_i=\partial_i\chi$, $l_i=\partial_i l$ and
$c=\cos(kx_1-\phi)$, $b_s=\sin(kx_1-\phi)$, we have
\[
 A\xi_0=(\chi+k^{-2}A\chi)c+k^{-1}(2\chi_1+l_1\chi)b_s.
\]
Integrating by parts transfers $L_2-D_u$ to $\xi_t$ through its
adjoint. Averaging the products of sines and cosines and adding
the contributions from both patches gives
\begin{align}
 Q_{\rm unif}
 &=\tfrac{\beta}2[J_0+J_2/k^2-\beta(I+G/k^2)],\nonumber\\
 (I,G,J_0)&=2\int_E p(\chi^2,|\nabla\chi|^2,u_1\chi^2)\,\dd x,\nonumber\\
 J_2&=2\int_E p\{u_1\chi A\chi \nonumber\\
 &\hspace{18mm}+(2\chi_1+l_1\chi)(D_u\chi+L_2\chi)\}\,\dd x .
\end{align}
A second integration by parts gives
\begin{equation}
 J_2=2\int_E p(3u_1\chi_1^2+2u_2\chi_1\chi_2+u_1\chi_2^2)\,\dd x .
\end{equation}
Indeed, integrating the $A$ term gives $u_1|\nabla\chi|^2$
and $\chi\nabla u_1\cdot\nabla\chi$. In the $L_2$ term
$2\chi_{12}\chi_2$ cancels $l_1\chi_2^2$ after integration,
leaving $l_{12}\chi\chi_2$. Since
$\partial_1u_2-\partial_2u_1=l_{12}$, the lower-order terms
integrate to $\int_E\chi\nabla\chi\cdot\partial_1(pu)\,\dd x=0$.
The smaller eigenvalue of the quadratic form is
$2u_1-\sqrt{u_1^2+u_2^2}>(2-\sqrt2)/2$.

We now restore the prescribed phase $\phi=s-\sin s$. The gain is
linear in the phase velocity, so its integral over one turn is
unchanged. The loss contains the square of this velocity multiplied
by a nonnegative spatial integral. Since $0\le\dd\phi/\dd s\le2$,
changing the integration variable to the phase bounds the loss
by twice its value at constant speed. Hence
\begin{equation}
 Q\ge\frac{\beta}2\left[
 (\tfrac12-2\beta)I+
 \left(\frac{2-\sqrt2}2-2\beta\right)\frac G{k^2}\right]>0 .
 \label{sign}
\end{equation}
For each prescribed $P$ we first fix $k$ and then choose a
sufficiently small nonzero amplitude. The positive coefficient
above ensures positive mean work at that period. Since the
amplitude can depend on $P$, optimizing the power as the period
decreases is a separate problem.

\subsection{Power of a localized perturbation}
To evaluate the coefficient in Eq.~\eqref{qpair} numerically we take
$b_0=10^{-3}B(10x_1-1.25)B(10x_2+11.25)$ with
$B(y)=\exp[1-1/(1-y^2)]$ for $|y|<1$ and zero otherwise.
At constant angular speed, direct phase averaging and integration
of the coefficients agree to a relative error below $10^{-8}$ on a $720$
by $720$ midpoint grid with $4096$ phase points. For
$\phi=s-\sin s$ at $k=8,32,128$ the values of $Q$
are respectively $5.80736\times10^{-5}$, $4.45433\times10^{-6}$
and $1.11999\times10^{-6}$. These values describe the limit of
vanishing amplitude. The magnitude of the work at finite amplitude
also depends on how much of the particle cloud takes part in the
motion.

\subsection{Finite amplitudes and particle sampling}
\label{sec:finite-sampling}

For the particle simulations we use a broader perturbation in the
same trap. We replace the compact wave by two smooth modes under a
Gaussian envelope and compare the mean work with the fluctuations
from one cycle to the next. In coordinates along the principal axes
of the initial ellipse we write
\[
 z=\frac{x_1+x_2}{\sqrt{2(\sqrt2+1)}},\qquad
 w=\frac{x_1-x_2}{\sqrt{2(\sqrt2-1)}} .
\]
Under $p$, these variables are independent standard normals. Put
$r^2=z^2+w^2$, $E=\exp(-0.05r^2)$, $c=1.1$, $D_0=k^2+m^2$ and
$e_0=\exp[-D_0/(2c)]$. Define
\[
\begin{aligned}
 b&=-\tfrac12 c^3(r^2-2/c)E,\\
 a&=E[\cos(kz)\cos(mw)-e_0]-\frac{D_0e_0}{2c^3}b,\\
 g&=B E\sin(kz)\sin(mw).
\end{aligned}
\]
All three functions have zero Gaussian mean. Direct integration
gives $\langle(a,g,b)\log p\rangle=(0,0,1)$. With $s=2\pi t/P$
and the direction of traversal specified by $\sigma=\pm1$, we take
\[
\begin{aligned}
 \phi&=\sigma\left(s-\tfrac14\sum_{j=1}^4\sin(js)/j\right),\\
 h&=\epsilon[(\cos\phi-1)a+\sin\phi\,g]+\eta b .
\end{aligned}
\]
As in the localized construction, the scalar entropy equation
determines $\eta$. For both parameter
sets in Table~\ref{tab:finite-works}, $|b|\le5$, $|a|\le1.03$ and
$|g|\le B$. On $-0.0002\le\eta\le0$ these imply $|h|<0.015$.
The nonlinear entropy term lies between $0$ and
$0.015^2/(2\times0.985)<0.0002$; the equation's derivative in $\eta$
is at least $1+5\log(0.985)>0$. The equation therefore has a unique
root in this interval and the resulting density is positive at both
finite amplitudes. Both $h$ and $h_t$ vanish at the endpoints.

For $\mathsf T=\operatorname{diag}(2,1)$ write
$V=U-U_*=-\tfrac32\log(1+h)+\psi$. The inverse equation becomes
\[
 A_h\psi=-h_t+h_{zw}-c_+w h_z-c_-z h_w,\quad
 c_\pm=\tfrac12\pm\tfrac{\sqrt2}{4},
\]
where $A_h$ contains the gradient in physical space. In
the coordinates $(z,w)$ the corresponding weights are $\sqrt2-1$
and $\sqrt2+1$. We used sixth-order finite differences in the
interior, mirror conditions on $\psi$ at the boundary of
$[-9,9]^2$ and 128 time slices. Each iteration involved solving
an equation with the separable operator $A_0$.

For the forward $4\pi$ cycle, halving the mesh spacing from
$0.10$ to $0.05$ changed
$10^6W=10^6\int_0^P\langle V h_t\rangle\,\dd t$ from
$0.898124$ to $0.898123$. The alternative expression
$-\int_0^P\langle h\partial_t V\rangle\,\dd t$ gave the same
values. At spacing $0.10$, extending the domain to $\pm12$ or
doubling the time resolution left the result unchanged to the
precision shown.

For the localized wave the estimates on stiffness and force hold
throughout the plane at sufficiently small amplitude. For the three
finite cycles the corresponding estimates are restricted to the
numerical grid. The stiffness eigenvalues lay in $[0.518,3.681]$,
and the largest mean squared force over the sampled times was below $6.718$.
For the forward $4\pi$ cycle at spacing $0.05$, the largest sampled
relative change in density was $0.00598$. Integrating the work with
the time-interpolated potential and the prescribed density gave
$8.9824\times10^{-7}$, compared with $8.9812\times10^{-7}$
before interpolation. As an amplitude check at spacing $0.10$
with 64 phases, $\epsilon=0.00003$ gave
$W=8.9806\times10^{-11}$, consistent with a quadratic response.

\begin{table*}[t]
\caption{\label{tab:finite-works}Work per cycle in model units, multiplied
by $10^6$. The inverse calculation uses the prescribed density.
Particle estimates give the mean plus or minus one standard error
from sampling alone. Interpolation and time discretization can
introduce a separate bias. At $P=4\pi$,
$(k,m,B,\epsilon)=(4,0.5,2.5,0.003)$; at $2\pi$ the tuple is
$(6,0.25,4.5,0.0007)$. Reversing $\phi$ requires solving for a new
potential.}
\begin{ruledtabular}
\begin{tabular}{cccccccc}
$P$ & $\sigma$ & Mesh spacing & Pairs & Steps & Inverse & Raw particles & Paired difference\\
\hline
$4\pi$ & $+1$ & $0.050$ & $65536$ & $4096$ & $0.89812$ & $8.11\pm8.78$ & $1.019\pm0.082$\\
$4\pi$ & $-1$ & $0.100$ & $16384$ & $2048$ & $-4.27326$ & $-22.02\pm17.48$ & $-4.414\pm0.164$\\
$2\pi$ & $+1$ & $0.075$ & $32768$ & $2048$ & $0.04364$ & $-1.01\pm2.87$ & $0.0541\pm0.0103$\\
\end{tabular}
\end{ruledtabular}
\end{table*}

We then sampled the initial positions from the prescribed Gaussian
and let the particle dynamics determine the subsequent distribution.
We interpolated $V$ by cubic splines in space and linearly in time.
Between two exact half steps of the linear Gaussian dynamics we used
an explicit midpoint step for the additional drift and the work.
All evaluations lay within the interpolation grid.

To reduce the fluctuations in the work we paired each driven path
$X$ with a path $Y$ in the stationary potential $U_*$. The two
paths had the same initial position and the same realization of
the noise. From the driven output we subtracted
$-\int_0^P\partial_t V(t,Y_t)\,\dd t$. Since $Y_t$ has law $p$
at every step, the expected potential increments telescope to zero
over a cycle. The particle estimate thus retains its mean, with
the correction determined entirely by the reference trajectory
and the applied potential.

\begin{figure*}[t]
\centering
\includegraphics[width=.98\textwidth]{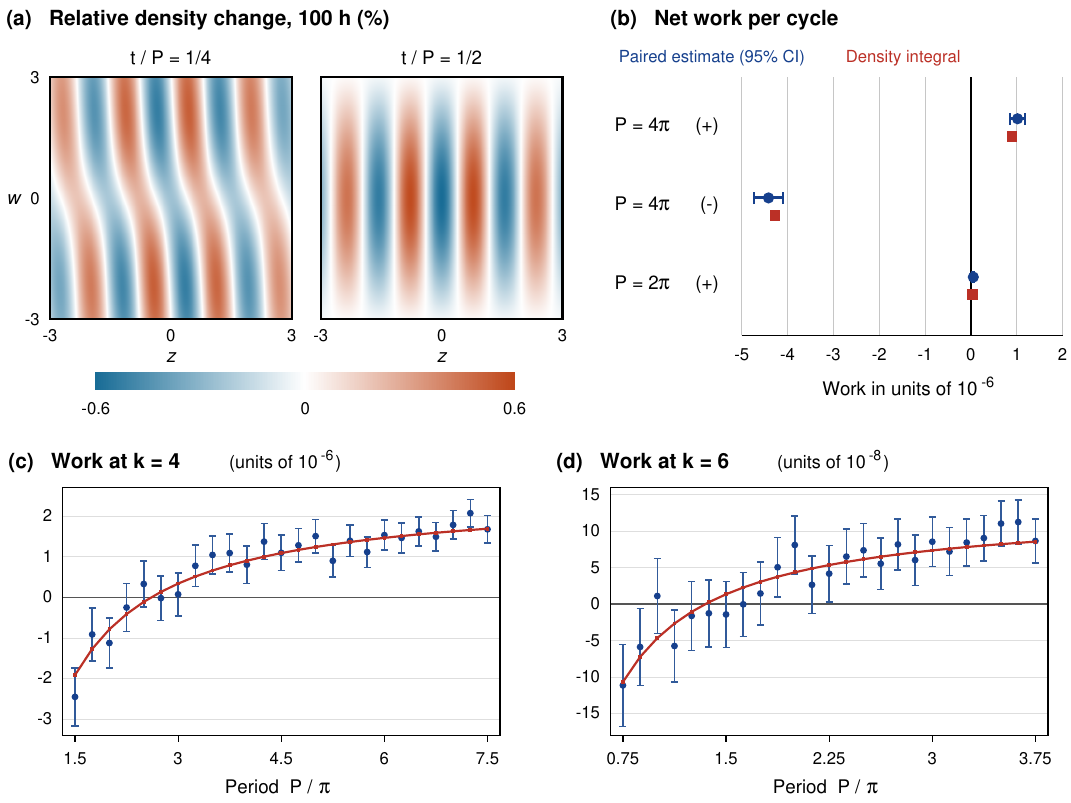}
\caption{\label{fig:matched}Finite deformations of the initial Gaussian distribution.
(a) Relative density change in percent at two times in the forward
$4\pi$ cycle. Red indicates accumulation, blue depletion. Both axes
are in units of the corresponding initial standard deviation.
(b) Work obtained by integrating over the prescribed density (squares)
and by sampling pairs of trajectories (circles). Horizontal bars
extend 1.96 standard errors on either side of the mean and are
occasionally smaller than the symbols. The signs in
parentheses give the phase direction $\sigma$.
(c,d) Forward cycles at fixed spatial profile and amplitude.
Red lines connect 25 density calculations in each panel.
Blue circles give the means from new particle samples, with
pointwise 95\% intervals as in (b).}
\end{figure*}

In Fig.~\ref{fig:matched}(c,d) we follow each of the two density
loops as the period is reduced. We used 128 phases, mesh spacings
of $0.10$ and $0.075$ for $k=4$ and $6$, respectively, and
8192 independent pairs with 2048 time steps per period at each
point. The work calculated from the density changes sign between
$2.5\pi$ and $2.75\pi$ for $k=4$ and between $1.25\pi$ and
$1.375\pi$ for $k=6$. The predicted work falls within the
pointwise confidence interval in 47 of the 50 runs. Each fixed
loop thus has its own zero of the work. In the construction for
arbitrary $P$, the wavelength decreases with the period.

Figure~\ref{fig:matched}(b) shows the higher precision runs at two
periods. In the main forward run we compared the final distributions
through a single observable, $E\cos(4z)\cos(0.5w)$. Its mean paired
difference was $(-5.53\pm6.07)\times10^{-6}$. For the work, pairing
reduced the sampling error enough to resolve the sign in all three
cases. At the confidence level used in the figure, all three
intervals for the unpaired estimates included zero.

The distinction matters in an experiment, where reproducing the
same noise in a reference trap may be impractical. For the forward
$4\pi$ cycle the standard deviation of the unpaired single-cycle
work was $0.00225$. We estimate the number of independent cycles
by equating the half-width $1.96\,{\rm SD}/\sqrt{N}$ of an
approximate confidence interval to the predicted mean work. This
gives $N\simeq2.4\times10^7$ cycles, rising to $5.4\times10^8$ at
$2\pi$. A separate constraint comes from the accuracy of the work
measurement. The two forward cycles deliver $8.98\times10^{-7}$ and
$4.36\times10^{-8}$ in units of the cold reservoir's thermal energy.
A systematic offset of this size can reverse the measured sign
even after averaging over many cycles. For an initial ellipse of
dimensional area $\pi d$ the unit of time is $\gamma d/\theta_2$,
which converts the quoted periods to seconds for a given apparatus.

\section{Power when the total force is bounded}\label{uniform}
\subsection{Return to a Gaussian distribution}
The mean squared force in Sec.~\ref{same} is finite although the
force itself grows without bound at large distances. Imposing
$|f|\le F_{\max}$ everywhere excludes the initial harmonic trap.
There is a further obstruction: even if the endpoint potential is
left free, a bounded force cannot restore an initial Gaussian
distribution in a positive time.

To see this, in the units of Sec.~\ref{same} put
$Y=X_{0,1}+2B_{P,1}$. Integrating the stochastic equation gives
$Y\le X_{P,1}+F_{\max}P$ on each path. If the final and initial
Gaussian laws coincide, taking exponential moments at $s>0$ yields
\[
 \mathbb E e^{sX_{0,1}} e^{2Ps^2}
 \le e^{sF_{\max}P}\mathbb E e^{sX_{0,1}} .
\]
The factorization on the left uses the independence of the
initial position and the Brownian increment. The drift integral
can depend on the entire noise history. Cancelling the finite
Gaussian moment gives a contradiction for $s>F_{\max}/2$ at
every $P>0$.

We therefore start from a stationary density sustained by a
bounded force. We replace Eq.~\eqref{caps} by the force bounds
given below, allow asymmetric traps and initially leave the
endpoint potential free. In particular, a uniform positive lower
bound on stiffness would make the force unbounded on the plane.
We consider the effect of matching the endpoint force separately.

In this section $D$ denotes the dimensionless diffusion matrix and
$\tau$ the dimensionless period. The supplement uses $F$ for the
pointwise bound $F_{\max}$. Unlike engines driven by varying the
reservoir temperatures \cite{fuvar,quan}, the gyrator exchanges
heat with two reservoirs at fixed temperatures. We take the
controls and densities to be smooth and periodic, with the
density strictly positive and normalized at each time.

\subsection{Power at a prescribed initial density}

With a force limit $F_{\max}$, we measure length, time, and power in units
$\ell=\theta_2/F_{\max}$, $t_*=\gamma\theta_2/F_{\max}^2$, and
$\pow_*=F_{\max}^2/\gamma$. Write $\tau=P/t_*$, $\Pi=\pow/\pow_*$,
and $D=\operatorname{diag}(a,1)$ with $a=\theta_1/\theta_2$.
In these units we limit both the force and its variation in space:
\begin{equation}
 |f|\le1,\qquad
 |f(t,x+y)-f(t,x)|\le A |y|^\alpha,\quad |y|\le1.
 \label{contrast}
\end{equation}
The second condition applies for $0<\alpha\le1$. For instance,
at $\alpha=1/2$ reducing the distance between two points by a
factor of four halves the largest allowed force difference.
At $\alpha=1$ this condition bounds the force gradient in every
direction. We use $\alpha=0$ for a bound on the magnitude alone.
The bounds are the same at all periods, while the protocol and
the rate at which the force varies in time are free to change.

\begin{figure*}[t]
\centering
\includegraphics[width=.98\textwidth]{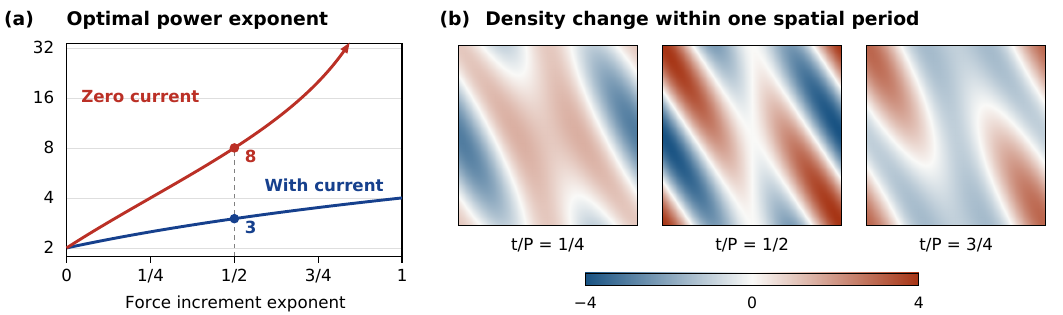}
\caption{(a) Exponent $n$ in the optimal power law $\Pi_p\asymp
\tau^n$ at fixed initial density versus the exponent $\alpha$ in
Eq.~\eqref{contrast}. The vertical scale is logarithmic.
The dots at $\alpha=1/2$ mark exponents 3 and 8. At $\alpha=1$
the zero-current branch ends in a range of periods with no positive work. (b) One cell of the
three-mode density change in Eq.~\eqref{modes}, with the amplitude
and spatial envelope divided out. The profile vanishes at the
beginning and end of the cycle. Both axes span $2\pi$ in $kx$.}
\label{figlaw}
\end{figure*}

Let $p$ be stationary under a reference force $f_*=-\nabla U_*$.
Its stationary probability current is $pu$, where
$u=f_*-D\nabla\log p$. The bounded conservative force sustaining
$p$ is unique \cite{sm}. A driven cycle starts at $\rho(0)=p$,
but its initial force is free and its current can therefore differ
from $pu$ from the outset. In two dimensions $u=0$ implies
$\partial_1\partial_2\log p=0$ by equality of the mixed derivatives
of $U_*$. The stationary density $p$ then factors into its two
marginals \cite{entropy}. Two stationary densities of equal entropy
can thus give quite different starting conditions for work
extraction: one may carry a current and the other none \cite{sm}.

Denote the supremum of the mean output power over these cycles
by $\Pi_p$. We assume that $p$ is smooth and strictly positive,
has finite second moment and that all derivatives of positive
order of $\log p$ and $U_*$ are bounded. The reference force
satisfies the same bounds as the controls. For the constructions
giving positive lower bounds and for the long-period cycles, we
require a uniform strict margin in these bounds. For each fixed
$0\le\alpha<1$ we find, as $\tau\to0$,
\begin{equation}
 \Pi_p\asymp
 \begin{cases}
 \tau^{2+2\alpha}, & u\not\equiv 0,\\
 \tau^{(2+4\alpha)/(1-\alpha)}, &u=0 .
 \end{cases}
 \label{result}
\end{equation}
The symbol $\asymp$ means that the ratio is bounded above and
below by positive constants independent of the period. Both
exponents start at 2. At $\alpha=1/2$ they are 3 and 8, respectively
[Fig.~\ref{figlaw}(a)].

The distinction is sharpest at $\alpha=1$. A stationary current
allows $\Pi_p\asymp\tau^4$. In its absence a static trap is
optimal at short periods and $\Pi_p=0$. In the plane a necessary
condition for positive work in this latter case is
$\tau>\pi/[(24a+32)\max(1,2A)]$. This gives a lower bound on the
critical period. Positive work is attainable at sufficiently long
periods \cite{sm}.

The constants may depend on $p$ and the force bounds. The upper
bounds hold for arbitrary variations of entropy, whereas the
cycles attaining the corresponding orders at short periods keep
the positional entropy $-\int\rho\log\rho\dd x$ constant. The
orders also persist when both endpoint forces are prescribed to
equal $f_*$ \cite{sm}. In the presence of a stationary current,
uniform bounds on the force and its first $r$ spatial derivatives
give $\Pi_p\asymp\tau^{2r+2}$. The upper bound in this last result
holds even for initial distributions that vary with the period.

\subsection{Work extracted from a stationary current}
Traveling density profiles provide a means of generating currents
in stochastic pumps \cite{chaudhuri,pump,imitate}. The translating
solution on a torque-driven ring \cite{zhong} suggests how the
integer powers arise. In Sec.~S1 of Ref.~\cite{sm} we consider
an array of $k$ identical peaks of relative amplitude proportional
to $k^{-r-1}$.
This choice changes the initial density with $k$.

For the gyrator we can keep the initial density fixed by subtracting
the initial wave from the traveling profile. We choose a coordinate
and its sign so that $u_1>\beta>0$ in a small region. To leading
order the relative change in density $h=\rho/p-1$ is
\begin{equation}
 h\simeq\epsilon\chi(x)
 [\cos(kx_1-\omega t)-\cos(kx_1)],\quad
 \omega=2\pi/\tau=k\beta .
 \label{shape}
\end{equation}
Here $k$ is the wave number, $\beta$ the wave speed, and $\chi$
a smooth envelope supported in this region. Every cycle starts
from $p$. As in the Gaussian construction, we write the change in
density as a divergence to conserve mass and introduce a correction
of order $\epsilon^2$ in a disjoint region to conserve entropy.
The potential obtained from the continuity equation changes the
force by an amount of order $\epsilon k$. The $j$th spatial
derivative of this change is bounded by $C_j\epsilon k^{j+1}$
throughout the plane \cite{sm}. Taking $\epsilon=\delta k^{-1-\alpha}$
with $\delta$ fixed and sufficiently small thus satisfies
Eq.~\eqref{contrast}.

Let $\langle b\rangle_p=\int pb\dd x$. The leading power is
\begin{equation}
 \frac{\Pi}{\epsilon^2}=
 \frac{\beta}{2}\langle\chi^2(u_1-\beta)\rangle_p
 -C_H\beta^2(\epsilon k)^2+O(k^{-1}).
 \label{gain}
\end{equation}
The first term is positive because the wave moves more slowly
than the local current. It includes the cost of moving the wave.
The second term is the cost of maintaining constant entropy, with
$C_H>0$ determined by the two regions. For sufficiently small
$\delta$ the sum remains positive at short periods. At fixed
speed the wave travels a distance proportional to $\tau$ in one
cycle. Its squared amplitude then gives the first power law.

\subsection{Work extraction at zero reference current}
In the absence of a stationary current the quadratic contribution
reduces to the cost of driving. To identify the first term that can
overcome dissipation, we use the product form of the stationary
density. Define the weighted divergence
$\nabla^*b=-p^{-1}\dv(pb)$ and the nonnegative operators
$A_0=\nabla^*\nabla$ and $B_0=\nabla^*D\nabla$.
Both operators are weighted sums of the same two operators acting
on separate coordinates and hence commute.
To construct a cycle, take a smooth periodic function $\xi$
of compact spatial support and set $h=A_0\xi$,
$U=U_*-V_c$, and $L_c=\nabla\partial_t\xi$. The continuity
equation gives
\begin{equation}
 \nabla^*[(1+h)\nabla V_c]=\partial_t h+B_0h .
 \label{inverse}
\end{equation}
The contribution from $B_0\xi$ to the cycle integral of
$\langle L_c\cdot\nabla V_c\rangle_p$ vanishes, since it is a
time derivative by commutation. Testing Eq.~\eqref{inverse}
with $\partial_t\xi$ gives the exact power
\begin{equation}
 \Pi=-\av{\langle |L_c|^2\rangle_p}
         +\av{\langle h L_c\cdot\nabla V_c\rangle_p}.
 \label{cubic}
\end{equation}
The first term is the quadratic cost of moving the cloud. The
second couples the change in density to its motion and to the
change in force. The first possible gain is therefore cubic.

To obtain a nonzero spatial average of this product we choose three
wave vectors $q_1=(1,0)$, $q_2=(1,1)$, $q_3=q_1+q_2$.
For $s=\omega t$ set
\begin{equation}
 \begin{aligned}
 h&\simeq\epsilon\chi(x)\sum_{i=1}^3 c_i(s)\cos(kq_i\cdot x),\\
 c_1&=-\sin s,\qquad c_2=c_3=1-\cos s .
 \end{aligned}
 \label{modes}
\end{equation}
Each cosine in $\xi$ carries the additional divisor $k^2|q_i|^2$.
The modes grow from zero and return to zero
[Fig.~\ref{figlaw}(b)]. If the first two waves are directed along
the two coordinate axes, the leading cubic coefficient vanishes.
For the oblique pair above, a nonnegative
envelope $\chi$, and the scaling below,
the gain in Eq.~\eqref{cubic} is
\begin{equation}
 \epsilon^3\omega\left[\frac{a-1}{10}
                       \langle\chi^3\rangle_p+o(1)\right].
 \label{gainzero}
\end{equation}
Running the sequence backward reverses this leading gain.

Including the entropy correction, the cost is at most
$C\epsilon^2\omega^2/k^2$. Balancing this cost against the cubic
gain gives a speed $\omega/k$ of order $\epsilon k$, the size
of the change in force. For
$\epsilon=\delta k^{-1-\alpha}$ choose
$\omega=b_0 k^{1-\alpha}$ with $b_0/\delta$ sufficiently small.
The net power scales as $k^{-2-4\alpha}$, giving the second line
of Eq.~\eqref{result}. The spatial scale $1/k$ decreases as
$\tau^{1/(1-\alpha)}$, whereas a wave carried by a stationary
current travels at fixed speed and has a scale of order $\tau$.

\subsection{Upper bounds on the power}
The two constructions each single out a spatial scale. An arbitrary
driving potential can contain many scales, so we need a measure
of spatial variation that applies to all protocols. Let $g=f-\bar f$ and
$m=\bar\rho$. Define $G_j^2=\av{\int m|\nabla^j g|^2\dd x}$ and,
for $G_0>0$, $K=G_1/G_0$. The ratio $K$ measures the spatial variation of the
changing part of the force relative to its amplitude. At fixed
$p$, every positive-output protocol satisfies, for short periods,
\begin{equation}
 \begin{aligned}
 K&\ge c/\tau &&(u\not\equiv0),\\
 K&\ge c/\tau^{1/(1-\alpha)} &&(u=0,\ 0\le\alpha<1).
 \end{aligned}
 \label{resolution}
\end{equation}
The preceding constructions attain both bounds up to constant
factors. Consider first positive output in the presence of a
reference current. The diffusive term contains a gradient whose
contribution to the work integrates to zero over a cycle.
Subtracting this gradient bounds the root mean square relative
change in density by $C\tau G_0$ and gives
$\Pi\le C\tau^2G_0^2$ \cite{sm}. For $0<\alpha<1$, smoothing
$g$ over a distance $d$ incurs error $O(d^\alpha)$ and leaves
a gradient of order at most $d^{\alpha-1}$. Pairing the smoothed
force with the density change as in Sec.~S6 of Ref.~\cite{sm}
gives $G_0\le C[d^\alpha+\tau(1+d^{\alpha-1})]$.
The choice $d=\tau$ yields the upper bound in the first line of
Eq.~\eqref{result}. At $\alpha=0$ the estimate $G_0\le2$ suffices.

For controls subject to derivative bounds, interpolation gives
$G_0\le C_j\tau^jG_j$ at positive power \cite{sm}. Each additional
bounded derivative reduces the allowed amplitude of the varying
force by one power of the period. Since this amplitude enters the
power bound quadratically, the exponent increases by two.

The stronger restriction at zero current comes from the same
cancellation that produced Eq.~\eqref{cubic}. For a general
protocol write $z=f-f_*$ and $v=A_0^{-1}B_0 h$. This last
operator, defined on mean-zero functions in $L^2(p)$,
is bounded and self-adjoint even when the positive spectrum
of $A_0$ reaches zero \cite{sm}. Put $R=z-\nabla v$, and take
norms and pairings over $p\dd x\dd t/\tau$. The equations become
\begin{equation}
 \partial_t h=\nabla^*(R+hz),\qquad
 \Pi=-\|R\|^2-\langle R,hz\rangle .
 \label{boundedcontrol}
\end{equation}
Positive output requires $\|R\|\le\|hz\|$. In particular, the
rate of change of the density, tested against functions of
bounded mean-square size and gradient, is controlled by $\|hz\|$.
Integrating from $h(0)=0$ supplies a factor $\tau$.

The force change may concentrate in a small region, making the
product $hz$ large there. We estimate it by smoothing $z$ over a
distance $d$. The error is at
most $e=C d^\alpha$, while the smoothed gradient is bounded by
$M=C d^{\alpha-1}$. Testing the equation for $v$ with the density
change weighted by powers of the smoothed force gives, when
$\tau M$ is small \cite{sm},
\begin{equation}
 \|hz\|\le C e\|h\|,\quad
 \|h\|\le C\tau e\|z\|,\quad \|z\|\le Ce .
 \label{forces}
\end{equation}
For $0<\alpha<1$ take $d$ a sufficiently large multiple of
$\tau^{1/(1-\alpha)}$. Then $\Pi\le\|hz\|^2/4\le C\tau^2e^6$,
which has the same order as the power obtained from
Eq.~\eqref{gainzero}. With a bound on force alone one can take
$e$ constant. When the force gradient is bounded, we can use
the force itself with finite $M$ and zero smoothing error.
Equation~\eqref{boundedcontrol} then precludes positive work
at sufficiently short periods.

\begin{figure}[tb]
\centering
\includegraphics[width=.97\columnwidth]{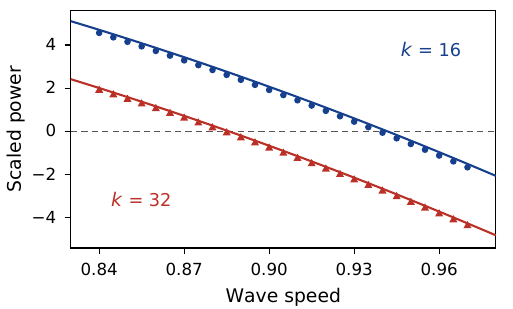}
\caption{The sign of the output depends on both wave speed and
wavelength. The ordinate is $10^4\pow/\epsilon^2$ and the abscissa
is $\beta$ in simulation units. Curves give the small-amplitude
prediction; points show 27 finite-amplitude grid calculations per wave number at
$\epsilon=0.16/k$.}
\label{stall}
\end{figure}

\subsection{Work and power at finite periods}
The orientation of the three modes also affects the sign of the
power in Eq.~\eqref{cubic} at finite amplitude. Consider a product
density with a flat
central region, $a=2$, $\epsilon=10^{-5}$, $k=4096$ and
$\tau=0.37451$ (rounded). Exact Fourier sums with a bound on the
nonlinear remainder give positive work for the oblique pattern
and negative work for both the reversed sequence and the
orthogonal pattern. The same force bound applies in all three
calculations, in which the entropy is free to vary \cite{sm}.

For the current-carrying case, consider a cloud with
$p=0.15\,\mathrm{sech}^2[(2x_1+x_2)/\sqrt5]\,
\mathrm{sech}^2[(x_1+2x_2)/\sqrt5]$.
We use simulation units with $\gamma=1$, $\theta_1=2$ and
$\theta_2=1$. Two waves travel in opposite directions in a
pair of regions related by inversion. At fixed $k$ the continuum
calculation gives
\begin{equation}
 \lim_{\epsilon\to0}\frac{\pow}{\epsilon^2}
 =\frac{\beta}{2}\left[J_0+J_2/k^2-\beta(I+G/k^2)\right],
 \label{speed}
\end{equation}
where the four coefficients are integrals of the reference
current, density and envelope \cite{sm}. The predicted speed
at which power changes sign is $0.942$ for $k=16$ and $0.886$
for $k=32$. At speed $0.91$ the nonlinear grid solutions at
$\epsilon=0.16/k$ give $\pow/\epsilon^2=1.44$ and $-1.24$ in
units of $10^{-4}$, respectively (Fig.~\ref{stall}).
Thus at fixed speed the power changes sign when the wavelength,
period and amplitude are halved together. An example at a shorter
period follows directly from the continuum calculation: taking
$F_{\max}=6$,
$k=4096$, and $\beta=0.2$ gives $\tau\simeq0.276$ and positive
power for all sufficiently small amplitudes \cite{sm}.

We also propagated particle trajectories at $k=8$,
$|\beta|=0.2$, and $\epsilon=0.06$. Mean powers for the forward
and reversed waves were $3.58\pm1.33$ and $-5.33\pm1.32$ in units
of $10^{-6}$ (one standard error, $65536$ independent pairs per
direction). At $k=16$ the forward signal was too small to resolve
at 8192 steps per cycle using antithetic pairs alone \cite{sm}.
For the forward cycle at $k=8$ the grid calculation gives a ratio
of work to heat absorbed from the hot reservoir of
$6.57\times10^{-6}$. Most of the heat passes between the reservoirs
with little change in positional entropy. The quoted power is
that delivered to the control potential before deducting the cost
of operating the apparatus.

\subsection{Spatial resolution and the role of the current}
Equation~\eqref{resolution} relates the duration of a cycle to
the spatial resolution required of the trap. At a fixed initial
density, a finite set of smooth bounded force profiles with
bounded gradients keeps $K$ bounded \cite{sm}. A minimum period
for positive work then persists however rapidly one varies their
intensities. In a physical trap inertia places a further limit
on the spatial scales accessible to an overdamped model
\cite{sivan}. For a particle of mass $m_{\rm p}$ and a dimensional
wave number $\kappa$, the momentum relaxation time $m_{\rm p}/\gamma$
should be short compared with the diffusion time
$\gamma/(\theta_1\kappa^2)$.

With full control of the potential the two power laws extend to
any fixed finite dimension for constant symmetric positive definite
mobility and diffusion matrices \cite{sm}. In coordinates in which
the mobility is the identity, two unequal diffusivities suffice
for the three-mode cycle. If all diffusivities are equal, positive
work is impossible.

In the plane the two coordinates are initially independent when
the reference current vanishes. Extracting work requires a transfer
of information between them \cite{info}. In Eq.~\eqref{cubic} the
gain then starts at cubic order while the cost is quadratic. The
effect on power can be large. For example, if the force difference
is bounded by a constant times the square root of the separation,
the optimal powers without and with a stationary current are of
orders $\tau^8$ and $\tau^3$, respectively. Their ratio decreases
as $\tau^5$.

\section{Conclusions}
For a Brownian gyrator the existence of a minimum operating period
depends on which changes of the trap are accessible. A quadratic
trap deforms the entire covariance ellipse. At constant entropy
the inequality between weighted area and thermodynamic length
rules out positive work at $P\le8\pi$ in our Gaussian comparison.
Starting from the same distribution and potential at the same
reservoir temperatures, we can draw work from the stationary
current by deforming the trap locally. Shortening the wavelength as
the period decreases allows positive work at every positive period,
with a single minimum of the potential and the same bounds on
stiffness and mean squared force.

For a force bounded throughout space, the admissible tails of the
distribution change. The short-period power then depends on the
current in the reference trap. With a bounded force gradient, a
stationary current permits an optimal power of order $\tau^4$,
whereas for a product density in two dimensions the optimum is
zero over an interval of short periods. In the latter case a
minimum operating period persists even with full control of the
shape of the potential. These results apply to stationary densities
compatible with a pointwise force bound, which precludes the
Gaussian return of Sec.~\ref{same}.

The two finite deformations of the Gaussian illustrate how small
the work below the harmonic threshold can be. They differ in both
shape and amplitude, so the sampling requirements are specific to
each protocol. To test the effect of the trap shape experimentally
one would measure the work of varying a calibrated force profile
and follow the return of the particle distribution. A static double
well or quartic potential delivers zero work by this mechanism.
For a tunable trap the question is whether the available controls
can reproduce the required spatial variation. The small values
of $W$ make both the force calibration and the accuracy of the
return important.

\section*{Data and verification}
The supplement contains the proofs for a pointwise bound on the
force. The ancillary files include the calculation scripts,
particle records and Lean source files. The archives for harmonic
traps and bounded forces retain their original notation.

The formal proof for Sec.~\ref{same} starts from the Langevin
equation driven by standard Brownian motion. It derives the
harmonic threshold from the law of the particle and constructs
smooth deformations with positive mean work for each $P>0$.
In both cases the expected work along particle trajectories
equals the cycle integral obtained from the probability current.
The formal proofs also cover the limit in Eq.~\eqref{qpair} and
the obstruction to Gaussian return under a pointwise force bound.
The numerical calculations at finite amplitude use the separate
profiles specified in the text.

\appendix

\section{Optimal quadratic correction at constant entropy}\label{quad}

The coefficient $3$ in Sec.~III comes from bounding the curvature of the projected metric and discarding one component of the tangent. To obtain $3\sqrt2$ we first bound the projected length in terms of the range of heights attained by the curve. Where this estimate falls short, the constraint that the inverted curve lies on a sphere allows us to recover part of the omitted length.

We evaluate all differentials on the tangent to a parametrized closed path. The estimates hold also at zero speed and allow both self-intersections and repeated traversals.

In the notation of Eq.~\eqref{flat}, put $r=R^{-1/4}$, $\dd\ell_0=\dd\ell/\sqrt d$ and $L_0=L/\sqrt d$. The auxiliary notation below is local to this appendix. With $A=2|F|$ and $k=3\sqrt2/4$, Eq.~\eqref{fixed} reads
\begin{equation}
 L_0^2\ge 4\pi A+kA^2,\qquad
 A=2|F|,\quad k=3\sqrt{2}/4 .
 \label{appgoal}
\end{equation}

Under the inversion $(U,V,H)=(X,Y,1)/R$, the height is $H=r^4$. Write $\omega=r^{-3}\dd U$ and $\nu=r^{-3}\dd V$. For a constant $b>0$ set $f(r)=2r(1-r^2/b^2)$. Differentiation gives
\begin{align}
 \dd\ell_0^2&=\omega^2+\nu^2+16\,\dd r^2,\nonumber\\
 2r^2\,\dd X+f\omega&=\dd(4Xr^2-2Xr^4/b^2).
 \label{twoid}
\end{align}

The exact differential in Eq.~\eqref{twoid} integrates to zero, so that $2F=-\oint f\omega$. We can therefore choose $b$ to make the extreme values of $f$ opposite in sign and equal in magnitude. Put
\begin{align*}
 M&=\max r,\qquad m=\max\{\min r,M/2\},\\
 b^2&=m^2-mM+M^2,\qquad a=f(m)=-f(M).
\end{align*}

The function $r$ attains both $m$ and $M$ along the path, and $0<b\le M\le1$. Since $3m^2-b^2=(2m-M)(m+M)\ge0$, $f$ decreases on $[m,M]$. If the path reaches $r<m$, then $m=M/2=b/\sqrt3$ and $f$ increases on $[0,m]$ from zero to $a$. Thus $|f|\le a$ on the entire path. If $a=0$ then $F=0$, so we may assume $a>0$.

To express the relevant range of $r$ in terms of $t=m/M$, put $p=1-t+t^2$. Then
\begin{align}
 t&=m/M,\qquad p=1-t+t^2,\qquad b^2=M^2p,\nonumber\\
 a&=2M(1-p)/p,\qquad
 \zeta=a^2/b^2=4(1-p)^2/p^3 .
 \label{appscale}
\end{align}

The restriction $1/2\le t\le1$ gives $3/4\le p\le1$, $a^2\le4/9$ and $\zeta\le16/27<3/5$.

To estimate the length required to pass between the extrema of $f$, put $h=r/b$, $s=f/(2b)=h-h^3$ and $\delta=(3h^2-1)/2$. Then $\dd f=-4\delta\,\dd r$. On the branch through $h=1$ we expand $1/\delta$ by writing $2/(3h^2-1)$ as a power series in $s$. The polynomial through seventh order is
\begin{align}
 \Phi(s)={}&1+\tfrac32s+3s^2+\tfrac{105}{16}s^3+15s^4
 \nonumber\\
 &+\tfrac{9009}{256}s^5+84s^6+\tfrac{415701}{2048}s^7 .
 \label{apppoly}
\end{align}

We need $|\delta\Phi(s)|\le1$ on both branches along the path. For the upper bound we use the following factorization, with the entries of $c$ ordered by increasing powers of $h$:
\begin{align*}
 &2048[2-(3h^2-1)\Phi(h-h^3)]\\
 &\qquad=(1-h)^8\sum_{i=0}^{15}c_i h^i,\\
 c={}&(6144,52224,245760,849024,\\
 &2405376,5921928,13119552,26761653,\\
 &50059368,81661242,107736648,107279100,\\
 &75972888,35750286,9976824,1247103).
\end{align*}

Positivity of the coefficients gives $\delta\Phi(s)\le1$. Moreover, $s\ge-\sqrt{\zeta}/2\ge-2/5$. Pairing each even power with the next odd power in Eq.~\eqref{apppoly} gives $\Phi(s)\ge2/5$. It remains to check the lower bound when $3h^2<1$. The other nonnegative root of $j-j^3=s$ is then $j=(\sqrt{4-3h^2}-h)/2$. Since $j^2+jh+h^2=1$, we have $1-3h^2\le3j^2-1$, and the upper bound at $j$ implies the lower bound at $h$.

We use this estimate to bound the contribution of the variation of $f$ to the projected length. Put $g=a^2-f^2$ and define
\[
 J_0(f)=\int_0^f\Phi(w/(2b))\sqrt{a^2-w^2}\,\dd w .
\]

The estimate on $\delta\Phi$ followed by Cauchy--Schwarz gives
\begin{align*}
 |f\omega|+|\dd J_0(f)|
 &\le |f|\,|\omega|+4\sqrt g\,|\dd r|\\
 &\le a\sqrt{\omega^2+16\,\dd r^2}.
\end{align*}

Cut the path at a point where $f=-a$ and another where $f=a$. On each arc, irrespective of reversals of $f$, the total variation of $J_0$ is at least $J_0(a)-J_0(-a)$. Since $\oint |f\omega|\ge|\oint f\omega|=A$, the projected length $L_p=\oint\sqrt{\omega^2+16\,\dd r^2}$ satisfies
\[
 aL_0\ge aL_p\ge A+2[J_0(a)-J_0(-a)] .
\]

Only even powers of $f$ survive the integration. On $[-a,a]$ the normalized weight $2\sqrt{a^2-f^2}/(\pi a^2)$ has second, fourth and sixth moments $a^2/4$, $a^4/8$ and $5a^6/64$, respectively, as follows by setting $f=a\sin\theta$. Hence
\begin{align}
 aL_0&\ge A+\pi a^2 B(\zeta),\label{appbasic}\\
 B(\zeta)&=1+\tfrac3{16}\zeta+\tfrac{30}{256}\zeta^2
 +\tfrac{420}{4096}\zeta^3 .\nonumber
\end{align}

To see when Eq.~\eqref{appbasic} implies Eq.~\eqref{appgoal}, consider any estimate of the form $aL_0\ge A+\pi a^2\beta$ with $\beta\ge0$. For Eq.~\eqref{appgoal} it suffices that
\begin{equation}
 \beta-1\ge\alpha\beta^2,\qquad \alpha=ka^2/4 .
 \label{apptest}
\end{equation}

Indeed, $1-4\alpha>0$ and completion of the square gives
\begin{align*}
 &(1-4\alpha)[(A+\pi a^2\beta)^2-a^2(4\pi A+kA^2)]\\
 &\quad=[(1-4\alpha)A+\pi a^2(\beta-2)]^2\\
 &\qquad+4\pi^2a^4(\beta-1-\alpha\beta^2).
\end{align*}

On $0<\zeta\le3/5$ the polynomial $B$ in Eq.~\eqref{appbasic} obeys
\begin{equation}
 4(B-1)\ge\zeta B^2(3/4+\zeta/6).
 \label{appfirst}
\end{equation}

To verify Eq.~\eqref{appfirst}, subtract the right-hand side from the left and divide by $\zeta^2$. In the resulting polynomial all coefficients of degree two and higher are negative. The polynomial is therefore concave on the interval and takes the positive endpoint values $1/48$ and $22345807/7864320000$.

For $kb^2\le3/4+\zeta/6$, Eq.~\eqref{appfirst} implies Eq.~\eqref{apptest} with $\beta=B$, which proves the result in this range. In the remaining case put $v=\sqrt2\,b^2-1$. Then $v>2\zeta/9$. We must also have $t>5/8$, since $t\le5/8$ would imply $p\le49/64$, $\zeta\ge12/25$ and $kb^2\le49k/64<3/4+\zeta/6$. Thus $m=\min r$, $p\ge49/64$ and $a^2\le3/8$, whence $a\le5/8$.

So far we have used only $\omega$ and $\dd r$ in the length element. The omitted component $\nu$ is constrained by the equation of the sphere and its differential:
\begin{align}
 U^2+V^2&=r^4(1-r^4),\nonumber\\
 U\omega+V\nu&=2(1-2r^4)\,\dd r
 \label{apptangent}
\end{align}

The first identity gives $|U|\le1/2$. The second relates the horizontal components of the tangent to the change in height. To exploit this relation we modify the integrand for $2F$ by an exact differential. The factor $g=a^2-f^2$ ensures that at both extrema $f=\pm a$ the coefficient of $\omega$ remains unchanged. For $0\le\lambda\le1/9$ put
\begin{align}
 \eta&=-f\omega-\dd(\lambda Ug)\nonumber\\
 &=-P_1\omega-8\lambda\delta fU\,\dd r,\qquad
 P_1=f+\lambda r^3g .
 \label{appshift}
\end{align}

Thus $\oint\eta=2F$. To express the length in terms of the modified integrand, write
\begin{align*}
 \omega_1&=\omega+8\lambda\delta U\,\dd r,\qquad
 \nu_1=\nu+8\lambda\delta V\,\dd r,\\
 u&=r^3f,\quad y_1=r^3a,\quad j_1=\delta(2r^4-1),\\
 \mathcal W&=(1-\lambda u)^2-(\lambda y_1)^2,\\
 \mathcal G&=(1+\lambda j_1)^2-(\lambda\delta)^2 .
\end{align*}

On expanding the squares and using Eq.~\eqref{apptangent} we find
\begin{align}
 a^2-P_1^2&=g\mathcal W,\nonumber\\
 \dd\ell_0^2&=\omega_1^2+\nu_1^2+16\mathcal G\,\dd r^2,\nonumber\\
 \eta&=-P_1\omega_1+8\lambda^2\delta r^3gU\,\dd r .
 \label{appshifted}
\end{align}

We now repeat the argument leading to Eq.~\eqref{appbasic}, adding to $\Phi$ a correction for the changes in the length and work integrands:
\begin{align}
 \Psi(f)&=\lambda(2b^4-1-3b^3f-b^2f^2)
 -\tfrac{21}8\lambda^2 \label{appadj}
\end{align}

We shall verify below that $\mathcal W,\mathcal G\ge0$ and
\begin{equation}
 |\delta(\Phi+\Psi)|+\lambda^2\delta y_1
 \le\sqrt{\mathcal W}\sqrt{\mathcal G}.
 \label{appkey}
\end{equation}

Define $J_\lambda'(f)=(\Phi+\Psi)\sqrt g$, evaluating $\Phi$ at $s=f/(2b)$. Since $\delta\ge0$, $|U|\le1/2$ and $\sqrt g\le a$, Eqs.~\eqref{appshifted} and \eqref{appkey} give
\begin{align*}
 |\eta|+|\dd J_\lambda(f)|
 &\le |P_1\omega_1|+4\sqrt{g\mathcal W\mathcal G}\,|\dd r|\\
 &\le a\,\dd\ell_0 .
\end{align*}

The second line follows by Cauchy--Schwarz applied to $\omega_1$ and $4\sqrt{\mathcal G}\,\dd r$. Splitting the path at $f=\pm a$ as before gives $aL_0\ge A+2[J_\lambda(a)-J_\lambda(-a)]$. Only the constant and quadratic terms of $\Psi$ survive integration over the symmetric interval. Using the moments calculated for Eq.~\eqref{appbasic} gives
\begin{align}
 aL_0&\ge A+\pi a^2[B(\zeta)+\Delta],\nonumber\\
 \Delta&=\lambda(2b^4-1-b^2a^2/4)-\tfrac{21}8\lambda^2 .
 \label{appimproved}
\end{align}

To prove Eq.~\eqref{appkey}, note that $t\ge5/8$ implies $t^2+t\ge1$ and hence $1/2\le t^2/p\le h^2\le1/p\le4/3$. Thus $h\ge7/10$ and $0\le\delta\le3/2$. We shall also use $r^6\le\delta$. For $h\ge1$ this follows from $r\le1$ and $\delta\ge1$. For $h<1$ it follows from $r\le h$ and $2h^6-3h^2+1=(h^2-1)(2h^4+2h^2-1)\le0$.

The bounds $2b^4=(1+v)^2>1$, $b\le1$, $|f|\le5/8$ and $\lambda\le1/9$ give
\[
 \Psi\ge-\tfrac19[3(\tfrac58)+(\tfrac58)^2]
       -\tfrac{21}{8\cdot81}\ge-\tfrac3{10}.
\]

Since $\Phi\ge2/5$, we have $\Phi+\Psi\ge0$. For the coefficient of $\lambda$ in $\Psi$ we use
\begin{equation}
 \delta(2b^4-1-3b^3f-b^2f^2)\le j_1-u .
 \label{applin}
\end{equation}

Subtracting the left-hand side of Eq.~\eqref{applin} from the right gives $b^4(1-h)^2$ times
\[
 6h^6+12h^5+9h^4-3h^3-8h^2-h+1 ,
\]
whose coefficients in powers of $h-7/10$ are positive. This proves Eq.~\eqref{applin}. Since $\delta\Phi\le1$, it now suffices to prove
\begin{align}
 \sqrt{\mathcal W}\sqrt{\mathcal G}
 &\ge1+\lambda(j_1-u)\nonumber\\
 &\quad-\lambda^2\delta(21/8-y_1).
 \label{approots}
\end{align}

For $0\le y\le1/6$ and $x\ge1-y$ we use $x-\sqrt{x^2-y^2}=y^2/(x+\sqrt{x^2-y^2})$ to obtain
\[
 \sqrt{x^2-y^2}\ge x-\tfrac23y^2\ge0 ,
\]
since $x+\sqrt{x^2-y^2}\ge2x-y\ge3/2$. For the two roots in Eq.~\eqref{approots} take $(x,y)=(1-\lambda u,\lambda y_1)$ and $(1+\lambda j_1,\lambda\delta)$, respectively. Both pairs satisfy the hypotheses by $|u|\le y_1\le5/8$ and $|j_1|\le\delta\le3/2$.

Multiplying the bounds and dropping the nonnegative fourth-order term in $\lambda$ shows that Eq.~\eqref{approots} follows if
\begin{align*}
 uj_1+\delta y_1
 &+\tfrac23[y_1^2(1+\lambda j_1)
 +\delta^2(1-\lambda u)]\\
 &\le\tfrac{21}8\delta .
\end{align*}

As $r^6\le\delta$, we have $y_1^2\le(5/8)^2\delta$. The left-hand side is thus at most
\[
 \delta\left[\tfrac54+\tfrac23
 \left((\tfrac58)^2\tfrac76+\tfrac32\tfrac{77}{72}\right)\right]
 \le\tfrac{21}8\delta .
\]

This proves the pointwise estimate~\eqref{appkey}.

We now take $\lambda=v/4$, which lies in the required interval since $0<v\le\sqrt2-1<4/9$. We also have $\alpha=3(1+v)\zeta/16\le1/10$. To meet the condition in Eq.~\eqref{apptest}, choose $\beta=1+\alpha+2\alpha^2+15\alpha^3/2$. Expanding $\beta-1-\alpha\beta^2$ gives $\alpha^3$ times
\[
 \tfrac52-19\alpha-19\alpha^2-30\alpha^3-\tfrac{225}4\alpha^4 ,
\]
which is positive on $[0,1/10]$. It remains to check that $B+\Delta\ge\beta$ in Eq.~\eqref{appimproved}. To bound the domain of the resulting polynomial inequality, put $z=\zeta$. For $p\ge49/64$ we have $4(1-p)\le21p^3/10$, so that Eq.~\eqref{appscale} gives $z\le21(1-p)/10$. Since $b^2\le p$ and $\sqrt2\le283/200$, it follows that
\begin{equation}
 v+\tfrac34z\le\tfrac{283}{200}p-1+\tfrac{63}{40}(1-p)
 \le\tfrac{91}{200}.
 \label{appcone}
\end{equation}

To compare the polynomials, put
\begin{align*}
 d_2&=(43v^2-28vz+6z^2)/128,\\
 d_3&=v^3/4-v^2z/16-18vz^2/128+420z^3/4096,\\
 T(x)&=(v^3z/32+9v^2z^2/128)x^2\\
 &\quad+405(x+v)^3z^3/8192,\\
 E(x)&=d_2x^4+d_3x^3-T(x).
\end{align*}

Substitution of $2b^4=(1+v)^2$ and $a^2=b^2z$ in Eq.~\eqref{appimproved} gives
\[
 \Delta=\tfrac v4[2v+v^2-(1+v)^2z/8]
       -\tfrac{21}8(v/4)^2 .
\]

Collecting terms yields $B+\Delta-\beta=E(1)$. Put $w=(200v+150z)/91$, so that Eq.~\eqref{appcone} gives $0<w\le1$. We can reduce the problem to showing $E(w)\ge0$. Indeed,
\[
 384d_2=2(3z-7v)^2+31v^2\ge0 .
\]

Further, $w^3T(1)\le T(w)$ by $w^3\le w^2$ and $(1+v)w\le w+v$. Hence
\[
 w^3 E(1)-E(w)=d_2w^3(1-w)+T(w)-w^3T(1)\ge0 .
\]

The advantage of this substitution is that $E(w)$ is homogeneous of degree six in $v$ and $z$. We can therefore check its sign on two intervals of the ratio of these variables. Write $N(v,z)=E((200v+150z)/91)$. For $0\le i\le6$, expansion in an auxiliary variable $y$ gives
\begin{align*}
 [y^i]\,N(2/5+y,1)&>1/20,\\
 [y^i]\,N(1,5/2+y)&>1/2 .
\end{align*}

Here $[y^i]$ denotes the coefficient of $y^i$. The least coefficient occurs at $i=0$ in the first expansion and at $i=6$ in the second. For $v\ge2z/5$ set $y=v/z-2/5$ in the first expansion and multiply by $z^6$. For $v<2z/5$ set $y=z/v-5/2$ in the second and multiply by $v^6$. In either case all terms are nonnegative. Thus $E(w)\ge0$, proving Eq.~\eqref{appgoal} and hence Eq.~\eqref{fixed}.


\begin{thebibliography}{99}
\bibitem{filliger} R. Filliger and P. Reimann, Brownian gyrator:
A minimal heat engine on the nanoscale,
\citeDOI{10.1103/PhysRevLett.99.230602}{Phys. Rev. Lett.
\textbf{99}, 230602 (2007)}.
\bibitem{argun} A. Argun, J. Soni, L. Dabelow, S. Bo, G. Pesce,
R. Eichhorn, and G. Volpe, Experimental realization of a minimal
microscopic heat engine, \citeDOI{10.1103/PhysRevE.96.052106}
{Phys. Rev. E \textbf{96}, 052106 (2017)}.
\bibitem{chiang} K.-H. Chiang, C.-L. Lee, P.-Y. Lai, and Y.-F. Chen,
Electrical autonomous Brownian gyrator,
\citeDOI{10.1103/PhysRevE.96.032123}
{Phys. Rev. E \textbf{96}, 032123 (2017)}.
\bibitem{das} B. Das, S. K. Manikandan, and A. Banerjee,
Inferring entropy production in anharmonic Brownian gyrators,
\href{https://doi.org/10.1103/PhysRevResearch.4.043080}{Phys. Rev. Research \textbf{4}, 043080 (2022)}.
\bibitem{load} O. Movilla Miangolarra, A. Taghvaei, and T. T. Georgiou,
A matching principle for power transfer in stochastic thermodynamics,
\href{https://doi.org/10.1109/LCSYS.2023.3285544}{IEEE Control Syst. Lett. \textbf{7}, 2107 (2023)}.
\bibitem{lin} W. Lin, Y.-H. Liao, P.-Y. Lai, and Y. Jun,
Stochastic currents and efficiency in an autonomous heat engine,
\citeDOI{10.1103/PhysRevE.106.L022106}
{Phys. Rev. E \textbf{106}, L022106 (2022)}.
\bibitem{harvest} O. Movilla Miangolarra, A. Taghvaei, R. Fu,
Y. Chen, and T. T. Georgiou, Energy harvesting from anisotropic
fluctuations, \citeDOI{10.1103/PhysRevE.104.044101}
{Phys. Rev. E \textbf{104}, 044101 (2021)}.
\bibitem{geometry} O. Movilla Miangolarra, A. Taghvaei, Y. Chen,
and T. T. Georgiou, Geometry of finite-time thermodynamic cycles
with anisotropic thermal fluctuations,
\citeDOI{10.1109/LCSYS.2022.3184912}
{IEEE Control Syst. Lett. \textbf{6}, 3409 (2022)}.
\bibitem{entropy} O. Movilla Miangolarra, A. Taghvaei, and
T. T. Georgiou, Minimal entropy production in the presence of
anisotropic fluctuations, \citeDOI{10.1109/TAC.2024.3436748}
{IEEE Trans. Autom. Control \textbf{70}, 845 (2025)}.
\bibitem{book} O. Movilla Miangolarra, Energy harvesting from
anisotropic temperature fields, in
\citeDOI{10.1007/978-3-031-68066-3_4}{\textit{Stochastic
Thermodynamic Treatment of Thermal Anisotropy}} (Springer, Cham,
2024), Chap.~4, pp.~51--79.
\bibitem{refined} J. Ventura Siches, O. Movilla Miangolarra, and
T. T. Georgiou, Refined bounds on energy harvesting from anisotropic
fluctuations, \citeDOI{10.1103/PhysRevE.109.064155}
{Phys. Rev. E \textbf{109}, 064155 (2024)}.
\bibitem{thesis} J. Ventura Siches,
\href{https://escholarship.org/uc/item/55d261k1}
{Anisotropy-driven energy harvesting}, Ph.D. thesis, University
of California, Irvine, 2025, Secs.~4.2.1 and 4.2.2.
\bibitem{critical} P. Zhao and G. Xu, Critical cycle periods for work
extraction from a Brownian gyrator under entropy constraints,
\href{https://arxiv.org/abs/2612.36089v1}{arXiv:2612.36089v1}.
\bibitem{zhong} A. Zhong, A. G. Frim, and M. R. DeWeese,
Optimal active engines obey the thermodynamic Lorentz force law,
\href{https://doi.org/10.1103/d93v-2j2b}{Phys. Rev. E \textbf{114}, L042106 (2026)};
\href{https://arxiv.org/abs/2512.17087v3}{arXiv:2512.17087v3}, note [62].
\bibitem{woo} C.-U. Woo, J. Choi, and H. Rieger, Trajectory
statistics govern mechanical power transfer in active baths,
\href{https://arxiv.org/abs/2609.17047v2}{arXiv:2609.17047v2}.
\bibitem{beyen} A. Beyen, C. Maes, and J.-H. Pei,
Coupling an elastic string to an active bath: The emergence of inverse damping,
\href{https://doi.org/10.1103/g1zm-23sq}{Phys. Rev. E \textbf{112}, L042103 (2025)}.
\bibitem{huber} A. Huber, On the isoperimetric inequality on surfaces
of variable Gaussian curvature, \citeDOI{10.2307/1969630}
{Ann. Math. \textbf{60}, 237 (1954)}, Theorem 3.
\bibitem{bol} G. Bol, Isoperimetrische Ungleichungen f\"ur Bereiche
auf Fl\"achen, Jahresber. Dtsch. Math.-Ver. \textbf{51}, 219 (1941).
\bibitem{fiala} F. Fiala, Le probl\`eme des isop\'erim\`etres sur
les surfaces ouvertes \`a courbure positive,
\citeDOI{10.1007/BF01378068}{Comment. Math. Helv.
\textbf{13}, 293 (1941)}.
\bibitem{osserman} R. Osserman, The isoperimetric inequality,
Bull. Am. Math. Soc. \textbf{84}, 1182 (1978), Theorem 4.3,
Eq.~(4.25), p.~1206.
\bibitem{frim} A. G. Frim and M. R. DeWeese,
Geometric bound on the efficiency of irreversible thermodynamic cycles,
\citeDOI{10.1103/PhysRevLett.128.230601}
{Phys. Rev. Lett. \textbf{128}, 230601 (2022)}.
\bibitem{fu} R. Fu, A. Taghvaei, Y. Chen, and T. T. Georgiou,
Maximal power output of a stochastic thermodynamic engine,
\citeDOI{10.1016/j.automatica.2020.109366}
{Automatica \textbf{123}, 109366 (2021)}.
\bibitem{patron} A. Patr\'on, C. A. Plata, and A. Prados,
Minimum time connection between non-equilibrium steady states:
the Brownian gyrator, \citeDOI{10.1088/1751-8121/ad909a}
{J. Phys. A: Math. Theor. \textbf{57}, 495004 (2024)}.
\bibitem{interior} B. Driver,
\href{https://mathweb.ucsd.edu/~bdriver/231-02-03/Lecture_Notes/elliptic-pde-1.pdf}{2nd order differential operators},
Math 231, UC San Diego, Theorem 3.3.
\bibitem{ou} A. Lunardi, G. Metafune, and D. Pallara, The Ornstein--Uhlenbeck semigroup in finite dimension, \citeDOI{10.1098/rsta.2020.0217}{Phil. Trans. R. Soc. A \textbf{378}, 20200217 (2020)}.
\bibitem{fuvar} R. Fu, O. Movilla Miangolarra, A. Taghvaei, Y. Chen, and T. T. Georgiou,
Stochastic thermodynamic engines under time-varying temperature profile,
\href{https://doi.org/10.1016/j.automatica.2023.111361}{Automatica \textbf{159}, 111361 (2024)}.
\bibitem{quan} J.-F. Chen and H. T. Quan, Optimal control theory for
maximum power of Brownian heat engines,
\href{https://doi.org/10.1103/PhysRevE.110.L042105}{Phys. Rev. E \textbf{110}, L042105 (2024)}.
\bibitem{sm} Supplement to this article, included after the references. Sections S1--S6 concern pointwise bounded forces.
\bibitem{chaudhuri} D. Chaudhuri, A. Raju, and A. Dhar, Pumping single-file
colloids: Absence of current reversal,
\href{https://doi.org/10.1103/PhysRevE.91.050103}{Phys. Rev. E \textbf{91}, 050103(R) (2015)}.
\bibitem{pump} D. M. Busiello, C. Jarzynski, and O. Raz,
Similarities and differences between non-equilibrium steady states and
time-periodic driving in diffusive systems,
\href{https://doi.org/10.1088/1367-2630/aade61}{New J. Phys. \textbf{20}, 093015 (2018)}.
\bibitem{imitate} O. Shpielberg and T. Nemoto,
Imitating nonequilibrium steady states using time-varying equilibrium force in many-body diffusive systems,
\href{https://doi.org/10.1103/PhysRevE.100.032104}{Phys. Rev. E \textbf{100}, 032104 (2019)}.
\bibitem{sivan} M. Sivan and O. Farago, Probability distribution of
Brownian motion in periodic potentials,
\href{https://doi.org/10.1103/PhysRevE.98.052117}{Phys. Rev. E \textbf{98}, 052117 (2018)}.
\bibitem{info} M. P. Leighton, J. Ehrich, and D. A. Sivak,
Information arbitrage in bipartite heat engines,
\href{https://doi.org/10.1103/PhysRevX.14.041038}{Phys. Rev. X \textbf{14}, 041038 (2024)}.
\end{thebibliography}
\end{document}


\begin{center}
{\large\bfseries Supplemental Material for\\[2pt]
When does a Brownian gyrator have a minimum cycle period for positive work?}\\[8pt]
Pengfei Zhao$^{1,2,*}$ and Guanyun Xu$^3$\\[4pt]
{\small
$^1$Sinopec (Beijing) Research Institute of New Energy Technology Co., Ltd.,
Beijing 100083, China\\
$^2$State Key Laboratory of Deep Geothermal Resources, Beijing 100083, China\\
$^3$College of Mechanical Engineering, Zhejiang University of Technology,
Hangzhou, China\\
$^*$\texttt{zhaopengfei.xxsy@sinopec.com}}
\end{center}
We consider the short-period power of the Brownian gyrator when
a single bound applies to the force at every point of the plane,
as in Sec.~VI of the main text. We denote this bound by $F$.
The stiffness and mean squared force bounds of Sec.~V allow the
force to grow at large distances. The power laws derived here rely
on the stronger restriction on the force itself. The harmonic
analysis appears in the main text and its Appendix.

When the steady state carries a current, the two bounds of
Secs.~S1--S3 have the same exponent. The reason is most easily
seen by following a density wave moving with the current (Sec.~S2).
At fixed speed the wavelength decreases in proportion to the period,
and the bounds on the force and its spatial derivatives determine
how large the wave can be. No other protocol can improve the
resulting exponent (Sec.~S3 and Appendix~\ref{app:local}).
At finite wavelength we compare the predicted power with grid
solutions and particle trajectories (Sec.~S4). Section~S5 identifies
the formal proofs of the power bounds. A different question arises
when the trap sustains no current before driving begins. Under a
bound on force differences, the two types of steady state can obey
different power laws. Section~S6 derives both laws, determines
when positive work is lost at short periods in the absence of a
steady current, and treats systems with more than two coordinates.
\section{Power and control constraints}
Let $\theta_i=k_{\rm B}T_i$, with $\theta_1>\theta_2>0$, and let
$\gamma>0$ denote the drag coefficient. A smooth potential
$U(t,x)$, prescribed in advance and periodic in time with period $P$,
acts on the particle throughout the plane. With $\Theta=\operatorname{diag}
(\theta_1,\theta_2)$ and $B_t$ a standard planar Brownian motion, the
particle position, probability density and current obey
\begin{align}
 \gamma\dd X_t &= f(t,X_t)\dd t+\sqrt{2\gamma\Theta}\dd B_t,
 & f&=-\nabla U, \nonumber\\
 \partial_t\rho&=-\dv J, & \gamma J&=\rho f-\Theta\nabla\rho .
 \label{model}
\end{align}
We consider smooth, strictly positive periodic densities of unit mass
and require $|f(t,x)|\le F$ at all times and positions, with $F>0$.
An overbar denotes the average over one period, taken at fixed position
for a field. Unless otherwise indicated, spatial integrals extend over
$\bR^2$. We count the mean work $W$ per cycle as positive when the
particle delivers work to the controller. The output power is then
\begin{equation}
 \pow=\frac WP=-\av{\int f\cdot J\dd x}.
 \label{work}
\end{equation}
If $\rho\,\partial_t U$ is absolutely integrable over space and one
period, \eqref{work} also equals $-\av{\int \rho\,\partial_t U\dd x}$.
To obtain this form, multiply the continuity equation by $U$ and a
radial cutoff of radius $R$. The energy inside the cutoff returns
to its initial value after one period. Since
$|U(t,x)|\le\max_s|U(s,0)|+F|x|$, the term from differentiating the
cutoff is bounded by a constant times the integral of $|J|$ outside
radius $R$. This integral tends to zero by the estimates of Sec.~S3.

For a fixed unit of length $L_0$, the position entropy in units of
$k_{\rm B}$ is $H(\rho)=-\int\rho\log(\rho L_0^2)\dd x$. We use
$H=\log(2\pi e d/L_0^2)$ to assign an area $d$ to a state of given
entropy. For a Gaussian of covariance $\Sigma$ this gives
$d=\sqrt{\det\Sigma}$, a relation that need not hold for a
non-Gaussian state.

The force limit, the drag and the colder bath set the scales of
length, time and power:
\begin{equation}
 \ell=\theta_2/F,\qquad t_*=\gamma\theta_2/F^2,\qquad
 \pow_* = F^2/\gamma,\qquad \tau=P/t_* .
 \label{units}
\end{equation}
For a nonnegative integer $r$ we impose
\begin{equation}
 \|f\|_\infty\le F,\qquad
 \ell^j\|\nabla^j f\|_\infty\le F A_j,\quad 1\le j\le r ,
 \label{bounds}
\end{equation}
where we use Euclidean tensor norms and fixed positive constants
$A_j$. At $r=0$ we bound only the force. The bounds are the same at
all periods and place no restriction on the time derivatives of
the controls.
\paragraph{Power under spatial derivative bounds.}
Write $\pow_+=\max(0,\pow)$ and $a=\theta_1/\theta_2$. Every
protocol satisfying \eqref{model}--\eqref{bounds} obeys
\begin{equation}
 \frac{\pow_+}{\pow_*}\le C(a,r,A_1,\ldots,A_r)\tau^{2r+2},
 \qquad 0<\tau\le1 .
 \label{upper}
\end{equation}
Now suppose that a smooth positive stationary density $\rho_*$
in a potential $U_*$ carries a nonzero current. Assume that the
density has finite second moment, that all derivatives of positive
order of $\log\rho_*$ and $U_*$ are bounded, and that the stationary
force lies strictly within the bounds \eqref{bounds}, with uniform
margins. Then for some $c,\tau_0>0$,
\begin{equation}
 c\tau^{2r+2}\le
 \sup_{\rho(0)=\rho_*,\ H(\rho(t))=H(\rho_*)}
 \frac{\pow}{\pow_*}
 \le C\tau^{2r+2},\qquad 0<\tau<\tau_0 .
 \label{main}
\end{equation}
The lower constant may depend on the steady state and the margins.
Thus the optimal exponent persists at fixed initial density and
constant entropy. The bounds leave the optimal prefactor
undetermined. For work per cycle, multiplication by $P$
increases the exponent by one.

The absolute bounds \eqref{bounds} permit finer spatial variations
as the amplitude of the oscillating force decreases. To measure
variation relative to amplitude, write $m=\bar\rho$, $g=f-\bar f$
and, for $g\not\equiv0$, define
\begin{equation}
 K^2=\ell^2\frac{\av{\int m|\nabla g|^2\dd x}}
                    {\av{\int m|g|^2\dd x}} .
 \label{resolution}
\end{equation}
At fixed $m$, rescaling $g$ by a nonzero constant leaves this ratio
unchanged. For finite $K$, positive power requires
\begin{equation}
 \tau\ge\frac{c_a}{(1+K)\log(2+K)},\qquad
 \tau\ge\frac{c_{a,A_1}}{1+K}\quad\text{if }r\ge1 .
 \label{floor}
\end{equation}
A uniform bound on $K$ therefore imposes a minimum period for
positive work. The logarithm in the first estimate comes from the
local bound on the density gradient.

\paragraph{Comparison with translation on a ring.}
The role of the wavelength is especially simple on the ring driven
by a constant torque \cite{zhong}. Let $x$ denote the angle,
$B>0$ the torque and $\theta$ the bath energy. Consider the translating
density $\rho=[1+\epsilon\cos n(x-\beta t)]/(2\pi)$, where $n$ is a
positive integer. By continuity $J=\beta\rho+b$, with $b$ independent
of position. Periodicity of the control potential then gives, with
$I_{\rm R}=\int_0^{2\pi}1/\rho\dd x=4\pi^2/\sqrt{1-\epsilon^2}$,
\[
 \gamma b=\frac{2\pi(B-\gamma\beta)}{I_{\rm R}},\qquad
 U_x=(B-\gamma\beta)\left(1-\frac{2\pi}{I_{\rm R}\rho}\right)
      -\theta\partial_x\log\rho .
\]
The power delivered to the controller is
$\beta\int\rho U_x\dd x=\beta(B-\gamma\beta)(1-\sqrt{1-\epsilon^2})$.
For $0<\epsilon<1/2$ and bounded $\beta$, the $j$th spatial derivative
of the control force is bounded by $C_j\epsilon n^{j+1}$. Fix
$0<\beta_0<B/\gamma$ and choose $n=\lceil2\pi/(\beta_0P)\rceil$ and
$\beta=2\pi/(nP)$. The wave then travels one wavelength in time
$P$. As $P\to0$, $\beta\to\beta_0$, so the choice
$\epsilon=\delta n^{-r-1}$ gives power of order $P^{2r+2}$.
On the ring the torque supplies the energy, and the initial density
changes with the wavelength. On the plane the temperature difference
sustains the current, and we can keep the initial density fixed.

\section{A cycle that extracts work from a steady current}

To obtain the lower bound in \eqref{main}, we confine the wave to
a region where one component of the current has a definite sign.
We retain physical units, fixed throughout the comparison of
derivatives of different orders. Write
\begin{equation}
 u=-\nabla U_*-\Theta\nabla\log\rho_*,
 \qquad \dv(\rho_*u)=0,\qquad
 \inner{v}=\int\rho_*v\dd x .
\end{equation}
The velocity of the steady probability current is $u/\gamma$.
Its first component cannot vanish identically. Otherwise $\rho_*u_2$
would be independent of $x_2$ and, being integrable, would vanish
as well. Reversing the first axis if necessary, choose a ball on
which $u_1>v_0>0$ and a nonzero smooth real envelope $\chi$ supported
strictly inside the ball. Take a speed $0<\beta<v_0/\gamma$ and set
\begin{equation}
 \omega=\frac{2\pi}{P},\qquad k=\frac{\omega}{\beta},\qquad
 s=\omega t,\qquad \epsilon=\delta k^{-r-1}.
 \label{scaling}
\end{equation}
The amplitude $\epsilon$ is dimensionless, with the units of
$\delta$ chosen accordingly. For a fixed reference length $L_0$ we
choose $\delta$ so that $\epsilon k L_0$ is small for all sufficiently
large $k$. Constants below may depend on the units, reference state,
envelope and speed. Since the wave is localized, its wave number $k$
need not be an integer.

\subsection{A density wave with fixed initial state and entropy}

We write the density perturbation as a divergence to conserve mass.
For this purpose introduce the operators
\begin{equation}
 \A v=-\rho_*^{-1}\dv(\rho_*\nabla v),\quad
 L_2v=-\rho_*^{-1}\partial_2(\rho_*\partial_2 v),\quad
 \dif=u\cdot\nabla,\quad \calC=(\theta_2-\theta_1)L_2 .
\end{equation}
We suppress the fixed reference area in logarithms of densities.
To adjust the entropy, choose a smooth function $\zeta$ of compact
support such that $b=\A\zeta$ satisfies $\inner{b\log\rho_*}=1$.
Such a choice is possible since
$\rho_*\A\log\rho_*=-\Delta\rho_*$ cannot vanish identically:
a positive harmonic function on the plane cannot be integrable.
By shrinking the ball carrying the wave we can give $\zeta$ and
$\chi$ disjoint supports. Set
\begin{align}
 \xi_0(x,s)&=k^{-2}\chi(x)\cos(kx_1-s),&
 \xi&=\xi_0-\inner{(\A\xi_0)\log\rho_*}\zeta,\nonumber\\
 z&=\A\xi,\qquad w=z(x,s)-z(x,0),&
 h&=\epsilon w+\eta(s)b,\qquad \rho=\rho_*(1+h).
 \label{density}
\end{align}
The coefficient of the correction in $\xi$, together with any fixed
number of its phase derivatives, is $O(k^{-N})$ for every $N$.
This follows by transferring $\A$ to $\log\rho_*$ and integrating
by parts in $x_1$. Both $z$ and $b$ have zero weighted mean, so the
mass is unchanged. Moreover, $\inner{z\log\rho_*}=0$, eliminating
the entropy change linear in the wave amplitude.

The remaining condition for constant entropy is a scalar equation for $\eta$:
\begin{equation}
 \eta+\inner{(1+h)\log(1+h)-h}=0 .
 \label{entropy}
\end{equation}
Near $(\epsilon,\eta)=(0,0)$ the derivative of the left-hand side
with respect to $\eta$ exceeds $1/2$ uniformly in $k$ and in the
phase. The implicit function theorem therefore gives a periodic
solution near zero with $\eta(0)=0$, $|h|\le1/2$ and
$\partial_s^j\eta=O(\epsilon^2)$ for each fixed $j\ge0$.
The last estimate follows by differentiating \eqref{entropy}:
the remainder is quadratic at the origin and the phase derivatives
of $z$ are uniformly bounded. We thus have $\rho(0)=\rho_*$
for every $P$. Subtracting $z(x,0)$ is what fixes the initial state.
It also makes the entropy correction depend on phase, at a cost in
power that we calculate below.

\subsection{Realizing the wave with one potential}

The prescribed density must be generated by a single scalar
potential. Following the inverse construction for a diffusing
density \cite{pump,imitate,minimal}, we seek this potential in the form
\begin{equation}
 U=U_*-\theta_1\log(1+h)+\psi .
 \label{potential}
\end{equation}
The logarithmic term cancels diffusion of the perturbation along the
direction of travel. Substitution in \eqref{model} gives
\begin{equation}
 \A_h\psi:=-\rho_*^{-1}\dv[\rho_*(1+h)\nabla\psi]
 =-\gamma\omega h_s-\dif h-\calC h=:R .
 \label{inverse}
\end{equation}
A subscript $s$ denotes a phase derivative. Since $\calC$ involves
only derivatives transverse to the wave, $\calC z=O(1)$ even at large
$k$.

We first bound the mean square of $\nabla\psi$ with respect to the
steady density. Write $\|v\|_*^2=\inner{|v|^2}$ and fix the additive
constant in $\psi$ by imposing zero unweighted mean on a ball
containing the supports of the perturbations. Locally $H^1$
functions with this normalization and finite $\|\nabla v\|_*$
form a complete space in the gradient norm. Indeed, on each larger
fixed ball the density has a positive lower bound and the
normalization gives a Poincar\'e inequality. The right-hand side
of the potential equation has zero weighted mean. For
$\epsilon k\le1$ in the fixed units, it satisfies
\begin{equation}
 |\inner{Rv}|\le C\epsilon\|\nabla v\|_* .
\end{equation}
For the time derivative we have $h_s=\A(\epsilon\xi_s+\eta_s\zeta)$
and $\|\nabla\xi_s\|_*=O(1/k)$, so its contribution is bounded by
$C|\omega|(\epsilon/k+\epsilon^2)\|\nabla v\|_*$. Since the steady
current is divergence free, integration by parts transfers $\dif$
to $v$. The bound $\|\partial_2 h\|_*=O(\epsilon)$ handles $\calC$.
The weak form of \eqref{inverse} is coercive, and the Lax--Milgram
theorem gives a unique normalized solution. Differentiating the weak
form with respect to phase gives
\begin{equation}
 \|\nabla\partial_s^j\psi\|_*\le C_j\epsilon .
 \label{energy}
\end{equation}
Indeed, the inverse is uniformly bounded and the operator depends
smoothly on $s$ in norm. Whenever a phase derivative acts on a
coefficient, the accompanying gradient of the solution carries
fewer phase derivatives. The estimate thus follows by induction.

Because $\rho_*$ is small in the tails, \eqref{energy} gives little
control of the force far from the wave. We obtain a pointwise bound
first near the sources and then in the exterior. For centers in a
fixed compact neighborhood of the sources use the local coordinates
$y=k(x-x_0)$ on balls about $x_0$. In divergence form the coefficient
$\rho_*(1+h)$ is bounded away from zero and has bounded derivatives
of every fixed order in $y$. The rescaled source $k^{-2}\rho_*R$
and its derivatives of the same orders are $O(\epsilon/k)$.
In two dimensions this change of scale preserves the integral of
the squared gradient. After subtraction of the local mean,
\eqref{energy}, interior elliptic estimates \cite{interior} and
Sobolev embedding on smaller balls give, for $i\ge1$,
\begin{equation}
 |\nabla^i\partial_s^j\psi|\le C_{ij}\epsilon k^i .
 \label{point}
\end{equation}
For the phase derivatives we apply the interior estimates
successively on nested balls, starting with $j=0$.

Outside a fixed circle enclosing the sources and the normalization
ball, $v=\partial_s^j\psi$ satisfies $\dv(\rho_*\nabla v)=0$.
Let $M$ be its maximum on the circle. The truncation
$\min\{1,(v-M)_+\}$, extended by zero inside, belongs to the
normalized energy space. Testing the equation with this function
shows that its squared gradient norm is zero, so the truncation
vanishes. Repeating the argument for $-v$ bounds the exterior values
by the boundary extrema, which are $O(\epsilon k)$ by \eqref{point}
and the normalization. On unit balls away from the circle in the
exterior, the equation $\Delta v+\nabla\log\rho_*\cdot\nabla v=0$
and the bounded derivatives of $\log\rho_*$ extend \eqref{point}
to the whole plane. We conclude that
\begin{equation}
 \|\nabla^j(f-f_*)\|_\infty\le C_j\epsilon k^{j+1},
 \qquad 0\le j\le r,\qquad f_*=-\nabla U_* .
 \label{amplitude}
\end{equation}
Here the chain rule gives the same bound for the logarithmic term
in the potential. Choosing $\delta$ sufficiently small thus ensures
\eqref{bounds}. For each fixed $k$ the drift is bounded and globally
Lipschitz, so the particle equation has a unique solution from
each initial point. To verify that its law follows the prescribed
density, write both evolutions in integral form with the heat kernel
of $\Theta/\gamma$. For the difference $\mu_t$ between the two laws
the spatial derivative of the kernel gives
\[
 \|\mu_t\|_{\rm TV}\le C\int_0^t(t-s)^{-1/2}\|\mu_s\|_{\rm TV}\dd s .
\]
Here $\|\cdot\|_{\rm TV}$ denotes total variation. The integral
representations follow by testing against the backward heat
evolution of a smooth function of compact support and applying
It\^o's formula to the particle. On an interval of length $\Delta$
with $2C\sqrt\Delta<1$ the supremum of the difference must vanish.
Iteration proves equality at every finite time. At fixed $k$ the
exterior estimate also bounds the phase derivatives of the potential
perturbation. By Fubini's theorem the expectation of the work
$-\int_0^P\partial_tU(t,X_t)\dd t$ along a trajectory is therefore
$P\pow$.
\subsection{Work and the cost of fixing the initial distribution}

Write $I=\inner{\chi^2}$ and $E_b=\inner{|\nabla\zeta|^2}$. The
wave supplies power, while the adjustment of the entropy dissipates
part of it. To leading order the two contributions are
\begin{equation}
 \frac{\pow}{\epsilon^2}
 =\frac{\beta}{2}\inner{\chi^2(u_1-\gamma\beta)}
 -\frac{\gamma\beta^2 I^2 E_b}{8}(\epsilon k)^2+O(k^{-1}) .
 \label{wavepower}
\end{equation}
To separate them, integrate the work by parts in time. The static
potential gives zero on averaging, and $\log(1+h)h_s$ is a total
phase derivative. Hence
\begin{equation}
 \pow=\epsilon\omega\av{\inner{\psi\A\xi_s}}
       +\omega\av{\eta_s\inner{\psi b}} .
 \label{split}
\end{equation}
For the first term, test \eqref{inverse} with $\xi_s$. Replacing
$\A_h$ by $\A$ changes the pairing by at most $C\epsilon^2/k$,
according to \eqref{energy}. The source terms containing $\eta b$
are negligible because the supports are disjoint except for the
rapidly decaying correction in $\xi_s$. The contribution of the
static profile $z(x,0)$ vanishes on averaging its pairing with
$\xi_s$. Writing $\varphi=kx_1-s$, we have
\[
 z=\chi\cos\varphi+O(k^{-1}),\quad z_s=\chi\sin\varphi+O(k^{-1}),
 \quad \dif z=-ku_1\chi\sin\varphi+O(1).
\]
Up to a correction that decays faster than any inverse power of
the wave number, $\xi_s=k^{-2}\chi\sin\varphi$. Averaging
$\sin^2\varphi$ over the phase now gives the first term of
\eqref{wavepower}, with an error $O(k^{-1}+\epsilon)$ after
division by $\epsilon^2$.

For the second term we differentiate \eqref{entropy} and use
$\inner{w^2}=I(1-\cos s)+O(k^{-1})$. The error has the same order
after phase differentiation, so
\[
 \eta_s=-\epsilon^2\inner{w z_s}+O(\epsilon^3)
       =-\tfrac12\epsilon^2 I\sin s+O(\epsilon^2/k+\epsilon^3).
\]
Testing \eqref{inverse} with $\zeta$ gives
$\inner{\psi b}=-\gamma\omega\eta_s E_b+O(\epsilon^2+\epsilon/k)$.
Again only the rapidly decaying correction to the wave overlaps
the support of $\zeta$, and the nonlinear part of the weak form
is $O(\epsilon^2)$ by \eqref{energy}. Substitution in \eqref{split}
gives \eqref{wavepower} uniformly for $\epsilon k\le1$.

In the dimensionless units of Sec.~VI, $C_H=I^2 E_b/8$. The first
term is positive because the wave travels more slowly than the
component $u_1/\gamma$ of the current velocity throughout the
support of the envelope. For $r=0$ the loss in the normalized power
remains of order $\delta^2$. We first choose $\delta$ small enough
to leave a positive balance and then take $k$ large. For $r\ge1$
the loss tends to zero. Equations \eqref{scaling} and \eqref{amplitude}
therefore give the lower bound in \eqref{main}. Reversing the wave
(signed $\beta<0$, $\omega=\beta k$, $P=2\pi/|\omega|$) reverses the
contribution from the current, whereas the drag and entropy
correction still dissipate energy.

\subsection{A class of steady traps}

A trap with a single minimum suffices to sustain the current in
\eqref{wavepower}. Take two directions $n=(p,q)$ and $m_0=(q,p)$
with $p^2+q^2=1$, $pq\ne0$ and $p^2\ne q^2$. Write
$\theta_e=e^\top\Theta e$ and set
\begin{align}
 \log\rho_*&=l_1(n\cdot x)+l_2(m_0\cdot x)-\log Z,\nonumber\\
 U_*&=-\theta_n l_1(n\cdot x)-\theta_{m_0}l_2(m_0\cdot x).
 \label{background}
\end{align}
Let the functions $l_i$ be smooth, strictly concave and even, with
asymptotically linear tails and all derivatives of positive order
bounded. Scaled negative logarithms of hyperbolic cosines are one
example. With $\mathcal R(x_1,x_2)=(x_2,-x_1)$ and
$\kappa=-(\theta_1-\theta_2)pq$, the directions $n,m_0$ are
eigenvectors of $\Theta+\kappa\mathcal R$ with eigenvalues
$\theta_n,\theta_{m_0}$, respectively. Thus
$\rho_*u=\kappa\mathcal R\nabla\rho_*$ is divergence free and
nonzero. At $p=1,q=0$, by contrast, the same formula gives a
product density with zero current. Tilting the two directions
changes the entropy by $-\log|p^2-q^2|$ through the Jacobian of
the coordinate transformation. Multiplying both profile widths
by $\sqrt{|p^2-q^2|}$ restores the original entropy.

We can also make the force and its derivatives uniformly small.
Replacing $l_i(y)$ by $l_i(y/L)$ and normalizing the density
multiplies the supremum norm of the $j$th force derivative by
$L^{-j-1}$. For any finite list of positive bounds, a single
sufficiently large $L$ gives strict margins at all periods while
preserving a nonzero current. This choice fixes both the initial
density and its entropy.
\section{Why no protocol can improve the exponent}

For the upper bound we allow both the initial density and the
entropy history to vary. We measure length, time and force in the
units of \eqref{units} and use the corresponding unit of probability
flux for the current. Thus $D=\operatorname{diag}(a,1)$,
$|f|\le1$, $J=\rho f-D\nabla\rho$ and $\Pi=\pow/\pow_*$.
We consider $0<\tau\le1$. The difficulty is that the diffusive
current involves a spatial derivative of the density, which can
vary rapidly on the scale of the wave. We shall subtract from the
force a gradient whose work over a cycle vanishes. The resulting
power estimate involves the density change itself but none of its
spatial derivatives.

\subsection{Local density bounds and a zero-work gradient}

Divide the plane into unit squares $Q_j$ and write
$m_j=\int_{Q_j}m\dd x$, where $m=\bar\rho$. On any fixed dilation
$Q_j^*$ of a square about its center we have
\begin{equation}
 c m_j\le \rho(t,x),\,m(x)\le C m_j\quad(x\in Q_j^*),
 \qquad
 \|\nabla\log m\|_{L^q(Q_j^*)}\le Cq,\quad 6\le q<\infty .
 \label{local}
\end{equation}
The constants may vary from line to line and depend on the dilation,
but are independent of the square and the protocol.
Appendix~\ref{app:local} proves \eqref{local}. Measuring the
density relative to $m_j$ allows the same estimates to hold far
out in the tails.

In this section let $h=\rho-m$, $g=f-\bar f$ and write
\[
 X^2=\av{\int m|g|^2\dd x},\qquad Y^2=\av{\int h^2/m\dd x}.
\]
Fix a dilation factor greater than one for $Q_j^*$. Take smooth
cutoffs $\zeta_j$, translates of one another, equal to one on
$Q_j^*$ and supported in larger fixed dilates. For
$v_j=\zeta_j h/m_j$ we obtain
\begin{equation}
 \sum_j m_j\av{\|v_j\|_2^2}\asymp Y^2,\qquad
 \sum_j m_j\av{\|v_j\|_{H^1}^2}\le C(X^2+Y^2).
 \label{h1}
\end{equation}
Unweighted norms are ordinary spatial norms, and the $H^1$ norm
includes the $L^2$ norm. The first comparison follows from
\eqref{local} and finite overlap. For the second, multiply
\[
 \partial_t h=D:\nabla^2h-\dv(mg+hf-\av{hf})
\]
by $\zeta_j^2 h$ and integrate over space and one period. The
time derivative integrates to zero. Absorbing half of the gradient
energy into the diffusion term leaves a bound by
$C\av{\int_{\operatorname{supp}\zeta_j}
(h^2+m^2|g|^2)\dd x}$. Division by $m_j$ and summation give the
second estimate. In particular, \eqref{local} and \eqref{h1} imply
$\av{\int |J|^2/m\dd x}<\infty$ and hence
$\av{\int |J|\dd x}<\infty$. For each fixed $\tau>1$ the same
integrability follows by taking a time window of length $\tau+3$
in the local comparison, with constants now depending on $\tau$.
Since $\dv\bar J=0$, the mean force $\bar f$ does no work: it is
a gradient, so $\Pi=-\av{\int g\cdot J\dd x}$. To justify the
integration by parts at infinity, subtract the value of the mean
potential at the origin and introduce a radial cutoff. The potential
grows at most linearly, and the error is bounded by a constant
times the integrable tail of $\bar J$.

A second part of the force also does no net work, although it
varies in time. To isolate it, let $w=\sqrt m$, $\nu=h/w$ and choose
a smooth real partition $\sum_j\chi_j^2=1$ with bounded derivatives
and supports in $Q_j^*$. For $\xi\ne0$ introduce the spatial Fourier
multipliers
\begin{equation}
 M(\xi)=\frac{\xi^\top D\xi}{|\xi|^2},\qquad
 N(\xi)=\frac{(a-1)\xi_1\xi_2}{|\xi|^2},\qquad
 \nabla M-D\nabla=\nabla^\perp N ,
 \label{mult}
\end{equation}
where $\nabla^\perp=(-\partial_2,\partial_1)$. The last identity,
verified at each frequency, separates a gradient from a rotated
gradient. Localizing the first multiplier, we set
\[
 T\nu=\sum_j\chi_j M(\chi_j\nu),\qquad V=T\nu/w,\qquad R=g-\nabla V .
\]
Each summand of $\nabla V$ does zero work over a period. Indeed,
self-adjointness of $M$ gives
\begin{equation}
 \int\nabla\!\left(\frac{\chi_j M(\chi_j\nu)}w\right)\cdot J\dd x
 =\frac12\frac{d}{dt}\int(\chi_j\nu)M(\chi_j\nu)\dd x .
 \label{null}
\end{equation}
Here integration by parts uses $-\dv J=\partial_t\rho
=w\partial_t\nu$. To sum the identities after averaging over one
period, note first that \eqref{local} and \eqref{h1} give
$\av{\|\nu\|_{H^1}^2}<\infty$ since $|\nu|\le C\sqrt{m_j}$ on
$Q_j^*$. For a finite set of indices we estimate the squared
$L^2(m\dd x)$ norm of the sum of the gradients on the left,
including the derivative of the denominator $w$. It is at most
$C\sum_j(\|\chi_j\nu\|_{H^1}^2+\|\chi_j\nu\|_3^2)$ over those
indices. This follows from finite overlap and the $L^2$ and $L^3$
bounds for $M$ \cite{knapp}, using \eqref{local} with $q=6$ when
the derivative acts on $1/w$. The series of time averages therefore
converges. We obtain
\begin{equation}
 \Pi=-\av{\int R\cdot J\dd x},\quad \bar R=0,\quad
 J=m\bar f-D\nabla m+mR+B,\quad
 B=hf+m\nabla V-D\nabla h .
 \label{flux}
\end{equation}

Fix a finite $q\ge6$, let $1/p=1/2-1/q$ and write
\[
 E_p(t)^2=\sum_j m_j\|h(t)/m_j\|_{L^p(Q_j^*)}^2,\qquad
 E_p^2=\av{E_p(t)^2},\qquad Z^2=\av{\|wR\|_2^2}.
\]
For almost every time and every gradient field $G$ with $wG\in L^2$,
\begin{equation}
 \left|\int G\cdot B\dd x\right|\le Cq E_p(t)\|wG\|_2 .
 \label{pair}
\end{equation}
The absence of derivatives of $h$ on the right is crucial. To see
how they cancel, write
\begin{align*}
 B/w&=\nu f+\nabla T\nu-D\nabla\nu
       -(\nabla\log w)T\nu-\nu D\nabla\log w,\\
 \nabla T\nu-D\nabla\nu
 &=\sum_j\{\chi_j\nabla^\perp N(\chi_j\nu)
                  +(\nabla\chi_j) M(\chi_j\nu)\}.
\end{align*}
The second line follows from \eqref{mult} and
$\sum_j\chi_j\nabla\chi_j=0$. On integrating the rotated gradient
against $\chi_j wG$ by parts, the derivatives of $G$ cancel because
its curl vanishes. Apart from the bounded-force term $\nu f$, we
are left with products of $\nu$, $M(\chi_j\nu)$ or $N(\chi_j\nu)$
with a bounded factor or with $\nabla\log w$. Interpolation gives
uniform multiplier bounds for $2\le p\le3$. By H\"older's inequality
and \eqref{local} the local $L^2$ norm of each product is at most
$Cq\sqrt{m_j}\|h/m_j\|_{L^p(Q_j^*)}$. Summing gives \eqref{pair}.
When $\|\nabla\log m\|_\infty$ is uniformly bounded we may take
$p=2$ and replace $Cq$ by $C$.

The residual force $R$ is itself a gradient and has zero time
average. Applying \eqref{pair} in \eqref{flux} therefore gives
$\Pi\le-Z^2+Cq E_p Z$. For the gain to exceed the quadratic loss
we must have
\begin{equation}
 Z\le Cq E_p,\qquad \Pi\le Cq^2 E_p^2 .
 \label{sign}
\end{equation}

\subsection{Time variation and spatial regularity}

To relate the density variation to the period, we first measure
it in the $H^{-1}$ norm, the supremum of the pairing with spatial
functions of $H^1$ norm at most one. For
$\delta_j(t)=\|v_j(t)\|_{H^{-1}}$ we have
\begin{equation}
 \left(\sum_jm_j\av{\delta_j^2}\right)^{1/2}
 \le Cq\tau E_p \qquad(\Pi>0).
 \label{weak}
\end{equation}
For any finite family $\phi_j$ with
$\sum m_j\|\phi_j\|_{H^1}^2\le1$, put $\Phi=\sum_j\zeta_j\phi_j$.
Finite overlap gives $\|w\nabla\Phi\|_2\le C$, and the continuity
equation gives
\[
 \sum_j m_j\int\phi_j\,\partial_t v_j\dd x
 =\int\nabla\Phi\cdot(J-\bar J)\dd x.
\]
The time-dependent part of the current is $mR+B-\bar B$.
By \eqref{pair} and \eqref{sign}, the root mean square of the dual
norm of $(\partial_t v_j)_j$ is at most $CqE_p$. Each $v_j$ has
zero time average, so the periodic Poincar\'e inequality in
$H^{-1}$ supplies a factor $\tau/(2\pi)$. Letting the finite sets
increase proves \eqref{weak}. As before, the factor $q$ is
unnecessary at $p=2$ if the logarithmic gradient is bounded.

To return to spatial norms of the density we use the regularity
provided by diffusion. For $r=0$ take $q=6$ and $p=3$. The localized
heat equation gives
\begin{equation}
 \|v_j(t)\|_3\le C\delta_j(t)^{1/2}.
 \label{interp0}
\end{equation}
For $r\ge1$ it gives the stronger regularity estimates
\begin{equation}
 \|\nabla\log m\|_\infty\le C(a,A_1),\qquad
 \sum_jm_j\av{\|v_j\|_{H^{r+1}}^2}\le C .
 \label{interpr}
\end{equation}
The proof, including the case $r=0$ in which no uniform estimate
of the density gradient is available, is given in Appendix~\ref{app:local}.
For $r=0$, squaring \eqref{interp0} and using $\sum m_j=1$ and
\eqref{weak} gives $E_3^2\le C\tau E_3$. For $r\ge1$ let $s_0=r+1$.
Interpolation of the Fourier weights gives
\[
 \|v_j\|_2\le\delta_j^{s_0/(s_0+1)}
                      \|v_j\|_{H^{s_0}}^{1/(s_0+1)} .
\]
H\"older's inequality over squares and time, followed by
\eqref{weak} with $p=2$ and \eqref{interpr}, yields
$E_2\le C(\tau E_2)^{s_0/(s_0+1)}$.
Thus $E_3\le C\tau$ in the first case and $E_2\le C\tau^{r+1}$ in
the second. Substitution in \eqref{sign} proves \eqref{upper}.

The restriction to positive output is essential: \eqref{upper}
does not bound $|\Pi|$. To see this, consider a density translated
back and forth. In the same units let
$p_b(z)=(b/2)\operatorname{sech}^2(bz)$,
$y(t)=v\tau\sin(2\pi t/\tau)/(2\pi)$ and
\[
 \rho=p_b(x_1-y(t))p_b(x_2),\qquad
 f=D\nabla\log\rho+y'(t)e_1 .
\]
The force is conservative and gives $J=\rho y'e_1$, whence
$\Pi=-\av{(y')^2}=-v^2/2$. Choosing $b,v$ sufficiently small with
$0<v<2ab$ gives a confining trap satisfying any prescribed finite
list of positive derivative bounds. As the period shortens the
excursion shrinks, but the required input power stays constant.

\subsection{A limit on relative spatial variation}

We next ask how rapidly the force must vary in space relative to
its own amplitude. Suppose $\Pi>0$ and $K<\infty$. Integrating the
diffusive term by parts in the expression for $\Pi$ gives
\[
 0<\Pi=-X^2-\av{\int h\{g\cdot f+\dv(Dg)\}\dd x}
 \le -X^2+C(1+K)XY .
\]
The cutoff errors vanish since $h$ is integrable, $g$ is bounded
and both weighted integrals in \eqref{resolution} are finite.
Consequently $X,Y>0$ and $X+Y\le C L Y$ with $L=1+K$. By duality
between $H^1$ and $H^{-1}$ and estimates \eqref{h1} and \eqref{weak},
\[
 Y^2\le C\sum_jm_j\av{\|v_j\|_{H^{-1}}\|v_j\|_{H^1}}
 \le C q\tau E_p L Y .
\]
For $r\ge1$ we can take $p=2$, omit $q$ and use $E_2\le CY$.
Otherwise we use the planar inequality
$\|v\|_4^2\le C\|v\|_2\|\nabla v\|_2$, obtained by integrating
the two coordinate derivatives of $v^2$ separately, and interpolate
between $L^2$ and $L^4$. Summing and using \eqref{h1} gives
$E_p\le C Y^{1-2/q}(X+Y)^{2/q}\le C L^{2/q}Y$. The choice
$q=\max(6,2\log L)$ gives \eqref{floor}. For $\tau>1$ the same
necessary conditions hold upon reducing the constants.

\paragraph{Spatial variation required at positive power.}
The wave construction gives the converse estimate. Return to
physical units and let $r\ge1$. For the wave of Sec.~S2 we have
$m/\rho_*=1+O(\epsilon)$ uniformly, and the oscillating part of the
force is
\[
 g=-\theta_1\epsilon k\chi\sin(kx_1-s)e_1 + R_g,\qquad
 \left(\av{\int m|R_g|^2\dd x}\right)^{1/2}=O(\epsilon).
\]
Subtracting the time average removes the stationary part of the
wave. The derivative of the envelope and the derivatives of the
lower-order terms in $z$ contribute $O(\epsilon)$. Replacing
$\nabla\log(1+h)$ by $\nabla h$ introduces an error
$O(\epsilon^2 k)=O(\epsilon)$, and \eqref{energy} bounds
$\nabla\psi$ in the required norm. With $I=\inner{\chi^2}$ the
square root of the denominator in \eqref{resolution} is therefore
$\theta_1\epsilon k\sqrt{I/2}+O(\epsilon)$. The estimate for $j=1$
in \eqref{amplitude} bounds the root mean square of $\nabla g$ by
$C\epsilon k^2$. It follows that $K\le C\ell k=C'/\tau$. Together
with \eqref{floor} this gives, for sufficiently small $\tau$ and
the same reference state and margins as in \eqref{main},
\[
  c'/\tau\le \inf_{\pow>0} K\le C'/\tau .
\]
The lower bound holds for every cycle with positive output. The
wave gives the upper bound even when we fix the initial density
and require constant entropy. For $r=0$ the necessary condition
\eqref{floor} contains a logarithm, which Section~\ref{anchored}
removes when the initial density is fixed.

\paragraph{Actuators with fixed spatial profiles.}
Consider a trap in which only the strengths of a finite number
of fixed force profiles can vary. Suppose all protocols start from
the same smooth, strictly positive density $\rho_*$ and write
the varying force as $g(t,x)=\sum_{i=1}^N a_i(t)G_i(x)$ with fixed
smooth bounded vector fields having bounded first derivatives.
Choose a linearly independent basis for their span. As $P$ tends
to zero, $m$ converges weakly to $\rho_*$ uniformly in the controls.
Indeed, for a smooth test function of compact support, the time
derivative of its expectation is bounded by the supremum norm of
the diffusion generator applied to the function, uniformly by
\eqref{bounds}. Since the limit has unit mass, convergence extends
to bounded continuous test functions. Hence the matrix
$A_{ij}(m)=\int m G_i\cdot G_j\dd x$ converges to the positive
definite matrix $A(\rho_*)$, while
$B_{ij}(m)=\int m\nabla G_i:\nabla G_j
\dd x$ remains bounded. The ratio in \eqref{resolution} satisfies
\[
 K^2\le\ell^2\lambda_{\max}(B(m))/\lambda_{\min}(A(m)).
\]
By \eqref{floor} the period of any positive-work cycle with these
profiles is bounded away from zero, even under a force limit
alone. A family of waves with wavelengths tending to zero with
$P$ lies outside any such fixed finite span.

\section{Finite wavelengths and particle trajectories}
\subsection{Background and wave geometry}
To examine how the short-wave result is approached at finite
wavelength, we use the same units throughout the simulations:
$\gamma=1$, $\Theta=\operatorname{diag}(2,1)$. In
\eqref{background} we take $n=(2,1)/\sqrt5$, $m_0=(1,2)/\sqrt5$ and
\[
 \rho_*=0.15\,\operatorname{sech}^2(n\cdot x)
                \operatorname{sech}^2(m_0\cdot x).
\]
The absolute value of the Jacobian is $3/5$ and the entropy of
each normalized one-dimensional factor is $2-\log 2$. Hence
$d=e^3/(4.8\pi)$. At this entropy the critical period for a
harmonic trap, $8\pi\gamma d/(\theta_1-\theta_2)$ \cite{critical},
is $33.4759$ in the simulation units.
We take $\chi=B(2x_1)B(x_2-2)$, where
$B(y)=\exp[1-1/(1-y^2)]$ for $|y|<1$ and zero otherwise.
The symmetry of the steady state simplifies the entropy correction
if we use two patches related by inversion. We replace $\xi_0$
in \eqref{density} by $\xi_0(x,s)-\xi_0(-x,s)$. The waves then
travel in opposite directions, following the local current on
each patch. Oddness removes the linear correction in $\xi$.
For $\zeta$ we normalize $B(x_1/0.7)B(x_2/0.7)$ as above.
On the closed rectangle of the upper patch, $u_1$ attains its
minimum at $(-1/2,1)$, where its value is
$1.6\tanh(1.5/\sqrt{5})/\sqrt{5}>0.41$. Inversion reverses both
the current and the propagation direction on the lower patch.

\begin{figure}[t]
\centering
\includegraphics[width=0.99\textwidth]{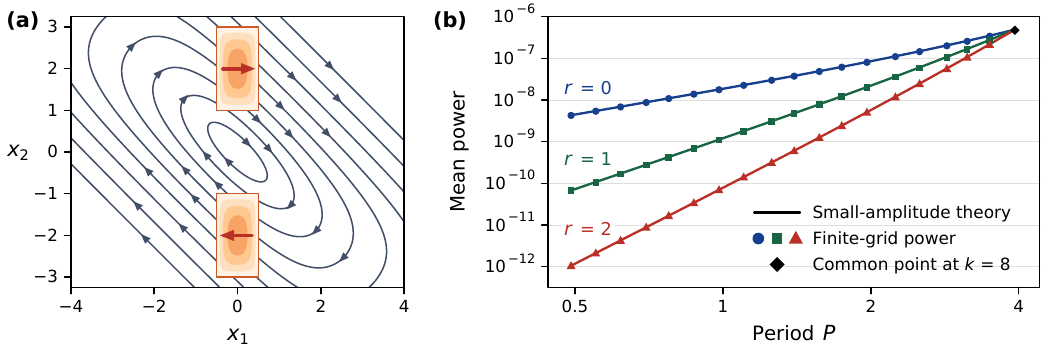}
\caption{(a) Steady current, wave envelopes and directions of
propagation. (b) Output power in simulation units. Symbols show
the nonlinear grid solutions and curves give the continuum power
to second order in the wave amplitude at each wave number. The
diamond marks the common point at $k=8$.}
\label{gridfig}
\end{figure}
\subsection{A continuum check at fixed wave number}
At fixed $k$ the coercivity estimate for the normalized solution
$\psi$ of \eqref{inverse} ensures smooth dependence on amplitude
near zero (Sec.~S2). Substituting the first variation into
\eqref{split} suffices to compute the quadratic response. The term
containing $\eta_s$ makes no contribution at second order in
$\epsilon$, and the part of $w$ fixed at the initial phase vanishes
on phase averaging. The coefficient of $\epsilon^2$ in the output
power is therefore
\begin{equation}
 Q_k(\beta)=\omega\av{\inner{\xi_s
              (-\gamma\omega z_s-\dif z-\calC z)}} .
 \label{response}
\end{equation}
For either sign of the speed we average over the phase $s=\beta kt$,
where $\omega=\beta k$. Write $\patchavg{v}=\int_{\text{upper patch}}
\rho_*v\dd x$ and $B_\chi=2\partial_1\chi+\chi\partial_1\log\rho_*$.
On the upper patch, with $\varphi=kx_1-s$, we have
\[
 z=k^{-2}\big[(k^2\chi+\A\chi)\cos\varphi+k B_\chi\sin\varphi\big].
\]
Substitute this expression in \eqref{response} and use the skew
symmetry of $\dif$ and the symmetry of $\calC$. Adding the equal
contribution from the inverted patch gives
\begin{align}
 Q_k(\beta)&=\frac{\beta}{2}\left[J_0+\frac{J_2}{k^2}
                 -\gamma\beta\left(I+\frac{G}{k^2}\right)\right],
 \label{finite}\\
 I&=2\patchavg{\chi^2},\quad G=2\patchavg{|\nabla\chi|^2},
 \quad J_0=2\patchavg{u_1\chi^2},\nonumber\\
 J_2&=2\patchavg{u_1\chi\A\chi+B_\chi(\dif\chi-\calC\chi)}.\nonumber
\end{align}
The drag term follows from
$\inner{z_s\xi_s}=\inner{|\nabla\xi_s|^2}$ before phase averaging.
The order of limits matters here. Equation~\eqref{finite} retains
the full dependence on wave number as $\epsilon\to0$ at fixed $k$.
In \eqref{wavepower}, by contrast, $k$ increases with $\epsilon k$
bounded. The entropy correction in this limit depends on the square
of the \emph{sum} $I$ of the contributions from the two patches.
For $\epsilon k=0.16$, $\gamma=1$ and $\beta=0.2$, this correction
subtracts $1.189\times10^{-7}$ from the limiting value of
$\pow/\epsilon^2$.

Product Gauss--Legendre quadrature over the support rectangles gives
$(J_0,J_2,I,G)=(0.00886725,0.382460,0.01024236,0.194594)$ and
$E_b=8.85189$. Increasing the order from 160 to 240 in each
coordinate leaves all the quoted digits unchanged. The curves in
Fig.~\ref{gridfig} show $\epsilon^2 Q_k$ without fitted parameters.

\paragraph{A cycle shorter than the force time scale.}
A cycle shorter than the harmonic threshold need not be short on
the time scale set by the force limit. The reference force has
supremum magnitude $\sqrt{32.544}$, approached in the tails where
both hyperbolic tangents tend to one. The density perturbation has
compact support and $\psi$ is bounded, so the asymptotic slope of
the potential along the limiting force direction is unchanged.
Any realization of this family on the whole plane must therefore
satisfy $F\ge\sqrt{32.544}$. Even for the shortest period in
Fig.~\ref{gridfig} this implies
$\tau\ge32.544(2\pi)/(64\times0.2)>15$.

To exhibit a continuum cycle with $\tau<1$, impose only the force
bound and take $F=6$, $k=4096$ and $\beta=0.2$. Then
$\tau=36(2\pi)/(4096\times0.2)\simeq0.276$. The two subrectangles
$|x_1|\le1/4$, $||x_2|-2|\le1/2$ have total area one and give
the lower bound
\[
 I\ge 0.15 e^{-4/3}\operatorname{sech}^2(3/\sqrt5)
                \operatorname{sech}^2(5.25/\sqrt5)>0.00025 .
\]
We also have $I\le1$ and $G\le45$, since the derivative of the
bump has magnitude at most $8/e<3$. For the transverse term,
integration by parts gives $\patchavg{B_\chi L_2\chi}=\patchavg{\partial_{12}\log\rho_*
\,\chi\,\partial_2\chi}$. The terms containing
$\partial_1[(\partial_2\chi)^2]$ and
$(\partial_1\log\rho_*)(\partial_2\chi)^2$ cancel under the weighted
integral. Using $|u|,|\nabla u_1|,|\partial_{12}\log\rho_*|\le1.6$,
$|\nabla\log\rho_*|\le4$ and integrating the term in $\A\chi$ by
parts, we obtain
\[
 |J_2|\le 4.8G+9.6\sqrt{IG}<297,\qquad J_0>0.41 I.
\]
It follows that $Q_{4096}(0.2)>0.1[0.21(0.00025)-306/4096^2]
>3.42\times10^{-6}$. At this fixed wave number,
$\pow/\epsilon^2\to Q_{4096}$ as the amplitude tends to zero,
while the force perturbation tends uniformly to zero by
\eqref{amplitude}. Thus every sufficiently small positive amplitude
gives positive power without exceeding the force limit.

\subsection{Solving for the control on a grid}
For comparison with the continuum calculation we discretize
\eqref{entropy} and \eqref{model} on $[-12,12]^2$ with reflecting
boundaries. The mesh spacings are $h_x,h_y$ in the wave patches
and larger near the boundaries. For neighboring sites $i,j$, let
$p_i$ denote the prescribed cell mass, $v_i$ the cell volume and
$\rho_i=p_i/v_i$. The edge weight $w_{ij}$ is the logarithmic
mean of the two densities multiplied by the length of their common
face and divided by the distance between sites. Define
$X_{ij}=U_j-U_i+\theta_{ij}\log(\rho_j/\rho_i)$, where
$\theta_{ij}$ is the bath energy along the edge. We solve for $U$
using the flux $-w_{ij}X_{ij}$ from $i$ to $j$ and requiring the
net influx into each cell to equal its prescribed rate of change
of mass. For the stationary density, dividing the weighted discrete
Laplacian by the cell mass gives the discrete operator $\A$ in
\eqref{density}.
We obtain the steady potential from the same flux equation with
zero mass derivative. At each phase we solve for the change from
this potential, fixing its value at the central node. For the power
quadrature we use $\sum_i\dot p_i[U_i-U_{*,i}+\theta_1\log(p_i/p_{*,i})]$.
After summation, the terms involving $U_*$ and $\log(p_i/p_{*,i})$
are total time derivatives. Removing these contributions before
averaging reduces cancellation error, as in \eqref{split}.

For Fig.~\ref{gridfig} we take $16$ equally spaced phases, $h_x=0.2/k$,
$h_y=0.0125$, $\beta=0.2$ and $\epsilon=0.02(8/k)^{r+1}$. The
maximum deviation of the entropy at the sampled phases is below
$5\times10^{-15}$. For $r=0$, Table~\ref{tab:grid} compares the
power per squared amplitude with \eqref{finite}. We use the same
spatial grid for the smaller amplitudes at $r=1,2$. Each exponent
is sampled at 19 wave numbers, with a common starting point at
$k=8$. Over the 55 distinct protocols the deviations from $Q_k$
on the first grid range from $1.30\%$ to $3.32\%$. At $k=32$,
doubling the number of phases or halving $h_y$ changes the result
on this grid by less than $0.003\%$. The grid calculations measure
the power of the prescribed waves; the bounds on force derivatives
throughout the plane follow from \eqref{amplitude}.
\begin{table}[ht]
\centering
\caption{Mean power divided by $\epsilon^2$ and multiplied by $10^4$.
The two grid columns give the finite-amplitude results for $r=0$.
The last column gives the independent continuum prediction in the
small-amplitude limit.}
\label{tab:grid}
\begin{tabular}{rrrr}
\hline
$k$ & $h_x=0.2/k$ & $h_x=0.1/k$ & $10^4 Q_k$\\
\hline
8 &11.7824&12.0715&12.1866\\
16&8.0190&8.1189&8.1607\\
32&7.0544&7.1239&7.1543\\
64&6.8117&6.8747&6.9027\\
\hline
\end{tabular}
\end{table}

\paragraph{Speed variation.}
At fixed wave number the power in \eqref{finite} changes sign at
the positive speed $\beta_{\rm s}=(J_0+J_2/k^2)/[\gamma(I+G/k^2)]$.
For Fig.~5 of the main text we fix $\epsilon=0.16/k$, $h_x=0.1/k$,
$h_y=0.0125$ and $16$ phases. We solve the grid equations at 27
speeds for each $k$, from $0.84$ to $0.97$ in steps of $0.005$.
The grid power changes sign between $0.935$ and $0.940$ at $k=16$
and between $0.880$ and $0.885$ at $k=32$. The corresponding
zero crossings in the small-amplitude continuum calculation are
$0.94172$ and $0.88577$. At speeds $0.84$, $0.91$ and $0.97$,
respectively, the grid values of $10^4\pow/\epsilon^2$ are
$(4.559,1.439,-1.664)$ for $k=16$ and $(1.918,-1.240,-4.353)$
for $k=32$. Thus at each $k$ the sign can change when we vary
only the speed of traversal of a fixed loop of densities.

\subsection{Independent propagation at larger amplitude}
We next prescribe the potential and follow the evolution of the
distribution from its initial state.
We take $k=8,16$, $\epsilon=0.48/k$ and $\beta=\pm0.2$, keeping
$k>0$ for both directions. The phase is $s=\beta kt$ and the
period is $2\pi/(|\beta|k)$. Both directions start from $\rho_*$.
The periods are about $11.73\%$ and $5.87\%$ of the harmonic
reference period, respectively. Unless stated otherwise we use
$h_x=h_y=0.025$ and 32 phases. At the phase nodes we define the
transition rates by
\[
 r_{ij}=\frac{\theta_{ij}w_{ij}}{p_i}
       \frac{X_{ij}/\theta_{ij}}{\exp(X_{ij}/\theta_{ij})-1}
\]
with the continuous extension at zero. At the prescribed masses
these rates reproduce the target fluxes. Linear interpolation of
the logarithms of the rates and of the potential preserves
$\log(r_{ij}/r_{ji})=\log(v_j/v_i)-(U_j-U_i)/\theta_{ij}$
between phase nodes. Starting from the steady masses, we integrated
the master equation for two consecutive cycles by a two-stage
Radau IIA method, without resetting the distribution. We computed
the heat absorbed along each edge by integrating the actual net
flux times the potential difference. We then compared the work
due to the imposed changes in potential with $Q_1+Q_2-\Delta E$,
retaining the internal energy change $\Delta E$ in each cycle.

\begin{table}[tb]
\centering
\caption{Output power in simulation units multiplied by $10^6$.
The grid results are for the second cycle. Each continuous-space
Langevin trajectory covers one cycle in 8192 steps. Values after
$\pm$ give one standard error estimated from independent pairs.
The last two columns use the same paths.}
\label{tab:test}
\smallskip
\begin{tabular}{rrrrrr}
\hline
$k$ & $\beta$ & Grid & Pairs & Paired paths & Noise correction applied\\
\hline
8  & $0.2$  & $4.203$  & 65536  & $3.577\pm1.333$  & --\\
8  & $-0.2$ & $-6.175$ & 65536  & $-5.334\pm1.322$ & --\\
16 & $0.2$  & $0.681$  & 131072 & $0.535\pm0.366$  & $0.687\pm0.154$\\
16 & $-0.2$ & $-1.072$ & 131072 & $-1.590\pm0.356$ & $-1.075\pm0.158$\\
\hline
\end{tabular}
\end{table}

In all four grid runs of Table~\ref{tab:test}, the total variation
distance between the initial and final mass vectors of the second
cycle was below $1.8\times10^{-9}$. At the integration stages the
largest deviation of the position entropy was below $4\times10^{-7}$,
and the absolute residual in the energy balance was below
$1.4\times10^{-13}$. The sensitivity of the power to the mesh was
much greater. For the forward wave at $k=16$ the first-cycle power
was $0.6811\times10^{-6}$. Doubling the number of phases raised
it to $0.6848\times10^{-6}$, whereas halving the fine mesh spacing
at 32 phases gave $0.7156\times10^{-6}$, an increase of $5.07\%$
over the original mesh. The small energy residual thus gives little
indication of the discretization error in the power. At both wave
numbers the hot bath supplied about $0.64$ energy units per unit
time. In the two forward runs the ratios of work output to heat
input were only $6.57\times10^{-6}$ and $1.07\times10^{-6}$.

As a separate check, we propagated particles in continuous space
using only the tabulated potential and the initial distribution.
We resampled the potential on a uniform grid by cubic splines and
obtained the force by differentiating a local cubic interpolant.
For the additive noise we used a stochastic Heun step, with the
same Gaussian increment in the predictor and corrector and the
potential evaluated at the time midpoint. We integrated
$-\partial_t U$ along each path by the trapezoidal rule.
To reduce sampling fluctuations we paired paths starting at
opposite positions and driven by opposite noise increments. The
two paths have the same marginal law. Within each run we used a
different random seed for each pair and estimated the standard
error from the pair averages. Since seeds can recur across runs,
we report the runs separately.

With 8192 steps the uncorrected paired estimate for $k=16$ and
$\beta>0$ had a $95\%$ confidence interval that included zero.
To reduce the sampling error at $k=16$ we subtracted a term of
zero expectation from the work at each step. Let $X$ be the
position at the start of the step, $\xi$ the Gaussian increment of
covariance $2\Theta\Delta t$ and $Y=X+\xi/2$. Take $\sigma=1$
if $X_2\ge0$ and $-1$ otherwise. With $s_{\rm mid}$ the signed
phase halfway between successive tabulated potentials, set
\[
 V_X(y)=\sigma\epsilon\,\frac{\beta}{k}
            \chi(\sigma y)\sin(k\sigma y_1-s_{\rm mid}).
\]
Conditional on $X$ the patch is fixed, so Gaussian integration by
parts gives
\[
 E[\xi\cdot\nabla V_X(Y)-\Delta t\,\Theta:\nabla^2V_X(Y)\mid X]=0 .
\]
The correction thus requires no estimate of the mean power.
With 8192 steps, two forward pairs and one reverse pair reached
the interpolation boundary at $k=16$. We retained these paths,
using the edge value for lookups beyond the table. To test the
dependence on the time step we repeated the forward calculation.
In units of $10^{-6}$ the corrected power was $1.743\pm0.323$ with
4096 steps and $0.868\pm0.217$ with 16384 steps. The latter run
used 65536 pairs, none of which reached the boundary. Its
uncorrected paired estimate was $0.505\pm0.502$. The runs use
different samples, so differences between them reflect both
sampling fluctuations and possible time discretization errors.
The standard errors measure sampling fluctuations alone.

\section{Formal verification of the power bounds}

The archive \texttt{BrownianGyrator\_Lean.zip} contains the Lean
4.24.0 sources, the revision identifier for Mathlib, the theorem statements
and the record of kernel checks. We distinguish results for the
evolution of the density from those that also establish a particle
realization and identify the work along trajectories.

\paragraph{Planar bounds.}
For \eqref{upper}, the theorem \texttt{physical\_power} in
\texttt{UnitScaleFinal.lean} starts from the controlled diffusion
equation for a positive, normalized periodic density. Its bound on
power, expressed through the current, is independent of the initial
density and the entropy. For $r=0$ the formal proof uses a localized
kernel correction and a fourth-moment estimate in place of the
Fourier multiplier and third-moment estimate of Sec.~S3.
For \eqref{main}, the theorems \texttt{matching\_power} and
\texttt{sharp\_supremum} in \texttt{SharpMatch.lean} and
\texttt{SharpEnvelope.lean} use the steady state and strict margins
of Sec.~S1. The cycles constructed in these proofs have a particle
realization with integrable work.

\paragraph{Dependence on the reference current.}
The file \texttt{S6\_theorems.txt} gives the hypotheses and
quantifiers for each result. In the plane the proofs cover both
branches of \eqref{classify}, the exclusion of short positive-work
cycles and the existence of long ones at zero current and
$\alpha=1$, the finite-period sign tests of Sec.~S6.4 and the
spatial estimates of Sec.~S6.5. For the planar three-mode cycle,
\texttt{S6Coefficient.lean} gives the leading gain and losses with
bounds on the remainders. Starting from a standard Brownian noise
law, the particle proof in \texttt{S6Particle.lean} establishes the
prescribed density at every time and equates the expected work per
unit time to the current integral.

\paragraph{Higher dimensions.}
The theorem \texttt{classification} in \texttt{S6NClassification.lean}
establishes \eqref{classify} for the density equation at each
admissible reference state of Sec.~S6.7 when the diffusivities
are unequal in coordinates of unit mobility. The upper bounds
allow the entropy to vary. The constructed cycles keep the entropy
constant and attain the same orders for every sufficiently short
period. The proof establishes absolute integrability of $f\cdot J$
over space and one period, constructs a scalar potential and returns
to the original coordinates to verify the Euclidean force bounds.
The case of proportional diffusion and mobility matrices is treated
separately in \texttt{S6MultiSpectral.lean}.

The archive guide gives instructions for checking file integrity
and rebuilding the proofs. A separate script reproduces the
numerical experiments of Sec.~S4.
\section{How the reference current changes the optimum}\label{newsec}

The short-period power law depends on whether the initial density
carries a current when held stationary. In the units of Sec.~S3
we have $D=\operatorname{diag}(a,1)$ with $a>1$. Write
$p=\rho_*$, $f_*=-\nabla U_*$, $u=f_*-D\nabla\log p$,
so that $\dv(pu)=0$. We consider the smooth reference states of
Sec.~S1, including those with $u=0$. The reference current is
that in the static potential; the initial force in the driven
cycle is free. The bounded conservative force sustaining $p$ is
unique. Indeed, subtract the stationary equations for two such
forces and test with the potential difference times a radial
cutoff. Since both potentials grow at most linearly, the boundary
term is bounded by a constant times the probability in the cutoff
annulus. In the limit the mean square force difference is zero.

Besides the amplitude bound $|f|\le1$, for $0<\alpha\le1$ we impose
\begin{equation}
 |f(t,x+y)-f(t,x)|\le A|y|^\alpha,\qquad 0<|y|\le1 .
 \label{contrast}
\end{equation}
At $\alpha=0$ we require only $|f|\le1$. At $\alpha=1$ the
increment bound controls the operator norm of the force gradient.
The tensor norm gives the same exponents. The controls are smooth,
but only the stated bounds are uniform in the period. We require
the same bounds on $f_*$, with a uniform strict margin for the
positive lower bounds and the long-period construction. Constants
may depend on $p$, $f_*$, $a$, $A$ and $\alpha$. At fixed $\alpha$,
denote the supremum of the power for cycles with $\rho(0)=p$ by
$\Pi_p$. Both for unrestricted entropy and for $H(t)=H(p)$ we find
\begin{equation}
 \begin{array}{c|c|c}
 &0\le\alpha<1 &\alpha=1\\ \hline
 u\not\equiv0 &\Pi_p\asymp\tau^{2+2\alpha}&\Pi_p\asymp\tau^4\\
 u=0 &\Pi_p\asymp\tau^{(2+4\alpha)/(1-\alpha)}&
 \Pi_p=0\ \text{for small }\tau .
 \end{array}
 \label{classify}
\end{equation}
Here $\asymp$ means that the ratio lies between two positive
constants independent of $\tau$. In the last entry the stationary
control is optimal and delivers zero power. The exclusion of
positive power requires no strict margin and persists under
additional derivative bounds. With a current, bounds on all
spatial derivatives through order $r$ give \eqref{main}.

\subsection{Force increments in the presence of a current}

Sections S2 and S3 give the two endpoints of the first row.
For $0<\alpha<1$ the heat kernel argument in
Appendix~\ref{app:local} first gives the spatial modulus of
continuity $Cz\log(e/z)$ for the localized density. To bound its
gradient, we use the exponent $\min(\alpha,1/2)$ in place of $1/2$
in the convolution with the second derivative of the kernel.
The singularity in time remains integrable. Thus \eqref{weak}
holds with the spatial exponent $p=2$ of Sec.~S3 and without
the factor $q$.

Write $\Delta_y$ for translation by $y$ minus the identity.
The spatial increments of $A,B_0$ in \eqref{localized} have
$L^2$ norm at most $C|y|^\alpha$ for $|y|\le1$. We take spatial
increments of the equation, test with $\Delta_y u$ and integrate over
a period. The time derivative contributes zero, and integration by
parts allows us to absorb half the gradient energy. Since
$\|\Delta_y u\|_2\le C|y|$, subtracting the time mean gives
\[
 \sum_j m_j\av{\|\Delta_y\nabla v_j\|_2^2}\le C|y|^{2\alpha}.
\]
Averaging over the disk $|y|\le d$ bounds the contribution of
$\nabla v_j$ from frequencies above $1/d$. Indeed, the disk
average of $|\exp(i\xi\cdot y)-1|^2$ is uniformly positive there
by continuity and decay of the Fourier transform of the disk.
Passing from the gradient to the density fluctuation in this
frequency range gains a factor of the squared radius. Below
frequency $1/d$, the squared $L^2$ norm of the fluctuation is at
most $C d^{-2}$ times its squared $H^{-1}$ norm. Combining the two
estimates with \eqref{weak} and summing with weights $m_j$ gives
\[
 Y^2\le C d^{2+2\alpha}+C d^{-2}\tau^2Y^2 .
\]
Taking $d$ a sufficiently large multiple of $\tau$ absorbs the
second term. Equation~\eqref{sign} gives the upper bound even
when the initial density is free.
For the lower bound we use the wave of Sec.~S2 with
$\epsilon=\delta k^{-1-\alpha}$. The bounds on the force
perturbation and its first derivative give an increment of at most
$C\epsilon k\min(1,k|y|)\le C\delta |y|^\alpha$, and the
calculation of \eqref{wavepower} is unchanged.

\subsection{The cancellation at a reference state with zero current}

When $u=0$, the identity $f_*=D\nabla\log p$ and the symmetry
of the force gradient imply $(a-1)\partial_{12}\log p=0$.
Thus $p$ is a product density, as in the separation criterion of
Ref.~\cite{minimal}. This factorization singles out a gradient
that does no net work. For the probability measure $\mu=p\dd x$,
define
$\nabla^* b=-p^{-1}\dv(pb)$ and
\[
 A_0=\nabla^*\nabla,\qquad B_0=\nabla^*D\nabla,\qquad
 T=A_0^{-1}B_0 .
\]
We define $T$ through the joint spectrum of
the two nonnegative weighted Laplacians, one for each coordinate.
These self-adjoint operators act on separate tensor factors of
$L^2(\mu)$ and hence commute strongly. At spectral values
$\lambda_1,\lambda_2\ge0$ the multiplier is
$(a\lambda_1+\lambda_2)/(\lambda_1+\lambda_2)$, with value zero
at the origin. By cutoff and approximation on compact rectangles,
finite sums of products of smooth functions of compact support
form a core for the quadratic form. Thus $T$ is bounded and
self-adjoint on $L^2(\mu)$ and bounded on the form domain
$V=H^1(\mu)$ and its dual $V'$. No spectral gap is needed.

Unless otherwise stated, we take norms and pairings with respect
to $\mu\dd t/\tau$ and use the root mean square in time for the
norms in $V,V'$. Write
\[
 h=\rho/p-1,\quad z=f-f_*,\quad v=Th,\quad R=z-\nabla v .
\]
Then $A_0v=B_0h$ in the weak sense. For $\tau\le1$, \eqref{local}
shows that both $\rho$ and $m$ are comparable to $p$ since
$\rho(0)=p$. The local bounds in \eqref{h1} and \eqref{local},
together with boundedness of $\nabla\log p$, give $h$ in
$L^2_t V$ with $h_t\in L^2_t V'$. The evolution equation and the
power now take the form
\begin{equation}
 h_t=\nabla^*(R+hz),\qquad
 \Pi=-\|R\|^2-\langle R,hz\rangle .
 \label{zeroid}
\end{equation}
Indeed, $J/p=(1+h)z-D\nabla h$, and $\nabla v-D\nabla h$ is
orthogonal to gradients. Neither the static force nor $\nabla v$
does net work: for the latter,
$\langle h_t,Th\rangle=0$ by periodicity and self-adjointness.
Periodic mollification in time justifies this identity at the
stated regularity. The potential difference that generates $z$
belongs to $V$ by the finite second moment and the force bounds.
We may therefore replace $z$ by $R$ in the work integral.
In \eqref{zeroid} only the mixed term can offset the loss, and
it contains the product of the density and force perturbations.

\subsection{A uniform bound for all protocols from the product density}

If $\Pi>0$, the mixed term must exceed the loss. Writing
$H_0=\|h\|$, $L=\|h\|_{V'}$, $Z=\|R\|$, we obtain
\begin{equation}
 Z\le\|hz\|,\qquad
 \|h_t\|_{V'}\le2\|hz\|,\qquad L\le\tau\|h_t\|_{V'} .
 \label{timerest}
\end{equation}
The last inequality follows by integration from $h(0)=0$ in
$V'$. Fixing the initial density thus controls the whole of $h$,
including its time average.

We estimate the product by smoothing the force perturbation.
For $0<\alpha<1$, let $z_d$ be the spatial convolution of $z$
with a fixed smooth nonnegative kernel of unit mass rescaled to
a ball of radius $d\le1$. We choose $C_0$ large enough that
\[
 |z-z_d|\le e=C_0 d^\alpha,\qquad
 |\nabla z_d|\le M=C_0 d^{\alpha-1},\qquad M\ge1 .
\]
Both estimates follow from the increment bounds on $f$ and $f_*$.
For the gradient, the kernel derivative has zero integral and
$L^1$ norm of order $d^{-1}$.
At $\alpha=1$ take $z_d=z$, $e=0$, $M=C_0$.
At $\alpha=0$ take $z_d=0$, $e=C_0$, $M=1$.
The weight $w=(|z_d|-2e)_+$ singles out regions where the
smoothed perturbation exceeds twice the error bound. Thus
$|z|\le w+3e$ and $|\nabla w|\le M$ almost everywhere. Define
\[
 X_1=\|wv\|,\quad Y_1=\|wh\|,\quad S=X_1+Y_1,\quad
 W_1=\|w^2|z_d|\|,\quad N_1=\|w^2\nabla h\| .
\]
Weighting by $w$ allows for large values of $|z|$ concentrated
on sets of small measure. Since the weight is bounded and Lipschitz
in space, the test functions below belong to $V$ at almost every
time.

Where $w>0$ we have $z_d\cdot z\ge |z_d|^2/2$. Substituting
$z=R+\nabla v$ and integrating by parts transfers the derivative to
$w^4 z_d$. Since $|\nabla^*(w^4 z_d)|\le C M w^3|z_d|$, we find
\[
 W_1^2\le2\langle w^4 z_d,z\rangle
             \le C W_1(Z+M X_1).
\]
We also have $\|w^2\nabla v\|\le C(W_1+Z)$ since
$|z|\le(3/2)|z_d|$ on the same set. Testing $B_0h=A_0v$ with
$w^4 h$ and expanding the gradient gives
\[
 N_1^2\le C N_1(W_1+Z)+C M Y_1(N_1+W_1+Z),
 \qquad N_1\le C(W_1+Z+M Y_1).
\]
Finally, pair $v$ and $h$ in $V'$ with $w^2 v$ and $w^2 h$,
respectively. The gradient of the squared weight is bounded by
$2Mw$ and $\|v\|_{V'}\le C L$. Hence
\[
 S^2\le C L(M S+W_1+Z+N_1)\le C L(M S+Z).
\]
By \eqref{timerest}, $Z\le S+3eH_0$ and
$L\le C\tau(S+eH_0)$. Thus
$S^2\le C\tau M(S+eH_0)^2$.
Whenever $\tau M$ is sufficiently small,
\begin{equation}
 S+Z+\|hz\|+\|h_t\|_{V'}\le C eH_0,\quad
 W_1\le C M eH_0,\quad L\le C\tau eH_0 .
 \label{absorb}
\end{equation}
At $\alpha=1$ we have $e=0$. Under the assumption of positive
power the estimate would then force both terms in the power to
vanish, a contradiction. Hence sufficiently short cycles cannot
deliver positive work.

In the plane we can make this bound explicit. For $\alpha=1$
we have $w=|z|\le2$, the operator norm of $\nabla z$ is at most
$M=\max(1,2A)$, and $|\nabla\log p|\le1$ since $D\nabla\log p=f_*$.
Positive power requires
\begin{equation}
 \tau>\frac{\pi}{(24a+32)\max(1,2A)} .
 \label{cutoff}
\end{equation}
It suffices to consider $\tau\le1$. We have $Z\le Y_1$ and
$\|R+hz\|^2=Y_1^2-Z^2-2\Pi<Y_1^2$. Since $h$ vanishes at both
endpoints, the Poincar\'e inequality in time gives $L<\tau Y_1/\pi$.
In the preceding tests we use $|\nabla^*(w^4z)|\le8Mw^4$:
the derivative of $w^4$, the divergence of $z$ and the derivative
of the density weight contribute at most $4M$, $2M$ and $2$
times $w^4$, respectively. Set $E=\|w^2\nabla v\|$.
Then $W_1\le4Z+8MX_1$, $E\le W_1+4Z$ and
$N_1^2\le N_1 E+4MY_1(E+aN_1)$, hence
$N_1\le E+4(a+1)MY_1$. With $\|T\|_{V'\to V'}\le a$,
\[
 X_1^2+Y_1^2
 \le L[a(4MX_1+E)+4MY_1+N_1]\le(12a+16)MLS .
\]
Combining this with $S^2\le2(X_1^2+Y_1^2)$ proves \eqref{cutoff}.
This lower bound need not be sharp.

For $0<\alpha<1$ we choose the smoothing radius
$d=(C_1\tau)^{1/(1-\alpha)}$ with $C_1$ large enough for
\eqref{absorb}. This gives
$e\asymp\tau^{\alpha/(1-\alpha)}$ and $\tau M=C_0/C_1$.
The preceding absorption argument applies directly with constant
$e$ at $\alpha=0$.
Testing $B_0h=A_0v$ against $h$ gives
$\|\nabla h\|\le C(\|z\|+Z)$. By duality,
\[
 H_0^2\le L\|h\|_V
     \le C\tau e H_0(H_0+\|z\|+Z),\qquad
 H_0\le C\tau e\|z\|.
\]
Since $\mu\dd t/\tau$ has unit mass, $\|w\|^3\le W_1$. Hence
$\|z\|^3\le C(W_1+e^3)\le C(e^2\|z\|+e^3)$, whence
\begin{equation}
 \|z\|\le C e,\qquad H_0\le C\tau e^2,\qquad
 \Pi\le\|hz\|^2/4\le C\tau^2e^6 .
 \label{restbound}
\end{equation}
This proves the upper bound in the second row of \eqref{classify}.
For $0<\alpha<1$ positive power requires the root mean square
deviation of the force from its static value to tend to zero.

\subsection{A cycle starting at the product density}\label{triad}

To obtain a gain from the mixed term we use three waves whose
product has a nonoscillatory component in space. Having chosen
the entropy correction $\zeta$ of Sec.~S2, we take a nonnegative,
nonzero smooth envelope $\chi$ of compact support disjoint from
that of $\zeta$. Let $s=\omega t$, $\omega=2\pi/\tau$, and set
\begin{equation}
 \begin{gathered}
 q_1=(1,0),\quad q_2=(1,1),\quad q_3=q_1+q_2,\\
 c_1=-\sin s,\qquad c_2=c_3=1-\cos s,\qquad
 \xi_0=k^{-2}\chi(x)\sum_{i=1}^3
             c_i(s)\cos(k q_i\cdot x)/|q_i|^2,\\
 \epsilon=\delta k^{-1-\alpha},\qquad
 \omega=b_0 k^{1-\alpha},\qquad 0\le\alpha<1 .
 \end{gathered}
 \label{threemodes}
\end{equation}
For fixed positive $\delta,b_0$ this prescribes
$k=(2\pi/(b_0\tau))^{1/(1-\alpha)}$ for each sufficiently short
period. We normalize the correction by $\inner{(A_0\zeta)\log p}=1$,
where $\inner{\cdot}$ denotes integration against $\mu$. Write
\[
 \xi=\epsilon(\xi_0-\inner{(A_0\xi_0)\log p}\zeta)+\eta\zeta,
 \qquad h=A_0\xi,\qquad \rho=p(1+h).
\]
Repeated integration by parts as in Sec.~S2 shows that
$\inner{(A_0\xi_0)\log p}$ and its phase derivatives are $O(k^{-N})$
for every $N$. Equation~\eqref{entropy} determines $\eta$ and gives
$\partial_s^j\eta=O(\epsilon^2)$ for each fixed $j\ge0$.
Since all $c_i(0)$ vanish, $\eta(0)=0$. Thus $\rho(0)=p$, and
both mass and entropy remain constant throughout the cycle.

To generate the cycle we write $U=U_*-V_c$ and solve
\begin{equation}
 \nabla^*((1+h)\nabla V_c)=h_t+B_0h,\qquad
 \nabla^*((1+h)\nabla(V_c-B_0\xi))
     =\nabla^*(L_c-h\nabla B_0\xi),\quad L_c=\nabla\xi_t .
 \label{controlzero}
\end{equation}
The second identity follows from $B_0 A_0=A_0 B_0$ on these
smooth fields of compact support. The normalized energy space of
Sec.~S2 gives a unique solution depending smoothly on phase.
For $0<b_0,\delta\le1$ and large $k$ we have
\[
 \|L_c\|\le C\omega(\epsilon/k+\epsilon^2),\qquad
 \|\nabla(V_c-B_0\xi)\|\le C(\omega\epsilon/k+\epsilon^2 k).
\]
Indeed, the waves and the entropy correction contribute
to $\nabla\xi_t$ at orders $O(\omega\epsilon/k)$ and
$O(\omega\epsilon^2)$, respectively. For the second estimate we
test with $V_c-B_0\xi$ and use $\epsilon k\le1$ and
$\|h\nabla B_0\xi\|\le C\epsilon^2 k$. Both estimates hold at
each phase. The right-hand side of the second equation in
\eqref{controlzero} is bounded pointwise by
$C(\omega\epsilon+\epsilon^2 k^2)\le C\epsilon k$, even after
any fixed number of differentiations in $kx$ and $s$.
The proof of \eqref{point}, including the exterior maximum
principle, applies to $V_c-B_0\xi$. Thus
$\|\nabla^j V_c\|_\infty\le C_j\epsilon k^j$ for $j\ge1$, since
the corresponding estimate for $B_0\xi$ follows by direct
differentiation. Hence $|z(t,x+y)-z(t,x)|\le C\epsilon k\min(1,k|y|)$.
Small $\delta$ ensures both force bounds, and the argument in
Sec.~S2 identifies the particle distribution and mean work.

The mean power is $\Pi=-\langle L_c,\nabla V_c\rangle$.
The pairing $\langle L_c,\nabla B_0\xi\rangle$ vanishes:
by commutation its spatial integral is the time derivative of
$\inner{(A_0\xi)(B_0\xi)}/2$. Testing the first equation in
\eqref{controlzero} with $\xi_t$ therefore gives
\begin{equation}
 \Pi=-\|L_c\|^2+\langle L_c,h\nabla V_c\rangle .
 \label{threework}
\end{equation}
In the mixed term we can now replace $V_c$ by $B_0\xi$ with an
error bounded by $C\epsilon(\omega\epsilon/k+\omega\epsilon^2)
(\omega\epsilon/k+\epsilon^2 k)$. On division by $\epsilon^3\omega$
this error is $O(\omega/k^2+\epsilon)=o(1)$. Apart from the rapidly
decaying linear term, the entropy correction contributes
$O(\omega\epsilon^6)$ to the mixed term.

Write $I_j=\inner{\chi^j}$ and $E_b=\inner{|\nabla\zeta|^2}$.
The relation $q_3=q_1+q_2$ permits products of three modes with
zero total wave vector. All other products integrate to $O(k^{-N})$
for each fixed $N$ by repeated integration by parts. A derivative
acting on the envelope or the background rather than on the
oscillatory factor reduces the order by a factor $1/k$. With
$d_i=q_i^\mathsf{T}D q_i/|q_i|^2$, the coefficients of
$c_i' c_j c_l$ for distinct $i,j,l$ in the mixed term, after
division by $I_3\epsilon^3\omega$, are
\[
 C_1=\frac{-d_2 q_1\cdot q_2+d_3 q_1\cdot q_3}{4|q_1|^2},
 \quad C_2=\frac{-d_1 q_2\cdot q_1+d_3 q_2\cdot q_3}{4|q_2|^2},
 \quad C_3=\frac{d_1 q_3\cdot q_1+d_2 q_3\cdot q_2}{4|q_3|^2}.
\]
They follow by averaging products of two sines and one cosine.
For the chosen directions $C_1=(11a-1)/40$ and $C_2=C_3=(7a+3)/40$.
Subtracting the total derivative $C_2(c_1c_2c_3)'$ leaves
$(a-1)c_1' c_2 c_3/10$ with $\av{c_1' c_2 c_3}=1$.
By contrast, the orthogonal choice $q_1=(1,0)$, $q_2=(0,1)$
with $q_3=q_1+q_2$ gives three equal coefficients and hence
zero leading gain.

In units of $I_2\epsilon^2\omega^2/k^2$, the wave contribution
to the loss $\|L_c\|^2$ has leading coefficient
$\tfrac12\sum_i\av{(c_i')^2}/|q_i|^2=17/40$.
Differentiating \eqref{entropy} gives
$\eta_s=-I_2\epsilon^2(\sin s-\sin(2s)/4)+o(\epsilon^2)$.
The mean square of $\sin s-\sin(2s)/4$ is $17/32$.
Since the waves and the entropy correction have disjoint supports,
their leading losses add. For fixed $b_0,\delta>0$,
\eqref{threework} therefore gives
\begin{equation}
 \frac{\Pi}{\epsilon^3\omega}
 =\frac{a-1}{10}I_3-\frac{17 I_2}{40}\frac{\omega}{\epsilon k^2}
       -\frac{17 I_2^2 E_b}{32}\epsilon\omega+o(1).
 \label{coefficient}
\end{equation}
The factors multiplying the wave and entropy losses are
$b_0/\delta$ and $\delta b_0 k^{-2\alpha}$, respectively. Having
fixed a small $\delta$, we can choose $b_0$ small enough that the
gain exceeds both losses combined. Then
$\epsilon^3\omega\asymp k^{-2-4\alpha}
\asymp\tau^{(2+4\alpha)/(1-\alpha)}$. Reversing the path in
coefficient space reverses the leading gain but preserves both
losses. The forward cycle gives the lower bound in \eqref{classify}.

At $\alpha=1$ we retain the same modes with $\epsilon=\delta k^{-2}$
but hold $\omega=b_0$ fixed as $k$ increases. All estimates up to
and including \eqref{coefficient} still apply. The two factors are
now $b_0/\delta$ and $\delta b_0/k^2$. Thus for each sufficiently
small fixed $b_0>0$ the cycle delivers work at the finite period
$2\pi/b_0$ for large enough $k$. Together with \eqref{cutoff}
this proves that the infimum of periods admitting positive work
is finite and strictly positive.

\paragraph{A finite-period check on the plane.}
At finite amplitude we compare the sign of \eqref{threework}
for three cycles with the same initial product density, force
bound and period. Here the entropy may vary. Set
\[
 a=2,\quad k=4096,\quad \epsilon=10^{-5},\quad
 \omega=0.1\epsilon k^2,\qquad \tau=2\pi/\omega\simeq0.37451 .
\]
We choose a smooth log-concave product density with a plateau of
height $p_0$ on $[-\pi-1,\pi+1]^2$ and exponential tails. For
example, take each marginal proportional to $\exp[-V(x)]$ with
$V$ even and $V''$ a smooth nonnegative bump on either side of
the plateau, normalized so that the limiting slope on the right
is $1/32$. Then $|f_*|<0.1$. On $Q=[-\pi,\pi]^2$ we take
$\chi=\cos^6(x_1/2)\cos^6(x_2/2)$ and extend it by zero.
We use $\xi=\epsilon\xi_0$ from \eqref{threemodes}, set
$h=A_0\xi$ and determine the potential from \eqref{controlzero}.
The extended envelope is $C^5$; we smooth $\xi$ below. Define
\[
 H=h/\epsilon,\qquad l=kL_c/(\epsilon\omega),\qquad
 b=\nabla B_0\xi/(\epsilon k),\qquad
 \mathcal N=p_0|Q|\epsilon^3\omega .
\]
We denote the uniform average over $Q$ and phase by $[\,]$.
Testing the second equation in \eqref{controlzero} with
$V_c-B_0\xi$ gives
\[
 \frac{\|\nabla(V_c-B_0\xi)\|}{\sqrt{p_0|Q|}}
 \le\frac{\epsilon^2 k}{1-6\epsilon}
        (0.1[l^2]^{1/2}+6[b^2]^{1/2}),
\]
where $l^2,b^2$ denote squared magnitudes. Substitution in
\eqref{threework} with $|H|\le6$ gives
\[
 \left|\frac{\Pi}{\mathcal N}-[H l\cdot b]+0.1[l^2]\right|
 \le\frac{6\epsilon [l^2]^{1/2}}{1-6\epsilon}
       (0.1[l^2]^{1/2}+6[b^2]^{1/2})<0.000181.
\]
All averages in this estimate reduce to finite Fourier sums.
For each factor of the envelope the coefficient at index
$j=-3,\ldots,3$ is $\binom6{3+j}/64$. For a mode
$\exp(i(r\cdot x+ns))$ of $k^2\xi/\epsilon$ the multipliers
are $|r|^2/k^2$, $-nr/k$ and $i r(r^\mathsf{T}D r)/k^3$ for
$H,l,b$, respectively. Retaining the products with zero total
frequency in both space and time gives $[l^2]<1/16$, $[b^2]<4$
and the intervals below, computed by rational arithmetic
(\texttt{numerics/finite\_modes.py}). The gain and loss columns
are rounded. The last column includes the nonlinear error.
\begin{center}
\begin{tabular}{lrrc}
\hline
Cycle & $[H l\cdot b]$ & $0.1[l^2]$ & $\Pi/\mathcal N$\\
\hline
Oblique & $0.003440$ & $0.002163$ & $(0.00109,0.00147)$\\
Reversed & $-0.003440$ & $0.002163$ & $(-0.00580,-0.00541)$\\
Orthogonal & $-4.07\times10^{-10}$ & $0.003181$ & $(-0.00338,-0.00299)$\\
\hline
\end{tabular}
\end{center}
The reversed cycle is obtained by replacing $s$ by $-s$.
The orthogonal cycle uses $q_1=(1,0)$, $q_2=(0,1)$, $q_3=(1,1)$.

It remains to check the force bound for the full potential. Put
$\Lambda_i=|q_i|+5/k$, $m_1=1$, $m_2=m_3=2$.
For either set of wave vectors the sums
$\sum_i m_i\Lambda_i^j/|q_i|^2$ for $j=2,3,4$
are less than $6,9,16$, respectively. The Fourier frequencies of
$\chi$ have magnitude less than $5$, and the coefficients are
nonnegative and sum to one. It follows that
\[
 |h|\le6\epsilon,\quad |h_t|\le6\epsilon\omega,\quad
 |\nabla h|\le9\epsilon k,\quad
 |\nabla B_0\xi|\le18\epsilon k,\quad
 |\Delta B_0\xi|\le32\epsilon k^2 .
\]
We now convolve $\xi$ in space with a smooth nonnegative kernel of
unit mass supported in a ball of radius less than $1/4$. Since
$p$ is constant on the enlarged support, all these bounds persist.
Convolution preserves $\xi(0)=0$, and $\inner{A_0\xi}=0$ still
ensures unit mass. As the radius tends to zero, the smoothed
$\xi$ and $\xi_t$ converge in spatial $C^4$ uniformly in phase.
Testing the difference of the two potential equations with the
potential difference gives convergence in the weighted gradient
norm by coercivity. Hence \eqref{threework} converges. For sufficiently
small radii the three normalized powers remain strictly within
the indicated intervals, with $\mathcal N$ still defined by the
original square.

Put $R_c=V_c-B_0\xi$. At each phase the energy estimate gives
$\|\nabla R_c\|_{L^2(\text{plateau},\dd x)}<0.0004$. Indeed,
using $|l|\le 6$ and $|b|\le18$ on the original square and the
contraction property of convolution in $L^2$, we get the bound
$2\pi\epsilon^2 k(0.6+6\times18)/(1-6\epsilon)$.
Throughout the plateau we have $|\Delta R_c|\le 1+|\nabla R_c|$
by \eqref{controlzero} and the preceding pointwise estimates.
On any disk of radius $d$ contained in the plateau,
\[
 |\nabla R_c(\text{center})|\le
 0.0004/(\sqrt\pi d)+4d(1+\sup_{\rm disk}|\nabla R_c|).
\]
To obtain this estimate we subtract the logarithmic potential of
$\Delta R_c$ on the disk, whose gradient is at most
$2d\sup|\Delta R_c|$, and apply the mean value property to the
harmonic remainder. Starting with $[-\pi-1/4,\pi+1/4]^2$, we
enlarge the region by successive radii $d_j=2^{-j}/128$, $j\ge0$.
Iteration bounds the gradient on the initial square by $0.07$:
the two sums are at most
$0.0004(128/\sqrt\pi)/(1-2/32)$ and $(1/32)/(1-1/32)$.
The enlarged sets stay inside the plateau.

Outside this square $R_c$ satisfies
$(\Delta+\nabla\log p\cdot\nabla) R_c=0$.
By log-concavity, applying this operator to $|\nabla R_c|^2$ gives
$2|\nabla^2 R_c|^2-2\nabla R_c^\mathsf{T}
(\nabla^2\log p)\nabla R_c\ge0$.
The exterior argument of Sec.~S2 bounds the gradient and its
higher derivatives. We test the inequality with the positive
part of the excess over the boundary bound and cut off at infinity.
This extends $|\nabla R_c|\le0.07$ to the exterior since $p$ is
integrable. Thus $|f|\le0.1+18\epsilon k+0.07<1$ everywhere.
Under the same force bound the oblique cycle delivers work,
whereas the reversed and orthogonal cycles require work input.

\subsection{Spatial variation required from a fixed initial density}\label{anchored}

For the fixed initial density in \eqref{classify}, consider the
least relative spatial variation of the changing force among cycles
delivering work. In terms of $K$ in \eqref{resolution} we find
\begin{equation}
 \inf K\asymp
 \begin{cases}
 \tau^{-1}, &u\not\equiv0,\quad 0\le\alpha\le1,\\
 \tau^{-1/(1-\alpha)},&u=0,\quad 0\le\alpha<1 .
 \end{cases}
 \label{newk}
\end{equation}
Fixing the entropy leaves both orders unchanged.
For $u=0$ we use \eqref{absorb}.
For $u\not\equiv0$ we set $e=1$, retain the notation
$h=\rho/p-1$, $z=f-f_*$ and define
\[
 v=p^{-1/2}\sum_j\chi_j M(\chi_j\sqrt p\,h),\qquad R=z-\nabla v ,
\]
using the partition and multiplier of Sec.~S3. The map $h\mapsto v$
is self-adjoint on $L^2(\mu)$ and bounded on $V$ by boundedness of
$\nabla\log p$. Expanding $\nabla(ph)$ in the current gives
\[
 J/p=u+R+h(f-D\nabla\log p)+\nabla v-D\nabla h .
\]
The steady velocity $u$ is orthogonal to gradients. Repeating the
spatial calculation of \eqref{pair} for the density change $ph$
with weight $p$ and using boundedness of $f$ and $\nabla\log p$,
we obtain for each gradient $G$
\[
 |\langle G,h(f-D\nabla\log p)+\nabla v-D\nabla h\rangle|
 \le C H_0\|G\| .
\]
By periodicity and self-adjointness, $\nabla v$ again does no
net work. The power therefore satisfies $\Pi\le-Z^2+C H_0Z$.
For positive power this bound and the continuity equation give
$Z+\|h_t\|_{V'}\le C H_0$. Thus in both cases we have
$Z+\|h_t\|_{V'}\le C e H_0$.

We separate the time-dependent parts by writing $b=h-\bar h$
and $g=z-\bar z$. In both cases $\|v\|\le C H_0$. For finite $K$
we integrate by parts in the second term of
$\|g\|^2=\langle g,R\rangle+\langle g,\nabla v\rangle$.
Since $m\asymp p$ and $\nabla\log p$ is bounded,
$\|\nabla^*g\|\le C(1+K)\|g\|$ and hence
\[
 \|g\|^2\le\|g\|Z+C(1+K)\|g\|H_0 .
\]
For $u=0$ the identity $B_0 b=A_0(v-\bar v)$ gives
$\|\nabla b\|\le C(\|g\|+Z)$. For $u\not\equiv0$ we pair
$\nabla v-D\nabla h$ with $\nabla b$ and use the preceding
remainder estimate to obtain $\|\nabla b\|\le C(\|g\|+Z+H_0)$.
The Poincar\'e inequality in time and duality give
$\|b\|^2\le C\tau\|h_t\|_{V'}\|b\|_V$. To bound the mean as
well, we use the initial condition $b(0)=-\bar h$. Integrating
the time derivative of $\int b^2\dd\mu$ from zero to each phase
and then averaging gives
$\|\bar h\|^2\le\|b\|^2+2\tau\|h_t\|_{V'}\|b\|_V$.
Since $H_0^2=\|b\|^2+\|\bar h\|^2$ and
$\|b\|_V\le C(1+K)H_0$, it follows that
$H_0^2\le C\tau e(1+K)H_0^2$. Positive power requires $H_0>0$,
so $1+K\ge c/(\tau e)$.

In both constructions the changing force has norm at least
$c\epsilon k$ and its gradient has norm at most $C\epsilon k^2$.
For the wave of Sec.~S2 the calculation following \eqref{floor}
requires only $\epsilon k\le C$
and hence includes $\alpha=0$. For \eqref{threemodes} we subtract
the phase mean from $\nabla B_0\xi$. The three modes become
orthogonal in the high-frequency limit and each has nonzero
temporal variance, while $\|\nabla(V_c-B_0\xi)\|=o(\epsilon k)$.
Thus $K\le Ck$ in both cases. Unlike \eqref{newk}, the first
inequality of \eqref{floor} allows the initial density to vary
with $\tau$.

\paragraph{Force amplitude at the period scale.}
For cycles delivering work at fixed $p$ with $u\not\equiv0$, put
$G_j^2=\av{\int m|\nabla^j g|^2\dd x}$.
Since $\|\nabla b\|\le C(G_0+H_0)$, the preceding estimate in
time gives $H_0^2\le C\tau H_0(G_0+H_0)$. Absorbing the last
term for short periods yields $H_0\le C\tau G_0$ and
$\Pi\le C\tau^2G_0^2$.
For $j\ge2$ and finite $G_j$, local interpolation gives
$G_1\le C_j G_0^{1-1/j}(G_0+G_j)^{1/j}$.
To see this, approximate the first derivative along each axis by
a one-sided difference formula exact on polynomials through degree
$j-1$. For step size $0<d\le1$ Taylor's integral remainder bounds
the $L^2$ norm of the derivative on a square by
$C_j(d^{-1}\|g\|_2+d^{j-1}\|\nabla^j g\|_2)$ with the norms on
the right taken over a fixed enlargement. We weight the estimates
using \eqref{local}, sum over the squares and optimize over $d$.
Using $K=G_1/G_0$ and \eqref{newk}, we obtain for $j\ge1$
\begin{equation}
 G_0\le C_j\tau^j G_j,\qquad
 \Pi\le C_j\tau^{2j+2} G_j^2
 \label{direct}
\end{equation}
at sufficiently short periods. Each additional bounded derivative
reduces the admissible amplitude by one more power of the period.

\subsection{Matching the initial force as well as the density}

Both cycles can start and end with $f=f_*$ without changing the
path of the density or the period. We replace the phase $s$ in
the prescribed density by $\phi(s)=s-\sin s$ and solve again for
the potential. Since $\phi'(0)=0$, both the density perturbation
and its time derivative vanish initially. The elliptic equations
then give the reference force and current at that instant.
Write the potential as $U_{\rm stat}(h)-A_h^{-1}h_t$.
Here $U_{\rm stat}(h)$
holds the instantaneous density stationary, and
$A_h=\nabla^*((1+h)\nabla)$ is inverted modulo constants as in
Sec.~S2. In $\Pi=\av{\inner{U h_t}}$ the first term contributes a
line integral divided by the period and is therefore unchanged.
For the original cycle write the instantaneous loss as
$D_h(s)=\inner{h_t A_h^{-1}h_t}\ge0$ at $t=s/\omega$.
The new mean loss satisfies
\[
 \frac{1}{2\pi}\int_0^{2\pi}\phi'(s)^2 D_h(\phi(s))\dd s
 \le\frac{2}{2\pi}\int_0^{2\pi}D_h(s)\dd s,
\]
since $0\le\phi'\le2$ and $\phi$ traverses the same phase interval.
The extra loss is at most the original loss. Both constructions
give the bound $C\omega^2(\epsilon/k+\epsilon^2)^2$ from the
divergence form of $h_t$. Dividing by $\epsilon^2$ for the wave of
Sec.~S2 gives at most $C\beta^2(1+\epsilon k)^2$; dividing by
$\epsilon^3\omega$ for \eqref{threemodes} gives at most
$C(b_0/\delta)(1+\epsilon k)^2$.
In Sec.~S2 the bound on the extra loss is quadratic in $\beta$,
whereas the gain from the current is linear in $\beta$.
For \eqref{threemodes} the normalized gain is independent of
$b_0/\delta$. Taking $\beta$ or $b_0/\delta$ sufficiently small
therefore preserves the positive leading term in the power.
The spatial estimates change only by fixed factors, which can be
absorbed in the choice of $\delta$. The leading time-dependent
part of the force still has nonzero temporal variance.

\subsection{More coordinates and constant mobility}\label{multid}

We now allow the mobility to depend on direction. In any fixed
finite dimension consider
$J=\rho\,\mathcal M f-\mathcal D\nabla\rho$ on $\bR^n$, where
$\mathcal M,\mathcal D$ are constant symmetric positive definite
mobility and diffusion matrices and $f=-\nabla U$.
Choose an orthogonal matrix $O$ that diagonalizes
$\mathcal M^{-1/2}\mathcal D\mathcal M^{-1/2}$, and set
$x=S y$, $S=\mathcal M^{1/2}O$. The transformed force, density and
current are $S^\mathsf{T}f$, $|\det S|\rho$ and $|\det S|S^{-1}J$.
The mobility becomes the identity and the diffusion matrix is
diagonal. Power is invariant and entropy shifts by a constant.
Force norms and gradient ratios change at most by constant factors,
absorbed by the strict margin after transforming the perturbation
back to the original coordinates. The forces still derive from
scalar potentials.

Suppose the transformed diffusion matrix has at least two
distinct eigenvalues. To prove \eqref{classify} for a fixed
reference density, we use cubes in place of squares in the
Gaussian comparison of Appendix~\ref{app:local} and the gradient
estimate \eqref{h1}. Testing \eqref{localized} with its solution
bounds $\av{\|\nabla(\zeta_j\rho/m_j)\|_2^2}$ uniformly over the
cubes. Summation with weights $m_j$ and boundedness of
$\nabla\log p$ give $h\in L^2_tV$. In the proof of \eqref{newk}
and \eqref{direct} for fixed initial density we replace the
rotated gradient in \eqref{mult} by the divergence of the
skew-symmetric matrix multiplier
\[
 N_{ij}(\xi)=\frac{\xi_i(D\xi)_j-(D\xi)_i\xi_j}{|\xi|^2}.
\]
Indeed, $\sum_j\partial_j N_{ij}=\partial_i M-(D\nabla)_i$,
and terms in which a derivative acts on the test gradient cancel
by skew symmetry. Only $L^2$ multiplier bounds are needed since
$\nabla\log p$ is bounded. This proves the upper bounds for
integer orders of differentiation. For positive power and
$0<\alpha<1$ we use $H_0\le C\tau G_0$ and
$\|g\|^2=\langle g,R+\nabla v\rangle$. Smoothing $g$ in space
over a distance $d$ gives $g_d$. Both fields have zero time mean,
so $\nabla v$ pairs with $g-g_d$ only through its fluctuation
$\nabla(v-\bar v)=g-(R-\bar R)$.
Replacing $g$ by $g_d$ in $\langle g,\nabla v\rangle$ therefore
introduces an error of at most $C d^\alpha(G_0+Z)$. Transferring
the derivative to $p g_d$ bounds the remaining pairing by
$C(1+d^{\alpha-1})H_0$. Using $Z\le C H_0$, $G_0\asymp\|g\|$
and absorbing $C\tau G_0^2$ for short periods gives
\[
 G_0\le C[d^\alpha+\tau(1+d^{\alpha-1})].
\]
Taking $d=\tau$ gives $G_0\le C\tau^\alpha$ and hence the upper
bound in the first row of \eqref{classify}. At zero current,
$\log p$ separates into a sum over the distinct diffusion
eigenspaces. We use one weighted Laplacian per eigenspace in
the joint spectral calculus. The argument from \eqref{zeroid}
to \eqref{restbound} then applies with dimension-dependent
constants. The explicit constant in \eqref{cutoff} is for the plane.

We direct the wave of Sec.~S2 along any eigenaxis on which the
component of $u$ is nonzero in some open set. Taking this axis
first, we use
$\calC=\sum_{j>1}(\theta_j-\theta_1)L_j$, where $\theta_1$ is
the diffusivity along the chosen axis and $L_j$ is the weighted
Laplacian in the corresponding coordinate. Only transverse
derivatives occur in the sum, so its action on the wave remains
bounded. For \eqref{threemodes} we choose two axes of
unequal diffusivity, the larger first, and set all other
components of the wave vectors to zero. The gain coefficient
$(a-1)/10$ becomes $(\theta_1-\theta_2)/10$. In the entropy and
work integrals the envelopes are weighted by the full density $p$.

One step in \eqref{point} used planar scaling. On a compact
neighborhood of the sources the equations for $\psi$ in Sec.~S2
and for $V_c-B_0\xi$ in \eqref{controlzero} have the form
$\Delta v+b\cdot\nabla v=F_0$ with $|b|\le C$,
$|F_0|\le C\epsilon k$ and $\|\nabla v\|_2\le C\epsilon$ locally.
At the center of a ball of radius $d$ the gradient is bounded by
\[
 C d^{-n/2}\|\nabla v\|_{L^2(B_d)}
       +C d\big(\epsilon k+\sup_{B_d}|\nabla v|\big).
\]
Indeed, the Newtonian potential of $\Delta v$ restricted to the
ball has gradient bounded there by $C d\|\Delta v\|_\infty$.
We subtract this potential and use the mean value property for
the harmonic remainder. Iteration on successively larger compact
neighborhoods separated by $d_j=d_0 2^{-j}$ gives
$\sup|\nabla v|\le C\epsilon k$ on the innermost one. The products
of the factors $C d_j$ decay faster than the geometric growth of
$d_j^{-n/2}$, and the final supremum is finite for each fixed
$k$. After division by the leading coefficient the same argument
applies inductively to the phase derivatives. On balls of radius
$1/k$ the oscillation is now $O(\epsilon)$, so the rescaled
interior estimates and the exterior argument of Sec.~S2 apply
in every dimension.

If instead $\mathcal D=\theta\mathcal M$, the physical power is
$-\av{\int J^\mathsf{T}\mathcal M^{-1}J/\rho\dd x}\le0$.
The term involving $\nabla\log\rho$ is proportional to the time
derivative of entropy and averages to zero. For the stated class
of reference densities the spatial cutoff is justified by
$\rho\asymp p$, at most linear growth of $\log p$ and integrability
of the current at infinity. When two eigenvalues differ we can
extend the oblique example of Sec.~S2 by adding independent
stationary factors in the remaining coordinates.

\appendix
\section{Density estimates for the upper bound}\label{app:local}

In the units of Sec.~S3, the first part of \eqref{local}
follows from the two-sided Gaussian estimates for
the transition kernel of a uniformly parabolic equation in
divergence form with bounded drift \cite{aronson}. Keeping the
drift $-f$ inside the divergence avoids any bound on $\dv f$.
To compare $\rho(t,x)$ with $\rho(s,y)$ we use periodicity to
shift $s$ by an integer multiple of $\tau$ into $[t+1,t+2]$.
Starting with the same distribution at $t-b$, we compare the
upper kernel bound over time $b$ with the lower bound over time
$s-t+b$ after the shift. The Gaussian exponents are
$-|x-z|^2/(4\alpha_2 b)$ and $-|y-z|^2/(4\alpha_1(s-t+b))$
with constants valid on a fixed time interval of length four. Since
$|y-z|^2\le2|x-z|^2+2|x-y|^2$, choosing
$0<b<\min(1,\alpha_1/(2\alpha_2))$ bounds the ratio uniformly
in the starting point $z$ whenever $x,y$ lie in the same enlarged
square. Interchanging the two space-time points gives the reverse
inequality. Averaging over the unit square and over phase then
gives the comparison with $m_j$.

For the second part of \eqref{local} we use the averaged equation
$\dv(D\nabla m)=\dv\av{\rho f}$. We cut off the vector field on
the right in a larger square and convolve its divergence with the
fundamental solution of the constant-coefficient operator. This
particular solution is locally $O(m_j)$ since the gradient of the
logarithmic kernel is locally integrable. The remainder is harmonic
in an intermediate square and has gradient $O(m_j)$ in the smaller
one. After a
linear change of coordinates, the gradient of the particular
solution consists of a constant matrix term and singular integrals
with kernels homogeneous of degree $-2$ and of zero angular mean.
Their $L^q$ operator norms are at most $Cq$ for $q\ge6$.
Indeed, the adjoint satisfies weak $(1,1)$ and strong $(2,2)$
bounds \cite{knapp}. For $p'=q/(q-1)$ we apply these bounds to
the parts of the input above and below level $v$, respectively,
and integrate the level-set estimates against $p'v^{p'-1}\dd v$.
The $p'$-th power of the operator norm is at most
$C p'[(p'-1)^{-1}+(2-p')^{-1}]$. Duality and division by
$m\ge cm_j$ give the result.

For a translated smooth cutoff $\zeta$ on an enlarged square,
the localized density $u=\zeta\rho/m_j$ satisfies
\begin{equation}
 \begin{aligned}
 (\partial_t-D:\nabla^2)u&=\dv A+B_0,\\
 A&=-\rho(\zeta f+2D\nabla\zeta)/m_j,\\
 B_0&=\rho(f\cdot\nabla\zeta+D:\nabla^2\zeta)/m_j .
 \end{aligned}
 \label{localized}
\end{equation}
All three functions have bounded $L^\infty$ and $L^2$ norms,
uniformly in time and in the choice of square. Let $S_b$ denote
heat propagation over time $b$ with diffusion matrix $D$.
For $0<\lambda\le1/2$ put $Q_\lambda=S_{\lambda^2}-S_{4\lambda^2}$.
Derivatives of order $j$ of the Gaussian kernel have $L^1$ norm
at most $C_j b^{-j/2}$. Estimating the difference of the two
propagators either directly or by integrating the time derivative
of the heat kernel gives an additional factor
$C\min(1,\lambda^2/b)$ for $Q_\lambda S_b$. Solving
\eqref{localized} from time $t-1$, we obtain for $p=2,\infty$
\[
 \|Q_\lambda u(t)\|_p
 \le C\left[\lambda^2+\int_0^1(b^{-1/2}+1)
              \min(1,\lambda^2/b)\dd b\right]\le C'\lambda .
\]
With $\zeta=\zeta_j$ we subtract the time mean to obtain the same
estimate for $v_j$. The Fourier multiplier also gives
$\|Q_\lambda v_j\|_2\le C\delta_j/\lambda$, while
$\|S_1v_j\|_3\le C\delta_j$ by heat smoothing. Interpolation yields
\[
 \|Q_\lambda v_j\|_3
 \le C\min\{\lambda,\ \delta_j^{2/3}\lambda^{-1/3}\}.
\]
Summing the telescoping expansion $S_1+\sum_{n\ge1} Q_{2^{-n}}$
and splitting the geometric sums at $\lambda=\sqrt{\delta_j}$
gives \eqref{interp0}. For $\delta_j\ge1$ the uniform local
bound suffices.

For $r\ge1$ the same heat integral in \eqref{localized} bounds
the spatial increment at distance $z\le1$ by
$Cz+C\int_0^1\min(b^{-1/2},z/b)\dd b\le C'z\log(e/z)$.
We first apply this estimate with a larger cutoff. Since $f$ is
Lipschitz, the vector field $A$ on a smaller square is uniformly
H\"older continuous with exponent $1/2$. When differentiating the
heat integral for $\dv A$ we may subtract the value of $A$ at
the evaluation point, since the second derivative of the kernel
has zero integral. This leaves an integrable singularity bounded
by $Cb^{-3/4}$. Hence $|\nabla\rho|\le Cm_j$ on the smaller square.
Averaging in time and dividing by the mean density proves the
logarithmic gradient bound in \eqref{interpr}.

Finally, differentiate \eqref{localized} $i$ times in space
for $0\le i\le r$, multiply by the same derivative of $u$ and
integrate over space and one period. The time derivative drops
out. After integration by parts we absorb half the gradient
energy. This bounds the mean squared norm of the derivatives of
order $i+1$ by the mean squared norms of $\rho/m_j$ through order
$i$ on a larger square, up to a constant depending on the prescribed
derivative bounds.
Starting from \eqref{local}, we iterate with nested cutoffs,
subtract the time mean and sum with weights $m_j$ to obtain the
second part of \eqref{interpr}.